\documentclass[twocolumn, twocolappendix]{aastex631} %linenumbers
\usepackage{graphicx, xcolor} % Required for inserting images
\usepackage[para]{threeparttablex}
\let\tablenum\relax
\usepackage{siunitx}
\usepackage{url}
\usepackage{bm}
\DeclareSIUnit\angstrom{\text {Å}}
\usepackage[T1]{fontenc}
\usepackage{capt-of}

\usepackage{eso-pic}
\newsavebox{\lastfig}

\begin{document}

\title{\vspace{-0.7cm}
Strongly lensed quasar science with the Keck All-sky Precision Adaptive-optics system}
\author[0000-0002-2603-6031]{Hadrien Paugnat}
\affiliation{Department of Physics and Astronomy, UCLA, Los Angeles, CA 90095-1547, USA}
\author[0000-0002-8397-8412]{Michael N. Martinez}
\affiliation{University of California, Merced, 5200 N Lake Road, Merced, CA 95341, USA}
\author[0000-0002-8460-0390]{Tommaso Treu }
\affiliation{Department of Physics and Astronomy, UCLA, Los Angeles, CA 90095-1547, USA}
\author[0000-0001-6809-2536]{Anna M. Nierenberg}
\affiliation{University of California, Merced, 5200 N Lake Road, Merced, CA 95341, USA}
\author[0000-0001-9611-0009]{Jessica R. Lu}
\affiliation{Department of Astronomy, University of California, Berkeley, CA 94720, USA}
\author[0000-0001-9954-4398]{Antonin Bouchez}
\affiliation{W.M. Keck Observatory, 65-1120 Mamalahoa Hwy, Kamuela, HI 96743, USA}
\author[0000-0003-0897-7759]{Avinash Surendran}
\affiliation{W.M. Keck Observatory, 65-1120 Mamalahoa Hwy, Kamuela, HI 96743, USA}
\author[0009-0000-3546-6386]{Sylvain Cètre}
\affiliation{Wakea Consulting, Grenoble, France}
%\author{Jason Chin}
%\affiliation{W.M. Keck Observatory, 65-1120 Mamalahoa Hwy, Kamuela, HI 96743, USA}
\author[0000-0002-6996-0734]{Carlos M. Correia}
\affiliation{W.M. Keck Observatory, 65-1120 Mamalahoa Hwy, Kamuela, HI 96743, USA}
\affiliation{Faculty of Engineering, University of Porto, Ru do Dr. Roberto Frias, s/n 4000 Porto, Portugal}
\author[0000-0002-9499-9729]{Marcos A. van~Dam}
\affiliation{Flat Wavefronts, Christchurch, New Zealand}
\author[0000-0001-8953-1008]{Jacques-Robert Delorme}
\affiliation{W.M. Keck Observatory, 65-1120 Mamalahoa Hwy, Kamuela, HI 96743, USA}
%\author{Luke Gers}
%\affiliation{W.M. Keck Observatory, 65-1120 Mamalahoa Hwy, Kamuela, HI 96743, USA}
\author[0000-0002-5116-7287]{Daniel Gilman}
\affiliation{Department of Astronomy \& Astrophysics, University of Chicago, Chicago, IL 60637, USA}
%\author[0000-0001-7323-7277]{Scott Lilley}
%\affiliation{W.M. Keck Observatory, 65-1120 Mamalahoa Hwy, Kamuela, HI 96743, USA}
\author[0009-0009-6982-2137]{Eduardo Marin}
\affiliation{W.M. Keck Observatory, 65-1120 Mamalahoa Hwy, Kamuela, HI 96743, USA}
\author[0000-0002-3081-8597]{Anna Pusack}
\affiliation{Department of Astronomy, University of California, Berkeley, CA 94720, USA}
\author[0000-0002-0696-1780]{Sam Ragland}
\affiliation{Large Binocular Telescope Observatory, University of Arizona, 933 North Cherry Avenue, Tucson, AZ 85721, USA}
\author[0000-0003-2633-9224]{Maxwell Service}
\affiliation{Space Telescope Science Institute, 3700 San Martin Dr, Baltimore, MD, 21210}
\author[0000-0003-1889-0227]{William Sheu}
\affiliation{Department of Physics and Astronomy, UCLA, Los Angeles, CA 90095-1547, USA}
%\author[0000-0002-6356-567X]{Jacob Taylor}
%\affiliation{W.M. Keck Observatory, 65-1120 Mamalahoa Hwy, Kamuela, HI 96743, USA}
\author[0000-0001-7062-815X]{Samuel A. U. Walker}
\affiliation{Institute for Astronomy at the University of Hawai‘i at Mānoa, 2680 Woodlawn Drive, Hawai‘i, HI 96822, USA}
\author{Ed Wetherell}
\affiliation{W.M. Keck Observatory, 65-1120 Mamalahoa Hwy, Kamuela, HI 96743, USA}
\author[0000-0002-1646-442X]{Peter L. Wizinowich}
\affiliation{W.M. Keck Observatory, 65-1120 Mamalahoa Hwy, Kamuela, HI 96743, USA}
%\maketitle
\begin{abstract}
Strongly lensed quasars are powerful cosmological probes of the expansion rate of the Universe, and of the properties of dark matter substructure. Both applications demand high-quality imaging and spectroscopy, and hundreds of newly discovered systems will soon need high-angular resolution follow-up, making ground-based adaptive optics (AO) a compelling option. In this work, we showcase the data quality that can be achieved for this science case with the Keck All-sky Precision Adaptive-optics (KAPA) upgrade feeding the OSIRIS instrument. We present science verification observations for KAPA obtained with laser tomography AO: three systems with the imager, and one with the integral field spectrograph (IFS). We construct exploratory lens models from the imaging data, that we compare to similar models from Hubble Space Telescope (HST) images for two of the targets (J0607-2152, J0818-2613). We find that they are broadly consistent, suggesting that AO imaging with KAPA can provide valuable constraints; this motivates a thorough assessment of uncertainties (in particular, from PSF reconstruction) in future work to enable comparisons at a cosmography-grade level. The third imager target (HSC~J1501+4221), observed with a faint tip-tilt star, illustrates the performance at KAPA's operational limit: the data can only support a preliminary lens model (the first for this system). For the IFS target (B1422+231), we measure narrow-line flux ratios, and compare the KAPA observations to archival data of the same system. We find that KAPA significantly improves the data quality: the average signal-to-noise ratio in the extracted quasar spectra increases by a factor of $\sim$3, bringing the uncertainties on the measured flux ratios below 2\%, compared to $\sim5\%$ for the pre-KAPA data. These results provide a baseline for future programs which will use larger samples to establish how effectively ground-based AO with KAPA can address the needs of strong-lensing cosmology.
\end{abstract}

\section{Introduction}

Strong gravitational lensing is a uniquely powerful tool for cosmology, with two key applications to fundamental questions: (i) time-delay cosmography, which offers a measurement of the expansion rate of the Universe with a technique completely independent of the local distance ladder and early-universe
physics \citep{TreuMarshall2016, Birrer2024, Treu2026}, and (ii) characterization of dark matter (DM), since it can probe the properties (abundance and internal structure) of DM halos on subgalactic scales at cosmological distances, regardless of the presence of detectable baryons \citep{Vegetti2024,Nadler2026,Treu2026}.

Among galaxy-scale lensed systems, quadruply imaged quasars (“quads”) are ideally suited to both science cases. The intrinsic variability of active galactic nuclei enables monitoring over extended periods in order to measure time delays for cosmography \citep[e.g.,][]{Dux2025}. On the DM side, flux ratios between the quasar images are sensitive to the collective effect of low-mass subhalos and line-of-sight halos down to $\sim 10^6-10^7\,M_\odot$ \citep[e.g.,][]{Nierenberg2017, Gilman2019}, such that population-level statistics can be used to constrain the overall properties of DM substructure \citep[e.g.,][]{Gilman2020,JWST_LQ_DM_IV, JWST_LQ_DM_V}. 

High-quality imaging data are essential for both science cases, not only to precisely determine the quasar image positions, but also to capture fine details of the lensed arcs produced by the quasar host galaxy, which can tightly constrain the properties of the lens model. For DM substructure studies, such information helps reduce the degeneracies between complexity in the large-scale mass distribution and the presence of substructure \citep{Gilman2024}. For time-delay cosmography, a precise model of the mass distribution is required to constrain the lensing potential, which, combined with a time-delay measurement, directly sets the time-delay distance to the system \citep[e.g.][]{Refsdal1964, Schneider1992, Suyu2010, Birrer2024,Treu2026}.

Cosmography-grade lens models have been successfully constructed for both science cases using space-based imaging data from the Hubble Space Telescope (HST) and the James Webb Space Telescope (JWST): for recent examples, see \citet{TDCOSMO2025, TDCOSMO2026} for time-delay cosmography, and \citet{JWST_LQ_DM_IV, JWST_LQ_DM_V} for flux-ratio statistics. This raises a natural question: can ground-based adaptive optics (AO) imaging deliver lens models of comparable quality? Previous efforts have shown that AO can indeed provide valuable constraints, notably the Strong lensing at High Angular Resolution Program \citep[SHARP,][]{Lagattuta2012, Hsueh2016, Chen2016, Chen2019, Chen2022} using the Near-Infrared Camera 2 (NIRC2) with the Keck II laser guide star (LGS) AO system \citep{Wizinowich2006}, and this approach can now be extended thanks to improvements in AO performance and sky coverage.

The main strength of ground-based AO imaging with modern 10-m class telescopes is the angular resolution it can achieve in the near-infrared (NIR), which is comparable to or slightly better than JWST ($\sim 70$~mas at $2\,\mu$m with the Near-Infrared Camera (NIRCam)) and significantly better than HST ($\sim180$~mas at $1.6\,\mu$m with the Wide Field Camera 3 (WFC3)) and soon \textit{Roman} ($\sim170$~mas at $2\,\mu$m with the Wide Field Instrument). NIR wavelengths are particularly valuable for lensed quasars, since at typical source redshifts, they probe the rest-frame optical emission from the quasar host galaxy, which traces the bulk of its stellar mass. Bluer optical bands can sometimes observe clumpy rest-frame ultraviolet structure that provide tight constraints for lens models, but at high redshift ($z > 1$), these features are often faint, and sometimes dust-obscured. Therefore, the information that can be recovered from the lensed arcs is usually optimal in the NIR. 
Maximizing the angular resolution at those wavelengths is essential to obtain high-quality lens models.

AO imaging faces its own challenges compared to space-based observatories: namely, the higher background noise and the instability of the point spread function (PSF) due to the atmospheric perturbations. \citet{Chen2016} showed that an iterative PSF reconstruction method enables modeling of AO images down to the noise level, such that the resulting constraints on the lens model (as well as on quantities relevant for cosmography) are competitive with those obtained from HST imaging of the same system \citep{Chen2019}. Jointly modeling AO and space-based data can further reduce the lens mass model uncertainties \citep{Chen2019}, drawing from their complementary strengths and mitigating their individual systematics.

In addition to high-quality imaging data, the DM science case requires flux-ratio measurements that are insensitive to microlensing by stars in the main deflector. Such measurements can be obtained from emission originating in the “warm dust” region \citep{JWST_LQ_DM_I, JWST_LQ_DM_III} or the nuclear narrow-line region (NLR) \citep{MoustakasMetcalf2003,Nierenberg2014}, both of which are large enough to be unaffected by microlensing while remaining sensitive to perturbation by DM halos below $10^8$ M$_\odot$. Narrow-line flux-ratio measurements have been obtained in the past with HST/WFC3 grism spectroscopy \citep{Nierenberg2017, Nierenberg2020} and more recently with JWST/NIRSpec Integral Field Unit (IFU) spectroscopy \citep{Paugnat2026}. Since flux-ratio measurements are a bottleneck for DM substructure studies based on anomaly statistics, this raises a second question: can those also be obtained from the ground with AO? \citet{Nierenberg2014} indeed showed that spatially resolved narrow-line fluxes measured with the OSIRIS (OH-Suppressing Infrared Integral Field Spectrograph) instrument on Keck can provide sufficient precision to be sensitive to DM substructure.

Both of these questions are worth re-evaluating in light of the recent commissioning of the KAPA (Keck All-sky Precision Adaptive-optics) project \citep{Wizinowich2020, Wizinowich2022,Surendran2026}. KAPA provides upgrades to the Keck I LGS AO system \citep{Chin2012} feeding the OSIRIS instrument, to increase the image quality, and sky coverage with enhanced NIR low-order sensing. The most notable improvement is the added laser tomography AO (LTAO) capability, which uses a four LGS asterism instead of the single LGS (sLGS) used previously. Tomographic reconstruction recovers atmospheric perturbations more faithfully, especially in the upper layers, because it removes the cone effect that limits the sLGS performance \citep{TallonFoy1990}. Systematic tests and a characterization of KAPA’s on-sky capabilities and performance are presented by \citet{Surendran2026}.

In this paper, we perform a preliminary evaluation of the LTAO performance in the context of cosmology with strong gravitational lensing, which is one of KAPA's four key science objectives \citep{Wizinowich2020, Wizinowich2022}. We report and analyze data acquired during the science verification observing runs in the first half of 2026. In particular, we present observations with the OSIRIS imager of three quadruply imaged quasars: two of which (J0607-2152 and J0818-2613) we compare to previous HST data (investigating consistency in model parameters and Fermat potential differences using exploratory lens models), and one of which (HSC~J1501+4221) we targeted to test the limits of the AO performance. We also report integral field spectroscopy (IFS) observations of another quad (B1422+231), from which we obtain measurements of narrow-line flux ratios, and that we compare to similar data acquired with sLGS before the KAPA upgrades.

%expectations for imaging: increased  performance, comparable to HST/Roman ? JWST will likely still be better but oversubscribed. Even better to use space-based and AO in combination ?
%expectation for : Flux-ratio precision $<2\%$ \citep{Zelko2024}.

The structure of the paper is as follows. Section~\ref{sec:data} presents the observations analyzed in this work and our data reduction methods. In Section~\ref{sec:J0607_img}, we detail and compare the lens models for J0607-2152 constructed with OSIRIS and HST data. In Section~\ref{sec:J0818_img}, we describe the lens model built using the OSIRIS imaging data of J0818-2613, and compare it to the HST-based one from \citet{Schmidt2023}. Section~\ref{sec:HSCJ1501_img} showcases our lens model for the OSIRIS image of HSC~J1501+4221. Section~\ref{sec:B1422_IFS} explains how we measured the narrow-line flux ratios between quasar images from the reduced IFU data of B1422+231, and presents a comparison with pre-KAPA data of the same system. Finally, in Section~\ref{sec:conclusion}, we summarize our conclusions and discuss future prospects for strong lensing science with AO observations.

\section{Observations and data reduction}
\label{sec:data}

\begin{ThreePartTable}
\begin{deluxetable*}{CCCCCCCCC}[hbtp]
    \tablehead{\colhead{}  & \colhead{RA} & \colhead{DEC} & \colhead{}  & \colhead{} & \colhead{} & \colhead{Integration} & \colhead{Number of} &  \\ [-7pt]
    \colhead{Target}  & \colhead{(J2000)} & \colhead{(J2000)} & \colhead{Date (UT)}  & \colhead{Mode} & \colhead{Filter} & \colhead{time\tnote{$\,\dagger$} ~(s)} & \colhead{exposures} &  \colhead{TT sensing\tnote{$\,\ddag$}}}
    \startdata
        \text{J0607-2152} & $06^{\rm h}\,07^{\rm m}10\,\fs90$ &  $-21^\circ52^\prime17\,\farcs8$  & \text{2026-01-31} & \text{Imaging} & \text{Kp} & 180 & 17 & \text{STRAP} \\ 
    \hline
    \text{J0818-2613} & $08^{\rm h}18^{\rm m}\,28\,\fs41$ &  $-26^\circ13^\prime24\,\farcs5$ & \text{2026-01-31}& \text{Imaging} & \text{Kp} & 180 & 9 & \text{STRAP}  \\
    \hline
    \text{B1422+231} &  $14^{\rm h}24^{\rm m}\,38\,\fs09$ &  $\phantom{-}22^\circ56^\prime00\,\farcs6$  & \text{2026-02-28}& \text{Spectroscopy} & \text{Kbb} & 300 & 4 & \text{STRAP}  \\
     &  &  & \text{2026-03-04}&  &  &  & 6 & \\
    \hline
    \text{HSC~J1501+4221} & $15^{\rm h}01^{\rm m}\,12\,\fs17$ &  $\phantom{-}42^\circ21  ^\prime13\,\farcs3$  & \text{2026-05-30}& \text{Imaging} & \text{Hbb} & 300 & 8 & \text{TRICK}  \\
    \enddata
\label{tab:obs_OSIRIS}
\begin{tablenotes}[flushright, para]
    \item[$\dagger$]{Per exposure}
     \item[$\ddag$]{ STRAP = visible TT sensor / TRICK = NIR TT sensor 
     }
\end{tablenotes}
\caption{Summary of the KAPA science verification observations presented in this work.}
\vspace*{-\baselineskip}
\end{deluxetable*}
\end{ThreePartTable}
\vspace*{-2\baselineskip}

This Section details the observing strategy and reduction methods for the data analyzed in this work. The quadruply imaged quasar targets are briefly introduced in Section~\ref{subsec:targets}, with their coordinates listed in Table~\ref{tab:obs_OSIRIS}. Section~\ref{subsec:OSIRIS_img_data} describes the OSIRIS imaging data acquired during the KAPA science verification runs, Section~\ref{subsec:HST_img_data} the HST data used for comparison, and Section~\ref{subsec:OSIRIS_spec_data} the OSIRIS IFU data. The OSIRIS observations newly reported in this work are summarized in Table~\ref{tab:obs_OSIRIS}.

\subsection{Quadruply imaged quasar targets}
\label{subsec:targets}

\paragraph{J0607-2152} This system was independently identified as a lensed quasar candidate in \textit{Gaia} Data Release 2 (DR2) then spectroscopically confirmed by \cite{Stern_2021} and \cite{Lemon2023}, using, respectively, the Keck Low Resolution Imaging Spectrometer (LRIS) and William Herschel Telescope Intermediate-dispersion Spectrograph and Imaging System (ISIS) instruments. The source redshift was measured by both teams at $z_{\rm s} = 1.30$, while the lens redshift was later reported at $z_{\rm d} = 0.555$ by \citet{JWST_LQ_DM_III} using Keck LRIS observations. High-resolution imaging (e.g., see Figures~\ref{fig:J0607_Kp_lensmodel}, \ref{fig:J0607_F814W_lensmodel}, and \ref{fig:J0607_F160W_lensmodel}) reveal a fold configuration, a near-complete Einstein ring in the near-IR around the main deflector galaxy, as well as a small satellite $\sim 1^{\prime \prime}$ East from the primary lens that we will treat as a perturber. We note that a lens model for J0607-2152 has previously been published by \citet{JWST_LQ_DM_IV} based on imaging data in the  F560W filter (central wavelength: $\lambda_0 = 5.6~\si{\micron}$) from the Mid-Infrared Instrument (MIRI), obtained as part of the JWST lensed quasar DM survey. \citet{Sheu2026} present a lens model for this system based on automated pipeline modeling of HST imaging data in F160W (pivot wavelength\footnote{Source-independent measure of the characteristic wavelength of a bandpass \citep{TokunagaVacca2005}.}: $\lambda_{\rm p}= 1.537~\si{\micron}$).

\paragraph{J0818-2613} This quadruply imaged quasar system was discovered in \textit{Gaia} DR2, and confirmed with follow-up Keck LRIS spectroscopy by \cite{Stern_2021}, establishing a quasar redshift of $z_{\rm s} = 2.164$. \cite{Lemon2023} independently identified and spectroscopically confirmed the system, reporting a redshift of $z_{\rm s}  = 2.155$ with ISIS. High-resolution HST images in F475X ($\lambda_{\rm p}= 4941~\si{\angstrom}$), F814W ($\lambda_{\rm p}= 8039~\si{\angstrom}$), and F160W were later presented by \citet{Schmidt2023}, who also used an automated pipeline to construct a lens model fitting the three bands simultaneously. Simple lens models (elliptical mass distribution + shear) are only able to recover the image positions with unusually large shear values, suggesting the presence of a galaxy group or cluster environment \citep{Stern_2021, Lemon2023, Schmidt2023}. 
The lens redshift was measured at $z_{\rm d} = 0.866$ by \cite{Mozumdar2023} using the Echellette
Spectrograph and Imager (ESI) instrument at the Keck observatory.

\paragraph{B1422+231} This quadruple system was discovered by \cite{Patnaik1992} as part of the Jodrell/VLA Astrometric Survey (JVAS), with the quasar spectrum measured at $z_{\rm s}=3.62$ using the Red Channel Spectrograph on the Multiple Mirror Telescope (MMT). Its lensed nature was later confirmed by \cite{Lawrence1992} in the infrared and \cite{Remy1993} in optical imaging. Using Keck LRIS spectroscopic observations, \cite{Kundic1997} and \cite{Tonry1998} report that the lensing galaxy is part of a compact group at redshift $z_{\rm d} = 0.339$. This system has previously been observed using OSIRIS in IFU mode with LGS-AO (before the KAPA upgrade) by \citet{Nierenberg2014}, who report narrow-line flux-ratio measurements between the three cusp images.

\paragraph{HSC~J1501+4221} This system was first identified as a lens candidate by \cite{Jaelani2020}, with a color-composite image from the Hyper Suprime-Cam (HSC) on the Subaru Telescope showing what resembles a cusp configuration. \cite{ShuLi2025} spectroscopically confirmed the source to be a broad-line quasar at redshift $z_{\rm s}=2.66$ by pointing one fiber of the Dark Energy Spectroscopic Instrument (DESI) at the point source north of the galaxy. No spectroscopic lens redshift has yet been reported for this system (though \cite{Jaelani2020} estimate $z_{\rm l, phot}=0.27$ from HSC photometry). The lensing galaxy might belong to the nearby cluster RXC~J1501.3+4220 \citep[redshift $z_{\rm c} = 0.292$, ][]{Bohringer2000}, detected in the radio and X-ray \citep[see, e.g., Figure~8 from][]{Wilber2019}. Unlike the other quads presented in this work, no dedicated lens model has been published to date.

\subsection{OSIRIS imaging data with KAPA}
\label{subsec:OSIRIS_img_data}

The imaging data newly reported in this work was obtained using the LGS-AO system in LTAO mode on the OSIRIS imager during the course of two nights. We summarize the main characteristic of these observations and report the final number of exposures used for the analysis in Table~\ref{tab:obs_OSIRIS}.

On 2026 January 31 (UT), observations of J0607-2152 and J0818-2613 were performed with the Kp broadband filter (central wavelength\footnote{Values taken from \url{https://www2.keck.hawaii.edu/inst/osiris/technical/filters/filter_index.html}}: $\lambda_0 = 2.114~\si{\micron}$) and consisted of 180\,s exposures, dithered following a \texttt{box9} pattern with $2^{\prime\prime}$ offsets. 
Low-order AO corrections were achieved through the use of the visible-light tip-tilt sensor STRAP \citep[System for Tilt Removal with Avalanche Photodiodes,][]{Bouchez2004} targeting a ${\rm R}\sim16$ (respectively, ${\rm R}\sim16.5$) tip-tilt star located $\sim24^{\prime\prime}$ (respectively, $\sim20^{\prime\prime}$) away from J0607-2152 (respectively, J0818-2613). The seeing conditions were favorable \citep[$\sim 0\farcs65 \pm 0\farcs1$ for the differential image motion monitor (DIMM) and $\sim0\farcs4\pm0\farcs15$ for the multi‐aperture scintillation sensor (MASS) estimate, e.g.,][]{TokovininKornilov2007}. One exposure of J0607-2152 was discarded in our analysis due to a laser shutter\footnote{Temporary interruption (typically, a few seconds) of the laser guide star beam, imposed for satellite or aircraft safety.} degrading the performance of the AO correction.

On 2026 May 30 (UT), we observed HSC~J1501+4221 with the Hbb ($\lambda_0 = 1.638~\si{\micron}$) broadband filter, taking 300\,s exposures in a \texttt{box4} dithering pattern with $3.2^{\prime\prime}$ offsets. Tip-tilt sensing was performed in the NIR using TRICK \citep[Tilt Removal with Infrared Compensation at Keck,][]{Wizinowich2014} in K-band, targeting a faint (K$\sim 15.7$) tip-tilt star located $\sim 37^{\prime\prime}$ away from the target. We chose this target to test the performance of KAPA in an extreme case, since tip-tilt sensing with this guide star is challenging both in terms of off-axis distance and faintness compared to usual TRICK operations \citep[e.g.,][]{Wizinowich2014,Rampy2015, Surendran2026}, even given the excellent seeing conditions (${\rm DIMM}\sim 0\farcs55\pm0\farcs1$, ${\rm MASS}\sim 0\farcs27\pm0\farcs1$).

The data were reduced using the \texttt{Keck AO Imaging (KAI)} data reduction pipeline \citep{KAI}: each image was dark-current subtracted, flat-fielded, sky-subtracted, and corrected for bad pixels, cosmic rays and optical distortions \citep[e.g.,][]{Freeman2023}. For the sky subtraction, we  generated synthetic sky frames for each target by masking objects (identified as contiguous pixels $3\sigma$ above the local background) in the science frames, then median-combining them - leveraging the fact that the targets are relatively small and in sparse fields, such that there are no overlapping objects between dithered positions. The reduced science frames were then combined into a single image with \texttt{KAI}, with quality weights assigned to each frame, quantified by a Strehl ratio. The Strehl ratio and relative astrometry between frames were estimated using one of the bright quasar images, approximated as a point source. We find an average Strehl ratio value (and standard deviation) of ${\rm S} \sim 0.27 \pm 0.04$ for J0607-2152, ${\rm S} \sim 0.31 \pm 0.02$ for J0818-2613, and ${\rm S} \sim 0.03$ for HSC~J1501+4221 (the lower AO performance being due to the faint tip-tilt star).

Finally, we estimated and removed the remaining background using the \texttt{photutils} package \citep{photutils}. We calculated a background noise level in a cutout centered on the lensed system where the bright sources were masked, then summed it in quadrature with Poisson noise to obtain a noise map for the final combined images.

\subsection{HST imaging data}
\label{subsec:HST_img_data}

As a check on the quality of the KAPA imaging data presented in Section~\ref{subsec:OSIRIS_img_data}, we derived exploratory lens models from them, and compared those to similar models built from the HST data described in this Section. For J0607-2152, optical imaging in the F814W filter was acquired on 2024 November 2 with the Advanced Camera for Surveys (ACS) as part of HST gap program SNAP-17308 (PI: C. Lemon), with a total exposure time of 674\,s. Data reduction, alignment, and combination of the two dithered exposures were performed with the 
\texttt{AstroDrizzle} package \citep{AstroDrizzle}, keeping the native $0\farcs05$/pixel size. Complementary NIR imaging in the F160W filter was obtained with the Wide Field Camera 3 (WFC3) on 11 August 2025, under HST program GO-17916 (PI: T. Treu), with a total integration time of 2497\,s spread on a four-point dither pattern. The exposures were similarly reduced, then drizzled from a native pixel size of $0\farcs13$ into an image with a final pixel size of $0\farcs0975$\footnote{This 75\% rescaling mitigates the correlated noise in the drizzled image while still substantially improving the resolution and PSF sampling \citep{Avila2015, Sheu2026}}. We note that lens models for J0607-2152 have independently been constructed with the same F160W data by \citet{Sheu2026} using an automated pipeline, and by \citet{JWST_LQ_DM_V} with an approach similar to this work.

For J0818-2613, we directly compared our lens model constructed with the OSIRIS Kp data (see Sections~\ref{subsec:OSIRIS_img_data} and~\ref{sec:J0818_img}) to the one presented by \citet{Schmidt2023}, who 
simultaneously fit HST/WFC3 imaging data in three filters (F475X, F814W, and F160W) with an automated modeling pipeline. Finally, HSC~J1501+4221 has no available HST imaging—our main objective for this system was to probe the operational limits of ground-based AO imaging with KAPA, not to compare the performance against other instruments.

\subsection{OSIRIS spectroscopic data with KAPA}
\label{subsec:OSIRIS_spec_data}

During the science verification runs, we also tested LTAO corrections for OSIRIS in integral field spectroscopy (IFS) mode. We observed the lensed quasar B1422+231 on 2026 February~28 and March~4 (UT) using self-guiding with STRAP, i.e., the target itself (${\rm R}\sim 15.5$ for the brightest quasar image) was used for tip-tilt sensing. The seeing conditions were excellent during the February 28 observations (${\rm DIMM}\sim0\farcs55\pm0\farcs1$, ${\rm MASS}\sim0\farcs2\pm 0\farcs05$), but significantly less favorable on March 4 (${\rm DIMM} \sim1\farcs1\pm 0\farcs15$, ${\rm MASS} \sim0\farcs7\pm 0\farcs2$).

In order to allow for a direct comparison with pre-KAPA performance, we used the same observational setup as \citet{Nierenberg2014}, acquiring 300\,s exposures in the broad-band K filter ($1.965-2.381\,\mu$m over $1665$ spectral channels) with the largest available pixel scale ($0\farcs1/$pix). This resulted in a $1\farcs6 \times 6\farcs4$ field of view, which could only fit three of the four images in a single pointing. In a cusp configuration, flux ratios within the cusp are usually more robust tracers of substructure perturbations since they probe the lens potential at similar projected radii, so we followed \citet{Nierenberg2014} and chose to ignore the counterimage, focusing on the three cusp images. To keep them in the field of view, we mostly dithered the exposures along the long axis, but used sub-pixel offsets in both directions in order to improve the spatial sampling. 

The data were reduced using the OSIRIS Data Reduction Pipeline \citep[\texttt{OSIRIS DRP},][]{OsirisDRP1, OsirisDRP2}, turning each raw CCD image into rectified, sky-subtracted, and telluric-corrected datacubes. We extensively used the \texttt{QuickLook 3  (ql3)}\footnote{\url{https://github.com/astrodatalab/pyql3}} tool for data visualization during the reduction process. While the quasar image spectra were primarily extracted from the individual exposures (see Section~\ref{sec:B1422_IFS}), we also tried drizzling them into a combined datacube (keeping the native $0\farcs1/$ pixel size) using the routine included in the \texttt{OSIRIS DRP}. We estimated the relative astrometry between exposures by determining the centroid of the brightest quasar image, and set \texttt{pixfrac} = 0.7 to reduce correlated uncertainties in the drizzled image \citep{Avila2015, Shajib2023}.

We will not only compare our flux-ratio measurements (see Section~\ref{sec:B1422_IFS}) to the values reported in \citet{Nierenberg2014}, but also to the results of our own reanalysis of their reduced data. They observed B1422+231 on 2012 June 10 (UT) under excellent conditions (seeing $\sim0\farcs3$), and employed the same observational setup as described above but with sLGS AO corrections. Their nine 300s exposures were reduced in a similar way to ours, except that the final drizzling step was omitted.

\section{J0607-2152 imaging data}
\label{sec:J0607_img}

In this section, we describe how we modeled the imaging data for J0607-2152, starting with the OSIRIS Kp data (Section~\ref{subsec:J0607_img_Kp}), then comparing with the HST data in F814W and F160W (Section~\ref{subsec:J0607_img_HST}). We construct and fit all of our lens models using the publicly available software package \texttt{lenstronomy}\footnote{\url{https://github.com/lenstronomy/lenstronomy}} \citep{Birrer2015, lenstronomy, lenstronomy2}.

\subsection{Lens model for OSIRIS Kp imaging data}
\label{subsec:J0607_img_Kp}

\begin{figure*}
    \centering
    \includegraphics[width=\linewidth]{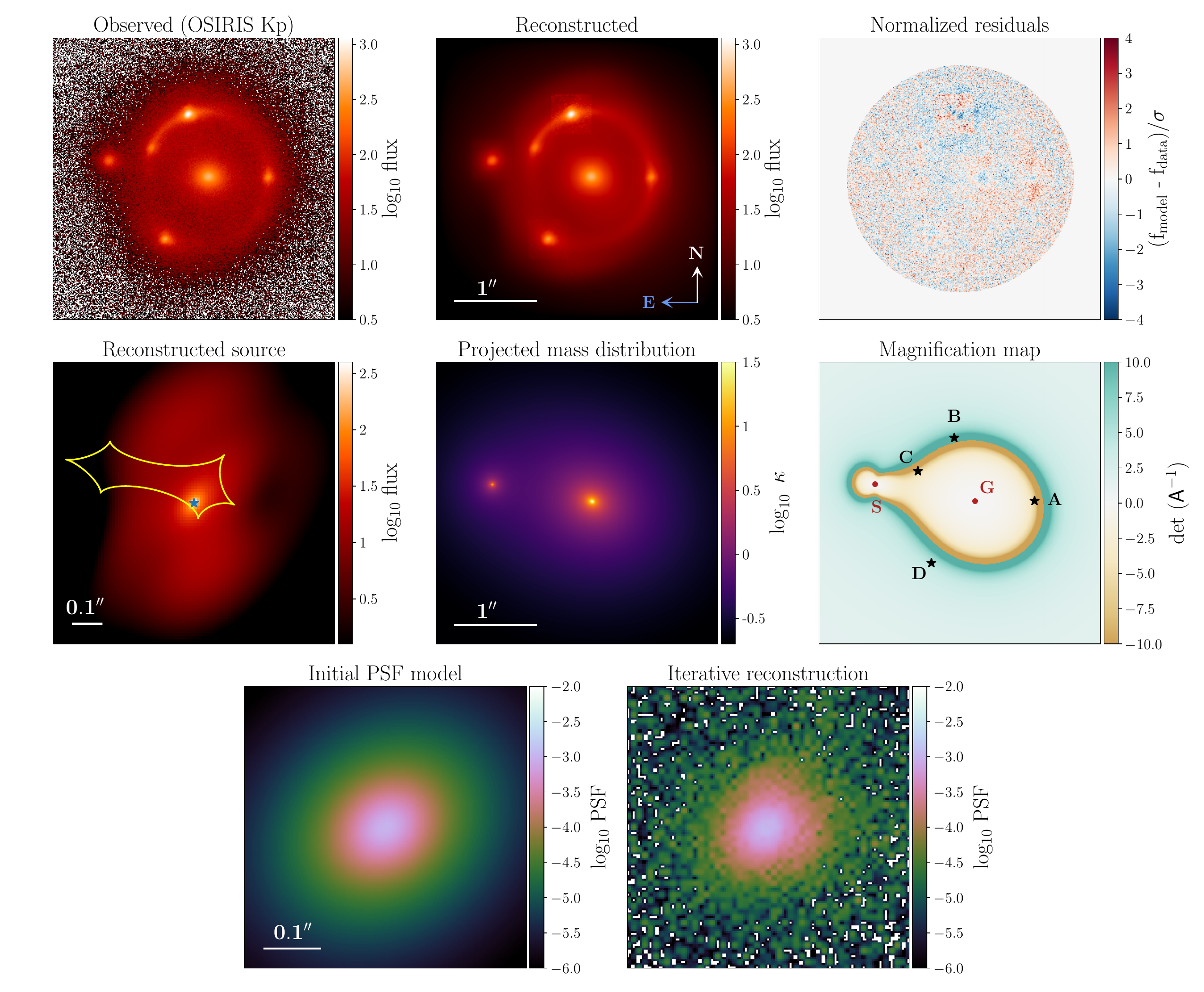}
    \caption{Best-fit lens model for the OSIRIS Kp imaging data of J0607-2152.  \textbf{First row:} (Left) Reduced imaging data. (Middle) Reconstructed light under the best-fit lens model. (Right) Residuals, normalized by the estimated noise map. \textbf{Second row:} (Left) Reconstructed light distribution in the source plane. The caustic and source plane position of the pointlike quasar under the best-fit model are overlaid as a yellow line and a blue star, respectively. (Middle) Unitless convergence profile $\kappa$, i.e., dimensionless projected surface mass density. (Right) Corresponding model for the magnification $\mu = \det(\mathbf{A}^{-1})$ (where $\mathbf{A}$ is the lensing Jacobian). 
    \textbf{Third row:} (Left) Initial PSF estimate (elliptical Moffat), and output of the PSF reconstruction process.}
    \label{fig:J0607_Kp_lensmodel}
    \vspace{0.4cm}
\end{figure*}

\begin{figure*}
    \centering
    \includegraphics[width=\linewidth]{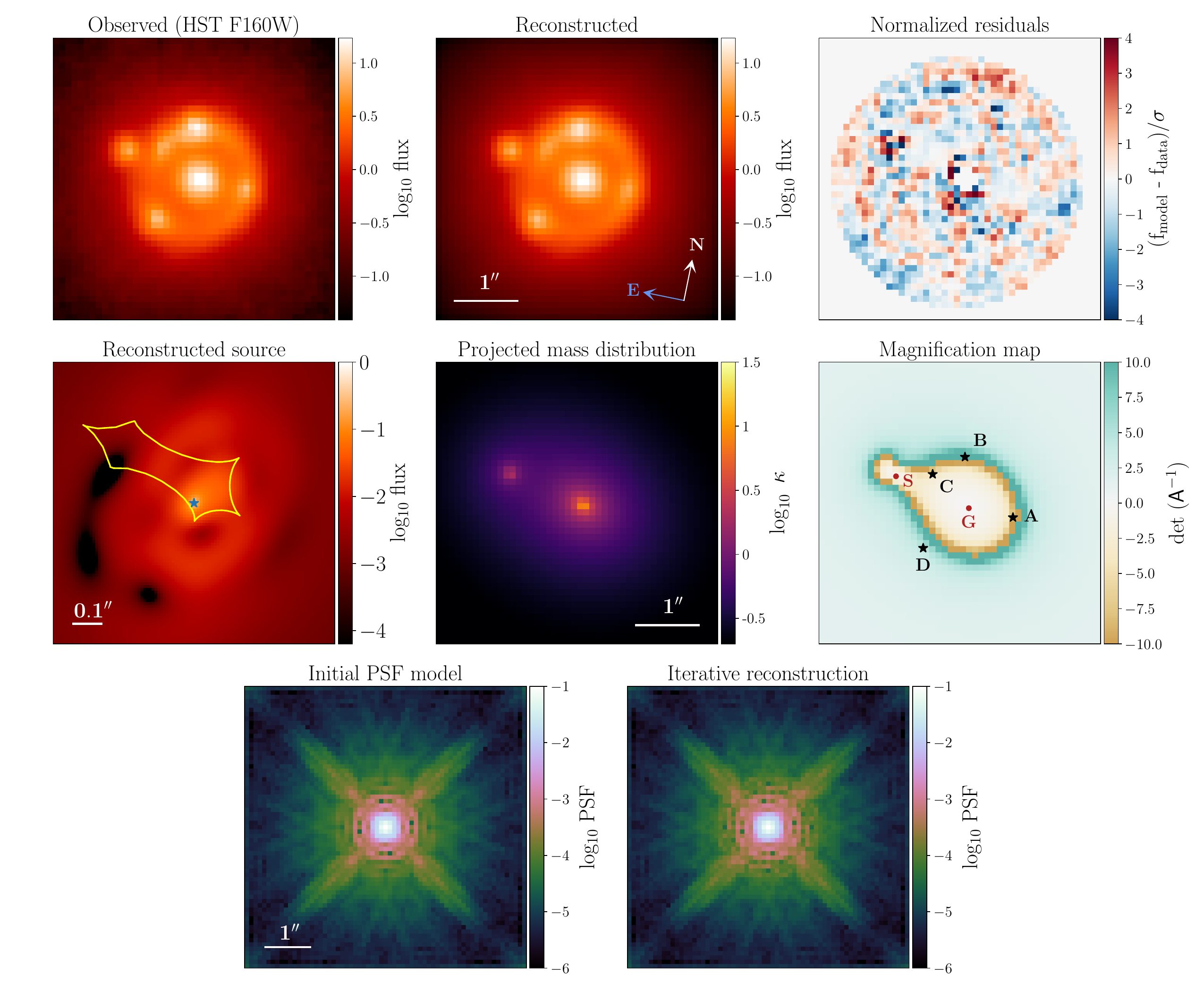}
    \caption{Same as Figure~\ref{fig:J0607_Kp_lensmodel}, but for the HST imaging data data in the F160W filter. The initial PSF estimate is obtained by stacking stars in the field of view.}
    \label{fig:J0607_F160W_lensmodel}
\end{figure*}

For the mass model, we assumed an elliptical power-law \citep[EPL,][]{TessoreMetcalf2015} profile for the convergence (projected surface mass distribution) of the main deflector:

\begin{equation}
    \label{eq:EPL}
    \kappa_{\rm d}(\bm{\theta}) = \frac{2-\gamma_{\rm EPL}}{2} \left( \frac{\theta_E}{\sqrt{q\theta_1^2+\theta_2^2/q}} \right)^{\gamma_{\rm EPL}},
\end{equation}
where $\theta_E$ is the Einstein radius, $0<\gamma_{\rm EPL}<2$ is the logarithmic slope, $0<q\leq1$ is the axis ratio, and the image plane position $\bm{\theta}$ is expressed in a coordinate system $(\theta_1, \theta_2)$ centered on the deflector position $\bm{\theta}_{\rm d}$, and rotated with respect to the reference RA/DEC coordinates by an orientation angle $\phi_q$ such that $\theta_1$ is along the semi-major axis. We also explicitly modeled the nearby satellite galaxy seen $\sim 1\farcs2$ East of the main deflector (see Figures~\ref{fig:J0607_Kp_lensmodel},\ref{fig:J0607_F814W_lensmodel}, and \ref{fig:J0607_F160W_lensmodel}) as a singular isothermal sphere (SIS) convergence profile
\begin{equation}
    \kappa_{\rm sat}(\bm{\theta}) = \frac{\theta_{\rm E, sat}}{2 \| \bm{\theta} - \bm{\theta}_{\rm sat}\|} ,
\end{equation}
and included a residual (constant) shear field \citep[also known as external shear, e.g.,][]{Kormann1994, Keeton1997, Shajib2024}, parametrized with a shear amplitude ${\gamma_{\rm res}}$ and orientation $\phi_\gamma$.

The light distribution from the main deflector was modeled using two concentric elliptical Sérsic profiles \citep{Sersic1963, Sersic1968}:
\begin{equation}
    I(\bm{\theta}) = I_{\rm S} \exp \left(-b_{n_{\rm S}}\left[\left(R/R_{\rm S}\right)^{1/n_{\rm S}}-1\right]\right)
\end{equation}
where $b_{n_{\rm S}}\approx 1.999n_{\rm S}-0.327$, $R =\sqrt{q_{\rm light}\theta_1^{\prime 2}+\theta_2^{\prime 2}/q_{\rm light}}$, $n_{\rm S}$ is the Sérsic index, $R_{\rm S}$ is the half-light radius, $I_{\rm S}$ is the intensity at that radius, {$0<q_{\rm light}\leq1$} is the axis ratio, and $(\theta_1^{\prime}, \theta_2^{\prime})$ are coordinates in a system centered on $\bm{\theta}_{\rm d}$ and rotated by an orientation angle $\phi_{q, \rm light}$ such that $\theta_1^{\prime}$ is along the semi-major axis. The two Sérsic profiles (which represent the galaxy bulge and halo light profiles) share the same ellipticity parameters ($q_{\rm light}, \phi_{q, \rm light}$), and their centroid is shared with the center of the mass distribution. For simplicity, we fixed the Sérsic index of the second component, which has a smaller half-light radius, to $n_{\rm S, 2}=1$ (exponential profile). The light from the satellite galaxy was included as a circular Sérsic with half-light radius $R_{\rm S, sat}$ and a fixed Sérsic index $n_{\rm S, sat}=4$ (de Vaucouleurs profile).

The source light distribution from the quasar host galaxy was modeled using an elliptical Sérsic profile, plus a set of shapelets \citep{Refregier2003, Birrer2015} with scale length $\beta$, a maximum basis order $n_{\rm max}=5$, and a centroid fixed to the center of the Sérsic. The quasar images were fit as four point sources in the image plane, i.e., the positions and fluxes not directly determined by the lens model. The lens equation was effectively enforced by demanding, during the sampling of the lens model parameters, that these image positions map to a common location in the source plane within a $\sim1$ mas uncertainty \citep[e.g.,][]{Birrer2015}. We also assumed that this source plane position coincided with the centroid of the quasar host light distribution.

Following the standard fitting procedure in \texttt{lenstronomy} \citep[e.g.,][]{Shajib2019, Schmidt2023, Sheu2026}, we alternatively optimized the lens model parameters using Particle Swarm Optimization (PSO) to maximize the imaging likelihood, and reconstructed the PSF by iteratively proposing local corrections to the previous PSF estimate \citep{Chen2016}. The PSF was supersampled by a factor of $3$ for higher accuracy in the reconstruction. For the initial PSF estimate, due to the lack of bright stars in the OSIRIS field of view, we fit an elliptical Moffat profile \citep{Moffat1969} to a small region ($\sim6$ pixels around the centroid) around the brightest quasar image, exploiting the fact that the flux contribution from the unresolved quasar emission dominates (relative to the flux from the host galaxy) near the core of the PSF. After finding a satisfactory fit to the imaging data with the PSO/PSF reconstruction procedure, we explored the posterior probability distribution of the model parameters using Markov chain Monte-Carlo (MCMC) sampling with \texttt{emcee} \citep{emcee}. 

One of the known challenges during lens modeling concerns degeneracies among mass model parameters, which can drive the optimization toward unphysical solutions: for instance, in the case of J0607-2152, the PSO or MCMC found good fits to the imaging data where the EPL slope was significantly higher than typically observed in lens galaxies \citep{Auger2010}, and where the satellite's Einstein radius was unrealistically large  compared to estimates based on the Faber-Jackson relation \citep{JWST_LQ_DM_IV}. Usually, these degeneracies can be broken by imposing physical priors on the relevant parameters. In the case of the OSIRIS data, however, because the imaging likelihood is computed over a very large number of pixels, it dominates the posterior and effectively overwhelms the contribution of the prior(s). Given the small number of systems modeled in this work, we avoided this pitfall through trial-and-error and careful incrementation of the model complexity, e.g., fixing the values and/or imposing strict bounds at first for the power-law slope \& Einstein radius of the satellite \citep[informed by previous models, e.g.,][]{JWST_LQ_DM_IV}, then relaxing this assumption once the other parameters had converged. With a larger sample (one modeled, for instance, through an automated pipeline), a more efficient alternative method could be to calculate a ``power posterior" with an appropriately chosen parameter down-weighting the likelihood such that the prior gains relative importance \citep[e.g.,][]{power_lik_1, power_lik_2}.

\begin{deluxetable*}{C|C|C|C}
\tablewidth{\textwidth}
    \tablehead{ & \colhead{OSIRIS Kp (Figure~\ref{fig:J0607_Kp_lensmodel})} & \colhead{HST F160W (Figure~\ref{fig:J0607_F160W_lensmodel})} & \colhead{HST F814W (Figure~\ref{fig:J0607_F814W_lensmodel})}}
    \startdata
        \theta_{\rm E} \ (^{\prime\prime}) & 0.769\pm0.001 & \phantom{-}0.758\pm0.003  & \phantom{-}0.780\pm0.003  \\
         \gamma_{\rm EPL}  &  \phantom{-}2.08 \pm 0.01 & \phantom{-}2.08_{-0.12}^{+0.04} & \phantom{-}2.10_{-0.03}^{+0.05}\\
         q & 0.89\pm0.01  & \phantom{-}0.85\pm0.03  &  \phantom{-}0.92\pm0.03  \\
         \phi_q \ (^\circ)& 55.3\pm0.7\phantom{0}   & \phantom{-}67 \pm 3\phantom{0}  &  \phantom{-}70\pm4\phantom{0} \\     \Delta\alpha_{\rm d}  \ (^{\prime\prime}) & -0.231\pm0.002\phantom{-} & -0.223\pm 0.010 &  -0.224\pm 0.005 \\
         \Delta\delta_{\rm d}  \ (^{\prime\prime}) & -0.795\pm0.002\phantom{-} & -0.784\pm0.010 & -0.791\pm0.005  \\[1pt]
         \hline
         \gamma_{\rm res} & 0.001_{-0.000}^{+0.001} & \phantom{-}0.024_{-0.005}^{+0.007}  & \phantom{-}0.023 \pm 0.007   \\[1pt]
         \phi_\gamma \ (^\circ) & -26.6 \pm 1.4\phantom{-0} & -27_{-16}^{+20}  &  -30 \pm 1\phantom{0}  \\[1pt]
         \hline
         \theta_{\rm E, sat} \ (^{\prime\prime}) & 0.135 \pm 0.002 & \phantom{-}0.16 \pm 0.01  & \phantom{-}0.09 \pm 0.01  \\
         \Delta\alpha_{\rm sat}  \ (^{\prime\prime}) & 0.992\pm0.002 & \phantom{-}1.022\pm0.010  & \phantom{-}0.996\pm0.005  \\
         \Delta\delta_{\rm sat}  \ (^{\prime\prime}) & -0.547\pm0.002\phantom{-} & -0.561\pm0.010  & -0.543\pm0.005  \\
         \hline \hline
         R_{\rm S, 1}  \ (^{\prime\prime}) &  2.32\pm0.03 & \phantom{-}1.3_{-0.2}^{+0.1}  & \phantom{-}0.68_{-0.05}^{+0.09}  \\
         n_{\rm S, 1}  & 3.6\pm0.05 & \phantom{-}4.1_{-0.1}^{+0.2}  & \phantom{-}4.9_{-0.2}^{+0.3}\\
         q_{\rm light}  & 0.84\pm0.01 & \phantom{-}0.93_{-0.02}^{+0.01}   & \phantom{-}0.86\pm0.01  \\
         \phi_{q, \rm light} \ (^\circ)& 64.2 \pm 0.8\phantom{0} & \phantom{-}93 \pm 9\phantom{0}  &  \phantom{-}70\pm2\phantom{0}  \\
         R_{\rm S, 2} \ (^{\prime\prime}) &  0.051 \pm 0.001 & \phantom{-}0.12_{-0.02}^{+0.01}  & \\
         R_{\rm S, sat}  \ (^{\prime\prime}) & 0.09 \pm 0.01 & \phantom{-}0.054 \pm 0.003 & \phantom{-}0.083 \pm 0.005  \\
         \hline \hline
         R_{\rm S, src} \ (^{\prime\prime}) & 0.49 \pm 0.04 & \phantom{-}1.42_{-0.14}^{+0.05}  & \phantom{-}1.10_{-0.06}^{+0.08}  \\
         n_{\rm S, src}  & 6.6 \pm 0.1 & \phantom{-}6.8_{-0.3}^{+0.2}  & \phantom{-}5.8 \pm 0.3  \\
        q_{\rm src}  & 0.71\pm 0.01& \phantom{-}0.88_{-0.14}^{+0.06}   & \phantom{-}0.76_{-0.07}^{+0.05}  \\
         \phi_{q, src} \ (^\circ)& -29.9\pm1.1\phantom{-0} &  -13_{-7}^{+12}  & \phantom{-}38\pm7\phantom{0} \\
         \beta  \ (^{\prime\prime}) & 0.141 \pm 0.002 & \phantom{-}0.13 \pm 0.01 & \phantom{-}0.12 \pm 0.01 \\
         \Delta\alpha_{\rm src} \ (^{\prime\prime}) & -0.066\pm0.002\phantom{-} & -0.028\pm 0.011 & -0.110\pm 0.013\\
         \Delta\delta_{\rm src} \ (^{\prime\prime}) & -0.804 \pm 0.002\phantom{-} & -0.807 \pm 0.010  & -0.764\pm0.013 \\
        \Delta\alpha_{\rm sfr} \ (^{\prime\prime}) &  & & -0.178\pm0.010  \\
         \Delta\delta_{\rm sfr} \ (^{\prime\prime}) &  & & -0.676\pm 0.014 \\
         \hline \hline
        \Delta\alpha_{\rm A}  \ (^{\prime\prime}) & -0.968\pm0.002\phantom{-} & -0.935 \pm 0.011 & -0.955\pm 0.005 \\
         \Delta\delta_{\rm A}  \ (^{\prime\prime}) & -0.802\pm0.002\phantom{-} & -0.785\pm 0.012  & -0.795\pm0.005  \\
        \Delta\alpha_{\rm B}  \ (^{\prime\prime}) & 0.000\pm0.002 & -0.001\pm 0.010 & \phantom{-}0.001\pm0.005  \\
         \Delta\delta_{\rm B}  \ (^{\prime\prime}) & 0.000\pm0.002 & \phantom{-}0.000\pm0.010 & \phantom{-}0.001\pm0.005  \\
        \Delta\alpha_{\rm C}  \ (^{\prime\prime}) &   0.457\pm0.002 & \phantom{-}0.456\pm 0.010 & \phantom{-}0.459\pm0.005 \\
         \Delta\delta_{\rm C}  \ (^{\prime\prime}) & -0.397\pm0.002\phantom{-} & -0.391 \pm 0.012  & -0.393\pm0.005  \\
        \Delta\alpha_{\rm D}  \ (^{\prime\prime}) & 0.326\pm 0.002 & \phantom{-}0.325 \pm 0.012  & \phantom{-}0.320 \pm 0.005  \\
         \Delta\delta_{\rm D} \ (^{\prime\prime}) & -1.532\pm 0.002\phantom{-} &  -1.565 \pm 0.011 & -1.524 \pm 0.005 \\ \hline \hline
     \enddata
     \label{tab:0607_lensmodel}
    %\begin{tablenotes}[flushright, para]
    %\end{tablenotes}
    \caption{Model parameter values and statistical uncertainties for the exploratory lens model of J0607-2152 (estimated with the mean and 16th/84th quantiles of the MCMC samples), built from the OSIRIS imaging data in Kp, and the HST data in F160W and F814W. We omit the following fixed parameters: $n_{\rm S, 2}=1$ and $n_{\rm S, sat}=4$ for the lens light, $n_{\rm max}=5$ for the source shapelets. Position angles  are given in degrees East of North. $\Delta\alpha,  \Delta\delta$ are RA/DEC offsets with respect to the position of the brightest quasar image (image B) in the best-fit lens model. We added a systematic uncertainty on the relative astrometry of 2 mas (resp., 10 mas, 5 mas) for OSIRIS (resp. F160W, F814W), and applied a small rotation between filters to account for position angle inaccuracies (see Appendix~\ref{app:astrometry}). }
\end{deluxetable*}
\vspace{-2\baselineskip}

\begin{deluxetable}{C|C|C|C}[hbtp]
    \tablehead{ & \colhead{OSIRIS Kp} & \colhead{HST F160W} & \colhead{HST F814W}}
    \startdata
         \Delta\Phi_{\rm AB}  & \phantom{-}0.036 _{-0.001}^{+0.002} & \phantom{-}0.050_{-0.004}^{+0.006}  & \phantom{-}0.049\pm0.004  \\ 
        \Delta\Phi_{\rm AC}  & \phantom{-}0.030 _{-0.001}^{+0.002} & \phantom{-}0.042\pm 0.005  & \phantom{-}0.044\pm0.004  \\
        \Delta\Phi_{\rm AD}  & \phantom{-}0.116\pm0.002 & \phantom{-}0.156_{-0.009}^{+0.006}  & \phantom{-}0.120\pm0.008  \\
        \Delta\Phi_{\rm BC}  & -0.006\pm 0.001 & -0.008\pm 0.001  & -0.005\pm0.001 \\
        \Delta\Phi_{\rm BD}  & \phantom{-}0.081\pm0.001 & \phantom{-}0.105\pm 0.005  & \phantom{-}0.071\pm 0.005  \\
        \Delta\Phi_{\rm CD}  & \phantom{-}0.086\pm0.001  & \phantom{-}0.113\pm 0.005  & \phantom{-}0.076\pm 0.006  \\[-10pt]
        & & & \\
        \hline \hline
        & & & \\[-12pt]
        \Delta t_{\rm AB} \ (\si{d})  & \phantom{-1}4.3_{-0.1}^{+0.2} & \phantom{-1}6.0_{-0.7}^{+0.5}\phantom{0} & \phantom{-1}5.9\pm0.5 \\ 
        \Delta t_{\rm AC} \ (\si{d})   & \phantom{-1}3.6_{-0.1}^{+0.2} & \phantom{-1}5.1\pm0.6   & \phantom{-1}5.3\pm0.5   \\
        \Delta t_{\rm AD} \ (\si{d})   & \phantom{-}14.0\pm0.2 & \phantom{-}18.8_{-1.0}^{+0.7}\phantom{0}   & \phantom{-}14.4\pm0.9   \\
        \Delta t_{\rm BC} \ (\si{d})   & \ -0.7\pm0.1 & \ -0.9\pm 0.1\phantom{0}   & \ -0.6\pm0.1  \\
        \Delta t_{\rm BD} \ (\si{d})   & \phantom{-1}9.7\pm0.1 & \phantom{-}12.7\pm 0.5\phantom{0}   & \phantom{-1}8.5\pm0.7  \\
        \Delta t_{\rm CD} \ (\si{d})   & \phantom{-}10.4\pm0.1 & \phantom{-}13.6\pm 0.5\phantom{0}   & \phantom{-1}9.1\pm0.7 \\[-10pt]
        & & & \\
         \hline \hline
     \enddata
    \label{tab:0607_Fermat_pot}
    \begin{tablenotes}[flushright, para]
    \end{tablenotes}
    \caption{Mean values and statistical uncertainties for the Fermat potential differences and time delays between the four quasar images of J0607-2152, estimated from the MCMC samples (i.e., conditional on the exploratory lens model and PSF estimate presented in Section~\ref{sec:J0607_img}). We use the following convention: $\Delta Q_{ij} = Q_i - Q_j$ where $Q$ is either the Fermat potential $\Phi$ or the arrival time $t$, and $i,j\in \{{\rm A,B,C,D}\}$. The time delays are calculated assuming a flat $\Lambda$CDM cosmology with $H_0=70$ km/s/Mpc and $\Omega_{\rm m, 0}=0.3$, and the redshifts reported in Section~\ref{subsec:targets}.}
    \vspace*{-\baselineskip}
\end{deluxetable}
\vspace*{-\baselineskip}

We show the observed data, best-fit model, normalized residuals, reconstructed source, convergence (projected surface mass density) profile, magnification model, and PSF estimates (initial and after reconstruction) in Figure~\ref{fig:J0607_Kp_lensmodel}. In Table~\ref{tab:0607_lensmodel}, we report the mean and statistical uncertainties (in the form of 16th/8th percentile credible intervals) for all of the nonlinear parameters in the lens model, calculated from the MCMC samples. %The joint posterior for the mass model (i.e., the EPL+shear+SIS parameters) is displayed in Figure~\ref{fig:J0607_lensparam_post}.
Using the MCMC samples, we also estimated the posterior probability distribution of quantities relevant for time-delay cosmography (Fermat potential differences between the four quasar images, and time delays under a fiducial cosmology); we 
%show the joint posterior in Figure~\ref{fig:J0607_Fermat_pot_post} and 
report the mean values and uncertainties in Table~\ref{tab:0607_Fermat_pot}. We warn that these calculations also do not account for the mass sheet degeneracy \citep[MSD,][]{Falco1985, SchneiderSluse2013}, which leaves lensing observables (e.g., image positions, shapes, and flux ratios) unchanged while rescaling the predicted Fermat potential differences and  time delays by a common multiplicative factor. Therefore, comparisons of these quantities between lens models, or with observed values \citep[e.g., the measured time-delays from][]{Dux2025} have to allow for a global rescaling. In practice, this degeneracy can be broken for precise cosmography, but this requires non-lensing data such as stellar kinematics
of the main deflector \citep{Shajib2023,TDCOSMO2025, TDCOSMO2026}.

%\textcolor{red}{Better constraints in the arc $\rightarrow$ better constraints on satellite mass ? Cf Devon's paper on WFI2033's JWST NIRCam data\\

We emphasize that, with the exception of the relative astrometry (see Appendix~\ref{app:astrometry}), the uncertainties reported in Tables~\ref{tab:0607_lensmodel} and \ref{tab:0607_Fermat_pot} only represent \textit{statistical} uncertainties under the specific assumptions listed above for the lens model, and with the PSF fixed to its best estimate obtained during the iterative reconstruction. The uncertainties that can be achieved with a cosmography-grade lens model are expected to be significantly larger, since one would need to perform a careful analysis of perturbers \citep{Williams2025,Williams2026}, as well as estimate the potential systematics due to the choice of mass \citep[e.g.,][]{Birrer2020, Shajib2022} and light models \citep[e.g., by varying the source complexity represented by the shapelet basis order,][]{Williams2025, Williams2026}, and in the case of ground-based AO data in particular, due to the uncertainties in the PSF reconstruction. 

We find a reconstructed PSF in Kp that is slightly elongated (see Figure~\ref{fig:J0607_Kp_lensmodel}), with a full width at half-maximum ${\rm FWHM}_x\approx 75$~mas along the semi-major axis and ${\rm FWHM}_y\approx 65$~mas along the semi-minor axis (estimated by fitting an ellipse to the half-maximum contour), and these general characteristics have persisted across the various lens-model fits we attempted. However, while the reconstruction process allows us to estimate a PSF variance map \citep[e.g.,][]{Chen2016}, assessing its impact on lens modeling uncertainties is complex\footnote{For measurements focused on the quasar images (e.g., flux-ratio measurements with IFS data, see Section~\ref{sec:B1422_IFS} and Appendix~\ref{app:B1422_altspec}, or \cite{Paugnat2026}), one can add the PSF uncertainties to the noise map around the point source locations, but for a complete lens model, these uncertainties also need to be accounted for in the lensed arcs.} and would require, for instance, resampling the PSF estimate many times then re-optimizing the lens model for each. We leave this endeavor to future work, as our goal is not to construct a cosmography-grade lens model, but to test the consistency of exploratory models constructed with different data (in OSIRIS Kp, HST F160W, and HST F814W). In that respect, the differences between each are likely more representative of the uncertainties that one can expect from this type of ``first-look'' analysis. A model intended for cosmological inference would benefit from fitting all three bands simultaneously, to mitigate the systematics from each: for example, \cite{Chen2019} showed that combining HST and AO imaging can break degeneracies between the lens light and the PSF in the AO image, and conversely yield tighter constraints on the lens model than HST data alone.

\subsection{Lens models for HST imaging data}
\label{subsec:J0607_img_HST}

\begin{figure*}
    \centering
    \includegraphics[width=\linewidth]{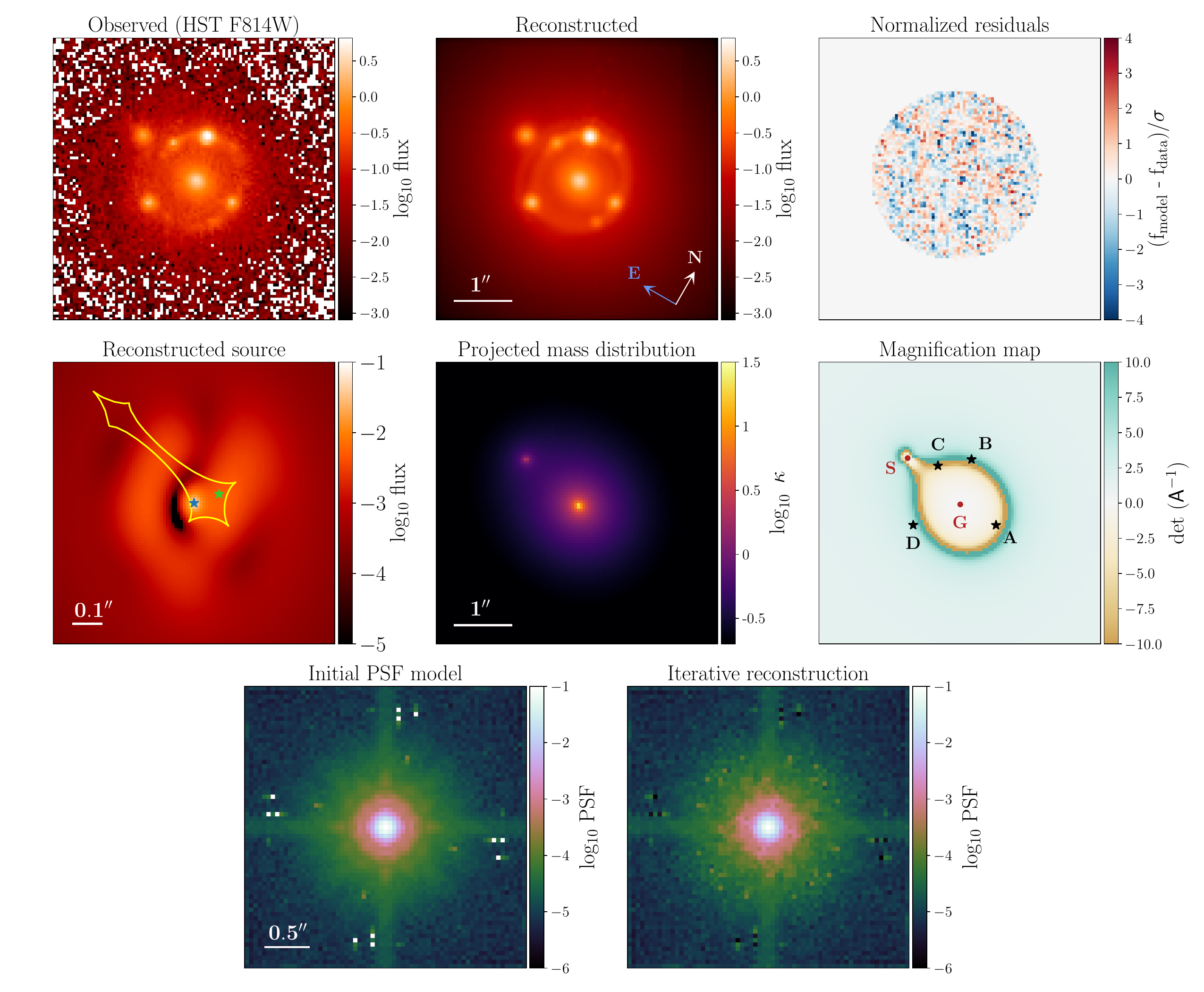}
    \caption{Same as Figures~\ref{fig:J0607_Kp_lensmodel} and \ref{fig:J0607_F160W_lensmodel}, but for the HST imaging data data in the F814W filter. The initial PSF estimate is obtained by stacking stars in the field of view. The location of the second point source (likely a star-forming region) is identified with a green star in the reconstructed source plane.}
    \label{fig:J0607_F814W_lensmodel}
    \vspace{0.1cm}
\end{figure*}

%\begin{figure*}[hbtp]
%    \centering
%\includegraphics[width=\linewidth]{Figures/J0607_lensparams_post.pdf}
%    \caption{Joint posterior probability distribution (estimated with MCMC sampling) for the EPL+shear+SIS parameters used to model the imaging data for J0607-2152 in Kp (red posterior), F160W (green posterior), and F814W (blue posterior). The mean and 16th/84th quantiles of the marginal distributions are reported in Table~\ref{tab:0607_lensmodel}. For the blue and green posteriors, the contours correspond to 39\%, 86\%, and 99\% confidence regions (corresponding to 1, 2, and 3$\sigma$ confidence for a 2D Gaussian distribution). For better visualization and legibility, the red posterior only shows the 99\% confidence region, and contours have been slightly smoothed for all three. \textcolor{red}{REMOVE ASTROMETRY ? astrometric uncertainties are poorly calibrated, should be $\sim 0\farcs006$ for HST ? cf \cite{Schmidt2023}.}}
%\label{fig:J0607_lensparam_post}
%\end{figure*}

%\begin{figure*}[hbtp]
%    \centering
%\includegraphics[width=\linewidth]%{Figures/J0607_Fermat_pot_post.pdf}
%    \caption{Same as Figure~\ref{fig:J0607_lensparam_post}, but for the Fermat potential differences between the quasar images of J0607-2152 predicted by the lens model. The mean and 16th/84th quantiles of the marginal distributions are reported in Table~\ref{tab:0607_Fermat_pot}.}
%\label{fig:J0607_Fermat_pot_post}
%\end{figure*}

For the HST imaging data in F814W and F160W, we report exploratory lens models that are similar to the one presented in Section~\ref{subsec:J0607_img_Kp} for the OSIRIS Kp data. We display the observed data, best-fit model, normalized residuals, reconstructed source, convergence, magnification, and PSF reconstruction in Figures~\ref{fig:J0607_F160W_lensmodel} and \ref{fig:J0607_F814W_lensmodel}. Values and statistical uncertainties for the lens model parameters (resp., the Fermat potential differences and time delays), estimated using the same procedure as in Section~\ref{subsec:J0607_img_Kp}, are presented in Table~\ref{tab:0607_lensmodel} (resp., in Table~\ref{tab:0607_Fermat_pot}).

A few small differences from the OSIRIS Kp model are worth noting. In F814W, we find that a single Sérsic profile provides a sufficiently good fit to the main deflector's light and adopt this simpler parameterization. In F160W, by contrast, residuals persist near the center of the lens galaxy even with the double Sérsic profile, so we masked the central $0\farcs2$. Since the HST field of view is much larger than OSIRIS, the initial PSF estimate was generated by stacking $\sim10$ nearby stars; we also assumed an order 4 rotational symmetry for the PSF reconstruction. To avoid convergence toward unphysical solutions, we imposed a Gaussian prior $\mathcal{N}(2.08, 0.16)$ on the EPL slope, motivated by the observed properties of early-type galaxy strong lenses in the SLACS sample \citep{Auger2010}; this prior is effective for the HST data since the smaller number of pixels (relative to OSIRIS) allows it to meaningfully constrain the posterior, rather than being overwhelmed by the imaging likelihood. Finally, for the F814W image, we included a second quadruply imaged point source in the source light distribution, to account for a faint, compact light source visible in the data, which leaves clear residuals when left unmodeled. Because this feature is detected only in the bluest band, we suspect it corresponds to a star-forming region, and we report its inferred source-plane position with the subscript "sfr" in Table~\ref{tab:0607_lensmodel} (we also show it with a green marker in Figure~\ref{fig:J0607_F814W_lensmodel}).

We find that the lens model parameters (Table~\ref{tab:0607_lensmodel}) are all roughly consistent. In particular, the Einstein radius ($\theta_{\rm E}\approx 0\farcs77$), power-law slope ($\gamma_{\rm EPL}\approx 2.1$) and axis ratio ($q\approx0.9$) of the main deflector seem robustly measured. The relative positions of the quasar images (and of the main deflector) agree, after applying a small rotation between filters to account for inaccuracies in the position angle of the world coordinate system (see Appendix~\ref{app:astrometry}). Conversely, some parameters, including the position angle of the ellipticity, the Einstein radius of the satellite, are more discrepant. A comparison in terms of the reported uncertainties is, however, not especially meaningful, since these only reflect the dispersion of the MCMC samples for a given lens model and a fixed PSF estimate (see Section~\ref{subsec:J0607_img_Kp}), and therefore only capture the statistical component of the error budget. The differences between models rather provide an indication of the systematic uncertainties associated with this kind of exploratory modeling. The Fermat potential differences and time-delay predictions (Table~\ref{tab:0607_Fermat_pot}) also display a consistent behavior, with the same caveat regarding the uncertainties, and the fact that the bands can agree modulo the MSD since the lens models might prefer different scalings of the source plane coordinates. For instance, the values in Table~\ref{tab:0607_Fermat_pot} for F160W seem systematically larger than in Kp; a mass-sheet tranform (MST) with $\lambda\approx0.75$ would make them fully consistent.

Notably, the disagreement between values inferred from the AO and the HST data is not systematically larger than the discrepancies observed between F814W and F160W. This suggests that AO imaging can provide valuable constraints without introducing systematics much larger than those already present when modeling multi-band HST data. Future work will need to construct cosmography-grade models and compare them across a large number of systems to robustly quantify the level of systematics for that type of work.

\section{J0818 imaging data}
\label{sec:J0818_img}

\begin{figure*}
    \centering
    \includegraphics[width=\linewidth]{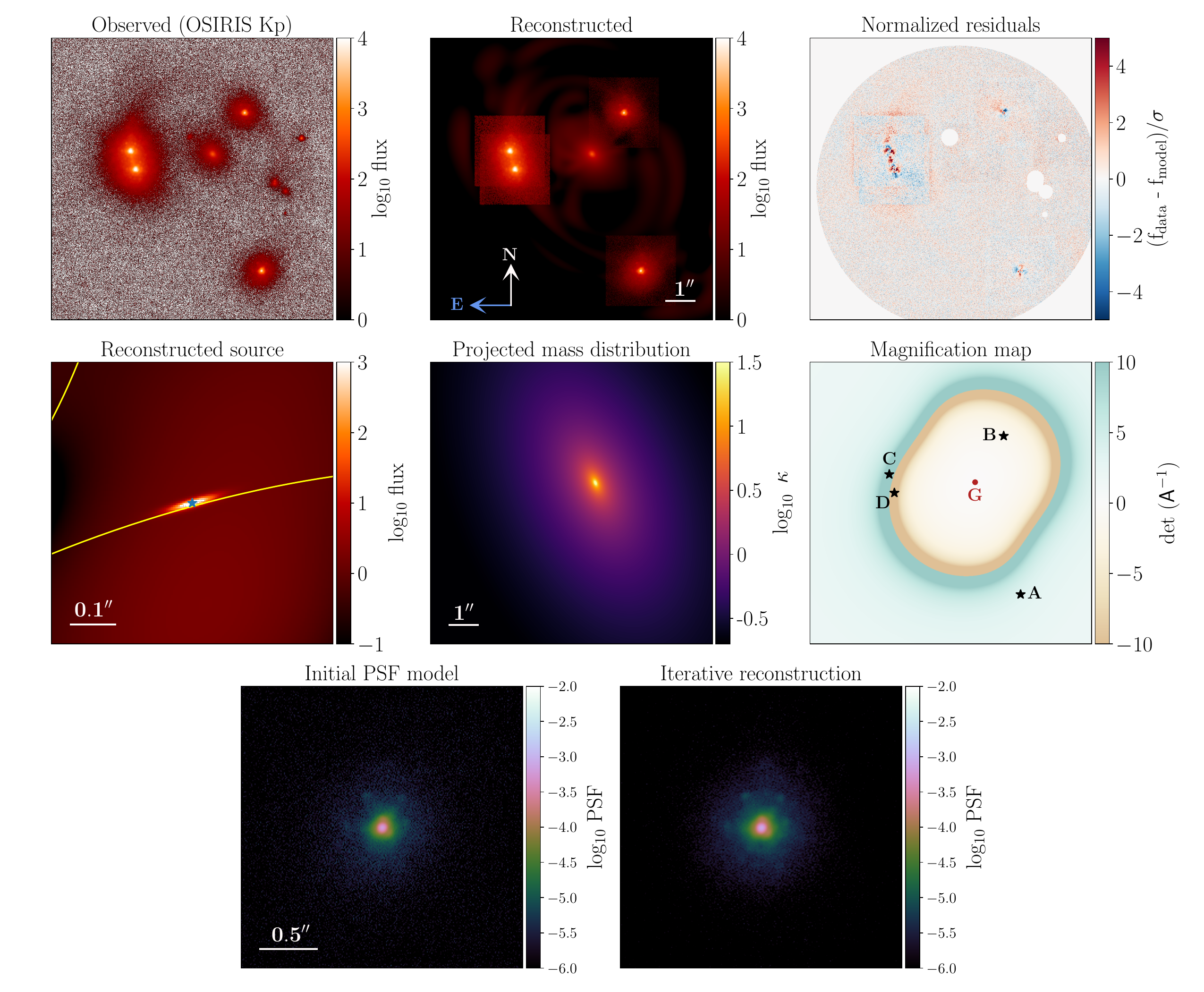}
    \caption{Same as Figure~\ref{fig:J0607_Kp_lensmodel}, but for the OSIRIS Kp imaging data of J0818-2613. The initial PSF estimate is a simple cutout around image A.}
    \label{fig:J0818_Kp_lensmodel}
    \vspace{\baselineskip}
\end{figure*}

%In the end did noy use \texttt{JAXtronomy} \citep{JAXtronomy} since the solvers are not implemented yet...

For the OSIRIS Kp imaging data of J0818-2613, we adopted the following components: an EPL+shear lens model, a single elliptical Sérsic for the lens light distribution\footnote{We did not require the centroids of the mass and light profiles to coincide like in \citet{Schmidt2023}.}, four point sources in the image plane for the unresolved quasar, and for the source light distribution, two elliptical Sérsic profiles each jointly centered with a set of $n_{\rm max}=5$ shapelets. One of the Sérsic+shapelets profile, jointly centered with the quasar, was intended to capture the small, highly magnified arc ($\sim$ mas scales in the source plane) seen between the two merging images of the fold, which corresponds to source plane positions very close to the caustic (see Figure~\ref{fig:J0818_Kp_lensmodel}) ; the other Sérsic+shapelets was added to model a more extended ($\sim0\farcs1$ scales in the source plane) component observed, for instance, as a faint arc North of the merging images (see Figure~\ref{fig:J0818_Kp_lensmodel}). Although several small, luminous objects are seen in the vicinity of the lensing galaxy and may indicate a complex environment, we simply mask them when modeling the image, rather than including them in the mass model, to allow a direct comparison with the model presented by \citet{Schmidt2023}. 

\begin{deluxetable}{C|C|C}[hbtp]
    \tablehead{ & \colhead{OSIRIS Kp (this work)} & \colhead{ \citet{Schmidt2023}}} 
    \startdata
        \theta_{\rm E} \ (^{\prime\prime}) & 2.905\pm0.001  & 2.896\pm0.001  \\
         \gamma_{\rm EPL}  &  2.025 \pm 0.003 & 2.07\pm0.01  \\
         q & 0.562\pm 0.002  &  0.60 \pm 0.01 \\
         \phi_q \ (^\circ)& 23.5\pm0.1\phantom{0}   &  14.0_{-0.6}^{+1.1} \\[1pt]
         \Delta\alpha_{\rm d}  \ (^{\prime\prime}) & -3.013 \pm 0.003\phantom{-} & -2.892 \pm 0.006\phantom{-}  \\
         \Delta\delta_{\rm d}  \ (^{\prime\prime}) & -0.355 _{-0.002}^{+0.005}\phantom{-} & -0.182 \pm 0.006\phantom{-} \\[2pt]
         \hline
         \gamma_{\rm res} & 0.332\pm0.001  & 0.317_{-0.002}^{+0.003}  \\
         \phi_\gamma \ (^\circ) & 34.4\pm0.1\phantom{0}   &  30.3\pm0.1\phantom{0} \\[2pt]
        \hline \hline
         &  & \textrm{(F160W)}  \\
         R_{\rm S}  \ (^{\prime\prime}) & 0.68\pm0.02  & 2.43_{-0.03}^{+0.01}  \\
         n_{\rm S}  & 6.0\pm0.1  & \phantom{0}=4 \\
         q_{\rm light}  & 0.76\pm0.01  & 0.70 \pm 0.01 \\
         \phi_{q, \rm light} \ (^\circ)& 47.4\pm0.7  &  40.8_{-0.4}^{+0.6} \\
        \Delta\alpha_{\rm light}  \ (^{\prime\prime}) & -2.891\pm0.001 & -2.892 \pm 0.006\phantom{-}  \\
         \Delta\delta_{\rm light}  \ (^{\prime\prime}) & -0.186 \pm 0.002 & -0.182 \pm 0.006\phantom{-} \\[2pt]
         \hline \hline
         &  & \textrm{(F160W)} \\
         R_{\rm S, src} \ ({\rm mas}) & 1 \pm 1  & 10 \pm 10 \\
         n_{\rm S, src}  & 2.72\pm0.05  & 0.50 \pm 0.01  \\
        q_{\rm src}  &  0.165\pm0.002  &  \\
         \phi_{q, src} \ (^\circ)&  -72.2\pm0.1\phantom{-0}   &  \\
         \beta \textrm{ (mas)} &  2\pm1   &   \\
         n_{\rm max}  &  =10  &  \\
         \Delta\alpha_{\rm src} \ (^{\prime\prime}) & -2.915\pm 0.002\phantom{-}  &   \\
         \Delta\delta_{\rm src} \ (^{\prime\prime}) & -0.933\pm 0.002\phantom{-}  &  \\
         R_{\rm S, src 2} \ (^{\prime\prime}) & 2.97^{+0.07}_{-0.03}  &  \\
         n_{\rm S, src 2}  & 4.1 \pm 0.1 &  \\
        q_{\rm src2}  &  0.52\pm0.01  &  \\
         \phi_{q, src2} \ (^\circ)&  -61.7\pm0.5\phantom{-}   &  \\
         \beta_2\ (^{\prime\prime}) &  0.460 \pm 0.003   & 0.724^{+0.008}_{-0.001} \\
         n_{\rm max, 2}  &  =10 &   =6 \\
         \Delta\alpha_{\rm src 2} \ (^{\prime\prime}) & -3.427\pm 0.004\phantom{-}  &  -3.074\pm 0.006\phantom{-} \\
         \Delta\delta_{\rm src 2} \ (^{\prime\prime}) & -0.785\pm 0.005\phantom{-}  & -0.828\pm 0.006\phantom{-}
         \\[2pt]
         \hline \hline
         \Delta\alpha_{\rm A}  \ (^{\prime\prime}) & -4.502\pm 0.002\phantom{-}  & -4.498\pm 0.006\phantom{-} \\
         \Delta\delta_{\rm A}  \ (^{\prime\prime}) & -4.350\pm 0.002\phantom{-}  & -4.348\pm 0.006\phantom{-}  \\
        \Delta\alpha_{\rm B}  \ (^{\prime\prime}) & -4.063\pm 0.002\phantom{-}  & -4.052\pm 0.006\phantom{-}  \\
         \Delta\delta_{\rm B}  \ (^{\prime\prime}) & 1.237\pm 0.002  &  1.237 \pm 0.006\\
        \Delta\alpha_{\rm C}  \ (^{\prime\prime}) & 0.000\pm 0.002  & 0.000\pm 0.006  \\
         \Delta\delta_{\rm C}  \ (^{\prime\prime}) & 0.000\pm 0.002  & 0.000\pm 0.006  \\
        \Delta\alpha_{\rm D}  \ (^{\prime\prime}) & -0.161\pm 0.002\phantom{-}  & -0.156\pm 0.006\phantom{-}  \\
         \Delta\delta_{\rm D} \ (^{\prime\prime}) & -0.654\pm 0.001\phantom{-}  & -0.671\pm 0.006\phantom{-} \\ \hline \hline
     \enddata
    \label{tab:0818_lensmodel}
    \begin{tablenotes}[flushright, para]
    \end{tablenotes}
    \caption{Same as Table~\ref{tab:0607_lensmodel}, but for J0818-2613. We compare the lens model parameters newly derived from our OSIRIS Kp imaging with those of \citet{Schmidt2023}, who performed a simultaneous fit to HST data in F475X, F814W, and F160W. For the lens light and source light, we only show their values in F160W, since it is the closest filter in wavelength to Kp.
    $\Delta\alpha,  \Delta\delta$ are RA/DEC offsets with respect to the position of the brightest quasar image (image C) in the best-fit model. We added a 2 mas systematic astrometric uncertainty for OSIRIS, and applied a small rotation to account for position angle inaccuracies (see Appendix~\ref{app:astrometry}).}
\end{deluxetable}

\begin{deluxetable}{C|C|C}[hbtp]
    \tablehead{ & \colhead{OSIRIS Kp (this work)} & \colhead{ \citet{Schmidt2023}} }
    \startdata
         \Delta\Phi_{\rm AB}  & -4.211^{+0.021}_{-0.026}  & -4.768^{+0.086}_{-0.051}   \\[1pt] 
        \Delta\Phi_{\rm AC}  & -1.348\pm 0.006 & -1.545^{+0.018}_{-0.012}   \\[1pt] 
        \Delta\Phi_{\rm AD}  & -1.352\pm 0.006 & -1.548^{+0.018}_{-0.012}    \\[1pt] 
        \Delta\Phi_{\rm BC}  & \phantom{-}2.862^{+0.020}_{-0.015}  & \phantom{-}3.223^{+0.027}_{-0.043}   \\[1pt] 
        \Delta\Phi_{\rm BD}  & \phantom{-}2.859^{+0.020}_{-0.014}  & \phantom{-}3.220^{+0.027}_{-0.043}  \\[1pt] 
        \Delta\Phi_{\rm CD}  & -0.003\pm 0.001  & -0.003\pm 0.011 \\[1pt] 
        \hline \hline
        \multicolumn{3}{c}{\textrm{source redshift $z_{\rm s} = 2.164$ and lens redshift $z_{\rm d} = 0.5$}}\\
         \hline
        \Delta t_{\rm AB} \ (\si{d})  & -342.2^{+1.7}_{-2.1}   & -387.5^{+7.0}_{-4.1}    \\[1pt]  
        \Delta t_{\rm AC} \ (\si{d})   & -109.6 \pm 0.5 & -125.5^{+1.4}_{-1.0}  \\[1pt] 
        \Delta t_{\rm AD} \ (\si{d})   & -109.8 \pm 0.5   & -125.8^{+1.4}_{-1.0}   \\[1pt] 
        \Delta t_{\rm BC} \ (\si{d})   & \phantom{-}232.6^{+1.6}_{-1.2}  & \phantom{-}262.0^{+2.2}_{-3.5} \\[1pt] 
        \Delta t_{\rm BD} \ (\si{d})   & \phantom{-}232.3^{+1.6}_{-1.2}  &  \phantom{-}261.7^{+2.2}_{-3.5} \\[1pt] 
        \Delta t_{\rm CD} \ (\si{d})   & -0.3\pm 0.1  & -0.3\pm 0.9 \\[1pt] 
         \hline \hline
         \multicolumn{3}{c}{\textrm{source redshift $z_{\rm s} = 2.155$ and lens redshift $z_{\rm d} = 0.866$}}\\
         \hline
        \Delta t_{\rm AB} \ (\si{d})  & -775.8^{+3.9}_{-4.8}  &   \\[1pt]  
        \Delta t_{\rm AC} \ (\si{d})   & -248.4\pm 1.1 &  \\[1pt] 
        \Delta t_{\rm AD} \ (\si{d})   & -249.0\pm 1.1 &  \\[1pt] 
        \Delta t_{\rm BC} \ (\si{d})   & \phantom{-}527.4^{+3.7}_{-2.7}  & \\[1pt] 
        \Delta t_{\rm BD} \ (\si{d})   & \phantom{-}526.8^{+3.7}_{-2.7}   &   \\[1pt] 
        \Delta t_{\rm CD} \ (\si{d})   & -0.6\pm0.1  & \\[1pt] 
     \enddata
    \label{tab:0818_Fermat_pot}
    \begin{tablenotes}[flushright, para]
    \end{tablenotes}
    \caption{Same as Table~\ref{tab:0607_Fermat_pot}, but for the J0818-2613 lens models. \citet{Schmidt2023} only report quantities relative to image A, so the uncertainties on BC, BD and CD are only estimated (e.g., for BC, we take half of the quadrature sum of the uncertainty on AB and on AC). The time delays are calculated assuming a flat $\Lambda$CDM cosmology with $H_0=70$ km/s/Mpc, $\Omega_{\rm m, 0}=0.3$, and two different combinations for the redshifts (one to compare with \citet{Schmidt2023}, the other with the most recent measurements, see Section~\ref{subsec:targets}). The values and (statistical) uncertainties are conditional on the adopted lens and PSF models.}
    \vspace*{-3.15\baselineskip}
\end{deluxetable}
\vspace*{-2\baselineskip}

Because the quasar is much brighter than other components, the quality of the fit is dominated by the point-source parameters and PSF, hampering the convergence of the other model parameters. We circumvented this issue by following the following steps:

\renewcommand{\labelenumi}{(\roman{enumi})}
\begin{enumerate}
    \item We first fit the lens light Sérsic profile on a smaller ($\sim 2^{\prime\prime}\times 2^{\prime\prime}$) cutout containing only the main deflector galaxy light (masking the closest satellite). Since that component is well separated from the quasar and lensed source light, we assumed that the lens light parameters were essentially independent from the other model parameters, so we estimated their posterior distribution with MCMC sampling on this smaller cutout and fixed them to their best-fit values for all subsequent steps.  
    \item On a larger cutout encompassing the full lensed system (see Figure~\ref{fig:J0818_Kp_lensmodel}), we jointly fit the point source positions and EPL+shear parameters (enforcing the lens equation), omitting the extended source light from the quasar host.
    \item Fixing the lens model parameters to the values from step~(ii), we added the first source light component (elliptical Sérsic + $n_{\rm max}=5$ shapelets with $\sim $mas scales), to represent the highly magnified arc seen between the two merging images of the fold (see Figure~\ref{fig:J0818_Kp_lensmodel})
    \item We freed all of the parameters that were fixed in step (iii) and re-optimized all parameters jointly.
    \item We added a second Sérsic + shapelets combination, initialized with larger ($\sim0\farcs1$) angular scales, starting at a source plane location that traces to the faint extended arc in the image plane. After reoptimizing the model parameters, we explored the posterior with MCMC sampling.
\end{enumerate}

Rather than using an analytical fit, we normalized a 250\,pix square cutout around image A to employ as our initial PSF estimate, leveraging the fact that it is isolated from the other quasar images and the lensing galaxy, and that the quasar completely outshines its host galaxy. Step (i) was performed assuming this initial PSF model; for all subsequent steps, we alternated between iterations of PSF reconstruction and PSO fitting of the model parameters (as in Section~\ref{sec:J0607_img}). In the end, we find that the reconstructed PSF is very close to the initial guess (see Figure~\ref{fig:J0818_Kp_lensmodel}), with a relatively symmetric core, and we estimate a $\sim 60$~mas FHWM. To estimate the posterior on lens light parameters more reliably, we reiterated step (i) using this final PSF at the end of the procedure.

We display the best-fit model resulting from the procedure described above in Figure~\ref{fig:J0818_Kp_lensmodel}. The image positions and the general features of the data (faint, lensed extended emission North of the merging images, highly magnified arc between them) are well recovered, although some residuals remain near the merging images; it is difficult to reduce them further given the very high signal-to-noise ratio. The mean and statistical uncertainties for the nonlinear lens model parameters, calculated from the MCMC samples of step (v) and repeated step (i), are reported in Table~\ref{tab:0818_lensmodel}. The Fermat potential differences and time delays are reported in Table~\ref{tab:0818_Fermat_pot}; we calculated the time-delays with the redshifts assumed in \citet{Schmidt2023} for direct comparison, as well as with the more recently measured values \citep[in particular, the lens redshift $z_{\rm d} = 0.866$ from][]{Mozumdar2023}. We reiterate that the lens models presented in this work \citep[and similarly, in ][]{Schmidt2023} are only intended to be exploratory; in particular, we expect the uncertainties in true cosmography-grade models to be significantly larger, as they have to account for various sources of potential systematics ignored here.

To avoid convergence toward nonphysical solutions, we followed \citet{Schmidt2023} and imposed strict priors on the axis ratio and position angle of the EPL profile, informed by the lens light distribution and based on the observed properties of the SLACS sample. Specifically, we discarded solutions that didn't meet the following criteria: $q \geq q_{\rm light}+0.15$ (the mass cannot be much more elongated than the light), $| \phi_q -  \phi_{q,\rm light}| \leq 10 + \frac{5}{1-q_{\rm light}}$ (the mass and light semi-major axes must be roughly aligned), and $\gamma_{\rm res}\leq 0.35$ (the external shear cannot be too large). Despite these precautions, we find, similarly to \citet{Schmidt2023}, that the EPL+shear model can successfully reproduce the image position and imaging data, but to the price of an abnormally high shear amplitude and of a mass axis ratio close to the lower limit imposed by the prior (see Table~\ref{tab:0818_lensmodel}). Since the shear and ellipticity PA are quite similar, this might be a result of the known degeneracy affecting those two parameters \citep[e.g.,][]{Fleury2021}. It could also be an indication that the lens model is not sophisticated enough to capture a complex mass distribution, in particular since several potential perturbers are directly visible close (in projection) to the main deflector. Since the goal here was to compare to the existing model from \citet{Schmidt2023}, we leave the task of explicitly including those small perturbers in the mass model to future work.

\setlength{\skip\footins}{0.4cm}

Similar to J0607-2152 (see Section~\ref{sec:J0607_img}), we find that the lens model parameters reported in Table~\ref{tab:0818_lensmodel} are roughly consistent\footnote{One exception is the position of the EPL mass distribution; the discrepancy can be explained by the fact that \citet{Schmidt2023} assumed a joint position with the lens light centroid, while we allowed offsets between the two.\vspace{-0.2cm}} ($\theta_{\rm E}\approx 2\farcs90$, $\gamma_{\rm EPL}\approx 2.0-2.1$, $q\approx0.6$, $\phi_q\approx15-20^\circ$, $\gamma_{\rm res}\approx0.3$, $\phi_\gamma\approx30^\circ$), but not within the tight statistical uncertainties inferred from the MCMC samples.
Again, this is unsurprising,  given that these uncertainties neglect systematics arising from PSF reconstruction and lens modeling assumptions; in that sense, the difference between our lens model and that of \citet{Schmidt2023} is an indication of the systematic uncertainties associated with the exploratory approach employed in both works. The Fermat potential differences and predicted time-delays (see Table~\ref{tab:0818_Fermat_pot}) have a consistent behavior, with values that are systematically lower for the model built with OSIRIS data. The MSD could explain this shift, since a MST with $\lambda\approx0.88$ brings all the values in good agreement.

\section{HSC~J1501+4221 imaging data}
\label{sec:HSCJ1501_img}
%\textcolor{red}{(+spectroscopy ?)}

\begin{figure*}
    \centering
    \includegraphics[width=\linewidth]{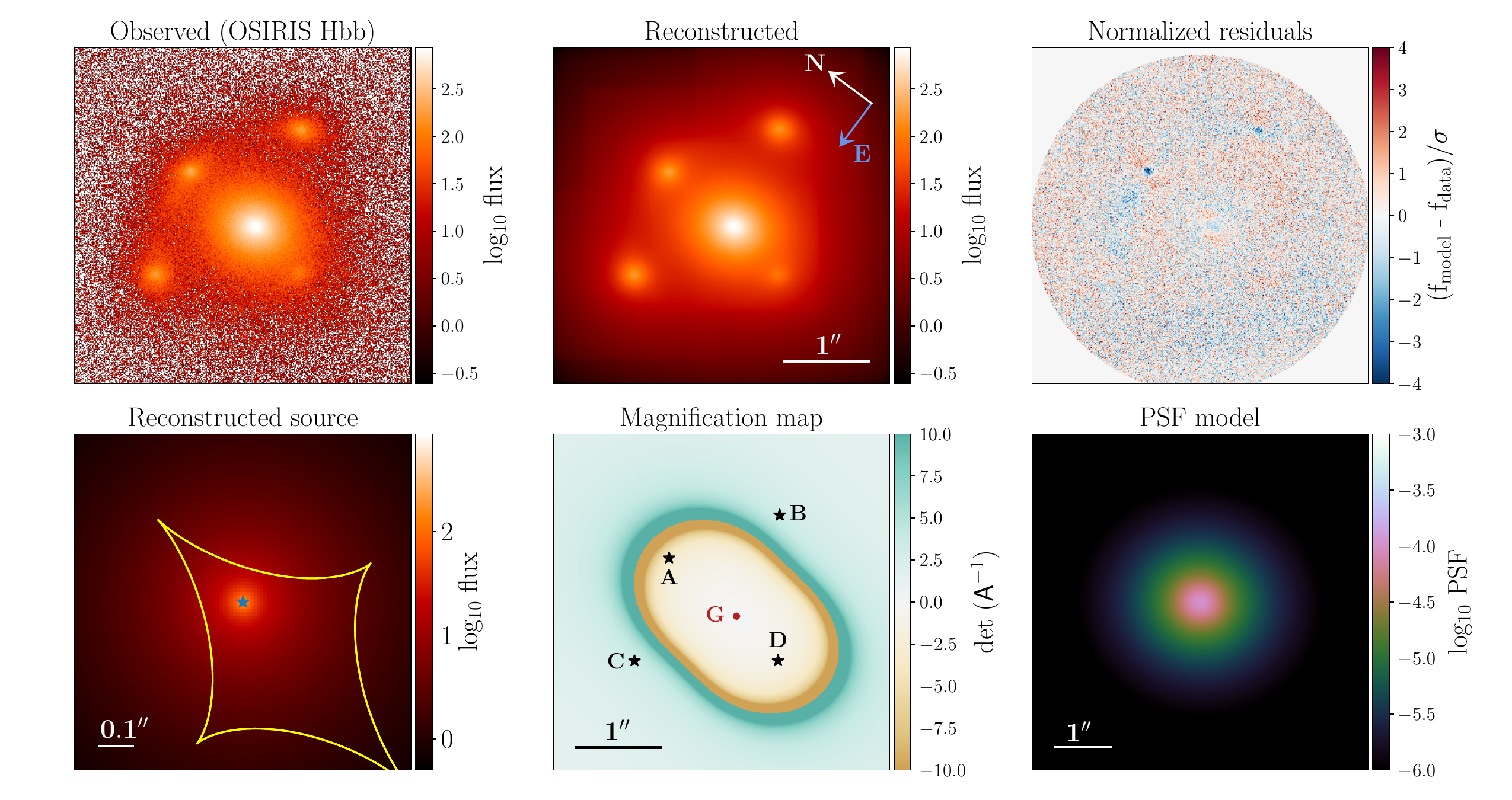}
    \caption{Lens model for the OSIRIS Hbb imaging data of HSC~J1501+4221. The first five panels are similar to Figures~\ref{fig:J0607_Kp_lensmodel}-\ref{fig:J0818_Kp_lensmodel}. The bottom right panel shows the elliptical Moffat profile used as a PSF model.}
    \label{fig:J1501_Hbb_lensmodel}
    \vspace{0.3cm}
\end{figure*}

The OSIRIS imaging data for HSC~J1501+4221 differ in several respects from those reported above for J0607–2152 and J0818–2613. First, the observations were obtained in H-band, where the performance of AO corrections is intrinsically lower than in Kp, since the wavefront phase error is inversely proportional to the wavelength \citep[e.g.][]{vanDam04}. Second, tip-tilt sensing was performed in the near-infrared using TRICK, guided on a particularly faint star (K = 15.7). As a consequence, the resulting data has a more extended point spread function, which results in lower quality images compared to the other two systems, with reduced angular resolution and lower signal-to-noise ratio in the arcs. Our objective in including this system is precisely to test whether valuable lens modeling constraints can still be obtained when the AO system is operating in a low-performance regime.

We modeled that imaging data with the following components: an EPL+shear lens model, two concentric elliptical Sérsic profiles (sharing the same axis ratio and PA) for the lens light, four point sources for the quasar images, and a \textit{circular} Sérsic (without shapelets) for the extended emission from the quasar host. To avoid degeneracies, we imposed the same prior constraints from \citet{Schmidt2023} as in Section~\ref{sec:J0818_img}, on the axis ratio and PA difference between the mass and light of the main deflector, and on the amplitude of the external shear. The PSF was estimated by fitting an elliptical Moffat profile to the core of the brightest quasar image (image A). We attempted to follow the PSF reconstruction procedure described in Section~\ref{subsec:J0607_img_Kp}, but found that it did not improve the fit in any meaningful way, so we directly used this estimate as our PSF model. The observed image, reconstructed light under the best-fit model, normalized residuals, reconstructed source, magnification model, and PSF model are displayed in Figure~\ref{fig:J1501_Hbb_lensmodel}. The mean values and uncertainties for the model parameters are reported in Table~\ref{tab:1501_lensmodel}, and the Fermat potential differences and time delays in Table~\ref{tab:1501_Fermat_pot}; those quantities are estimated with MCMC sampling as in Sections~\ref{sec:J0607_img} and \ref{sec:J0818_img}.

\begin{deluxetable}{CCCC}[hbtp]
    \tablehead{
\colhead{OSIRIS Hbb} & \colhead{ (this work) } & \nocolhead{} &  \nocolhead{ } }
    \startdata
        \theta_{\rm E} \ (^{\prime\prime}) & $1.058\pm0.001$ & \gamma_{\rm EPL}  &  $2.00\pm0.01$ \\
        q & $0.82\pm0.02$ & \phi_q \ (^\circ)& $16\pm2$\phantom{0} \\
        \Delta\alpha_{\rm d} \ (^{\prime\prime}) & \phantom{-}0.078\pm0.003   &
         \Delta\delta_{\rm d} \ (^{\prime\prime}) & -1.050\pm0.004 \\
        \hline
      \gamma_{\rm res} &  $0.177\pm0.005$  & \phi_\gamma \ (^\circ) & $73.2\pm1.0$\phantom{0}  \\
         \hline \hline
        R_{\rm S, 1}  \ (^{\prime\prime}) & 0.41 \pm 0.02 & n_{\rm S, 1}  & 8.5\pm 0.1 \\
        R_{\rm S, 2} \ (^{\prime\prime}) & 0.17\pm 0.01 & n_{\rm S, 2}  & =1 \\
         q_{\rm light} & 0.75 \pm 0.01  & \phi_{q, \rm light} \ (^\circ) & 13.8\pm1.3\phantom{0} \\[3pt]
        \hline \hline
         R_{\rm S, src} & \phantom{-}0.85\pm0.01 & n_{\rm S, src} & 5.0\pm0.1 \\
         \Delta\alpha_{\rm src} \ (^{\prime\prime}) & -0.100\pm 0.005  &
         \Delta\delta_{\rm src} \ (^{\prime\prime}) & -0.995\pm0.006  \\[3pt]
        \hline \hline
         \Delta\alpha_{\rm A} \ (^{\prime\prime}) & \phantom{-}0.001\pm0.002  &
         \Delta\delta_{\rm A} \ (^{\prime\prime}) & \phantom{-}0.000\pm0.002   \\
        \Delta\alpha_{\rm B} \ (^{\prime\prime}) & -1.186\pm0.002  &
         \Delta\delta_{\rm B} \ (^{\prime\prime}) & -0.746\pm0.002   \\
         \Delta\alpha_{\rm C} \ (^{\prime\prime}) & \phantom{-}1.217\pm0.002  &
         \Delta\delta_{\rm C} \ (^{\prime\prime}) & -0.397\pm0.002   \\
        \Delta\alpha_{\rm D} \ (^{\prime\prime}) & \phantom{-}0.205\pm0.002  &
         \Delta\delta_{\rm D} \ (^{\prime\prime}) & -1.754\pm0.002  \\
     \enddata
    \label{tab:1501_lensmodel}
    \begin{tablenotes}[flushright, para]
    \end{tablenotes}
    \caption{ Same as Table~\ref{tab:0607_lensmodel} and \ref{tab:0818_lensmodel}, but for the model of the OSIRIS Hbb imaging data for HSC~J1501+4221 presented in this work. $\Delta\alpha, \Delta\delta$ are RA/DEC offsets with respect to the position of the brightest image (image A) in the best-fit model, and we added a 2 mas systematic astrometric uncertainty.}
    \vspace*{-2\baselineskip}    
\end{deluxetable}

\begin{deluxetable}{LR|LR}[hbtp]
    \tablehead{ \colhead{OSIRIS Hbb}  & \colhead{(this work) \quad} & \nocolhead{} & \nocolhead{} }
    \startdata
         \Delta\Phi_{\rm AB} \quad & 0.121 \pm 0.003 &  
        \Delta\Phi_{\rm AC} \quad & 0.083 \pm 0.002  \\
        \Delta\Phi_{\rm AD} \quad & -0.344 \pm 0.006  &
        \Delta\Phi_{\rm BC} \quad & -0.038 \pm 0.002  \\
        \Delta\Phi_{\rm BD} \quad & -0.465 \pm  0.008 &
        \Delta\Phi_{\rm CD} \quad & -0.427 \pm  0.007  \\
        \hline \hline
        \Delta t_{\rm AB} \ (\si{d})  \quad & \phantom{-1}4.5 \pm 0.1&
        \Delta t_{\rm AC} \ (\si{d}) \quad & \phantom{-1}3.1 \pm 0.1\\
        \Delta t_{\rm AD} \ (\si{d})  \quad & -12.7\pm 0.3&
        \Delta t_{\rm BC} \ (\si{d})  \quad & -1.4\pm 0.1\\
        \Delta t_{\rm BD} \ (\si{d})  \quad & -17.2\pm 0.3&
        \Delta t_{\rm CD} \ (\si{d})  \quad & -15.8 \pm 0.3\\
         \hline \hline
     \enddata
    \label{tab:1501_Fermat_pot}
    \begin{tablenotes}[flushright, para]
    \end{tablenotes}
    \caption{Same as Tables~\ref{tab:0607_Fermat_pot} and \ref{tab:0818_Fermat_pot}, but for the HSC~J1501+4221 lens model. We assume a source redshift $z_{\rm s} = 0.27$, based on the photometric estimate from \cite{Jaelani2020}, which is very close to the known redshift of the nearby cluster. The values and (statistical) uncertainties are conditional on the adopted lens and PSF models.}
    \vspace*{-\baselineskip}
\end{deluxetable}
\vspace*{-2\baselineskip}

As noted in Section~\ref{sec:data}, the lensing galaxy likely belongs to a nearby cluster. While we still expect the local lensing field to be dominated by the galaxy itself, this can naturally explain the unusually high shear value. Higher-order effects \citep[e.g., flexion,][]{Sluse2017} could be significant in such an environment, but the data quality is not sufficient to characterize them here. 

The elliptical Moffat fit adopted as PSF model has ${\rm FWHM}_x\approx 200$~mas along the semi-major axis and ${\rm FWHM}_y\approx 180$~mas along the semi-minor axis. This resolution is comparable to that of HST at similar wavelengths \citep[${\rm FWHM}\sim 200$~mas in F160W;][]{Koekemoer2011}, but the PSF and background are less stable than in space-based data. In this regime, the principal advantage of ground-based imaging, namely its superior angular resolution, is lost, while its drawbacks (less stable PSF and higher background noise) remain. In particular, since there is not enough information in the image to iteratively reconstruct the PSF better than an analytical model, the associated systematic uncertainties are likely non-negligible, and therefore the statistical uncertainties reported in Tables~\ref{tab:1501_lensmodel} and \ref{tab:1501_Fermat_pot} underestimate the true uncertainties. The data are sufficient to construct a preliminary lens model and to obtain first estimates of the lens model parameters, which is valuable for this system given that, to our knowledge, this is the first lens model published for this lensed quasar. A cosmography-grade model, however, would likely require deeper or higher-quality data, and in particular a more detailed view of the lensed arcs (here, we only need a simple circular Sérsic in the source plane to fit the arcs down to the noise level). Future cosmography studies based on ground-based AO imaging will thus likely benefit from prioritizing systems with brighter tip-tilt guide stars.

\vspace{0.3cm}
\section{B1422+231 IFS data}
\label{sec:B1422_IFS}

\begin{figure*}
    \centering
    \includegraphics[width=\linewidth]{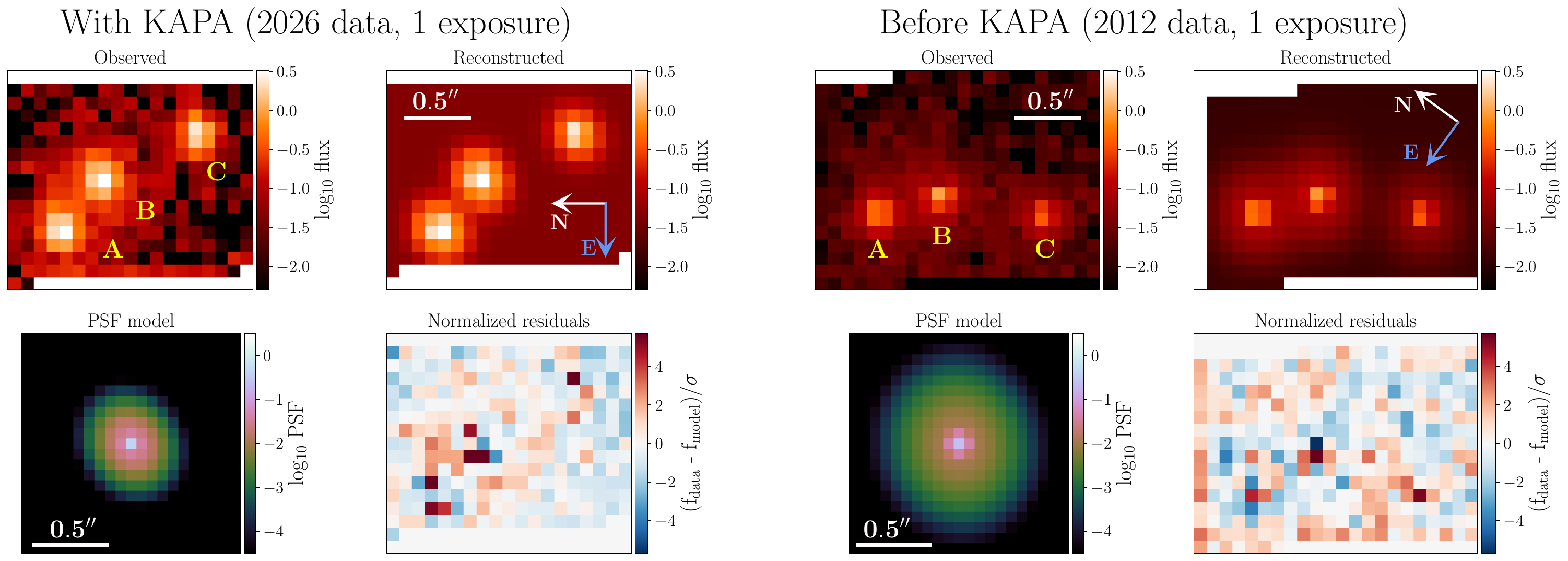}
    \caption{Models for two white-light images constructed in the $\sim 2.315-2.32\, \mu$m observed wavelength range (near the peak of [\ion{O}{3}] emission), from individual IFU exposures of the three cusp images of B1422+231 taken in 2026 (with KAPA, left) and 2012 (before KAPA, right).}
    \label{fig:B1422_frame_comparison}
    \vspace{0.2cm}
\end{figure*}

\begin{figure*}
    \centering
    \includegraphics[width=\linewidth]{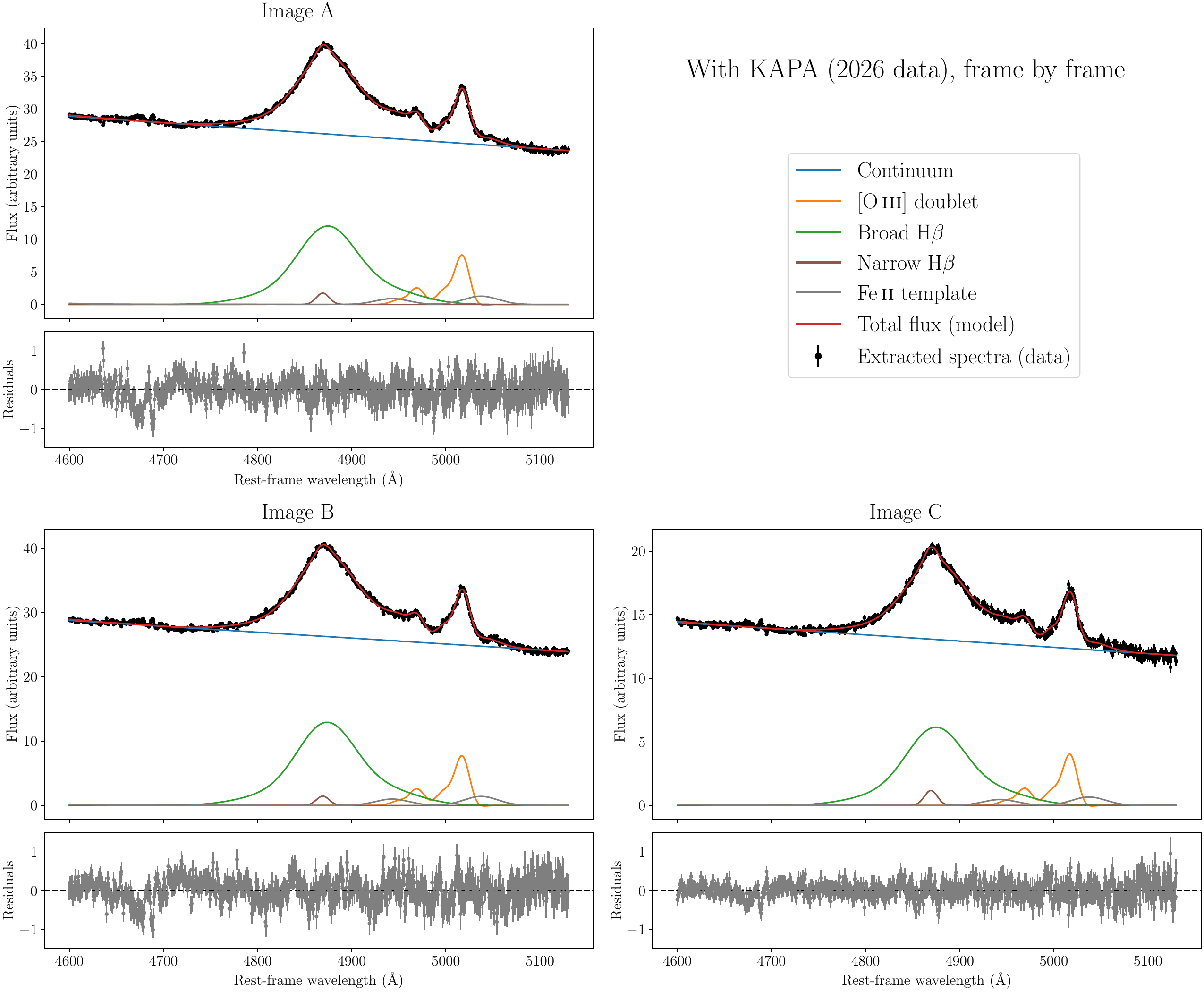}
    \caption{Best-fit joint model for the three quasar spectra at images A, B, and C of the lensed quasar system B1422+231, extracted from the KAPA data reported in this work using the procedure described in Section~\ref{subsec:spec_extract}. The observed data points are shown in black, with $\pm 1 \sigma$ error bars. Each spectral feature used in the model (detailed in Section~\ref{subsec:spec_model}) is displayed separately, with the total model flux in red. The absolute residuals are shown at the bottom of each panel.}
    \label{fig:B1422_specmodel}
    \vspace{0.4cm}
\end{figure*}

\begin{figure*}
    \centering
\includegraphics[width=\linewidth]{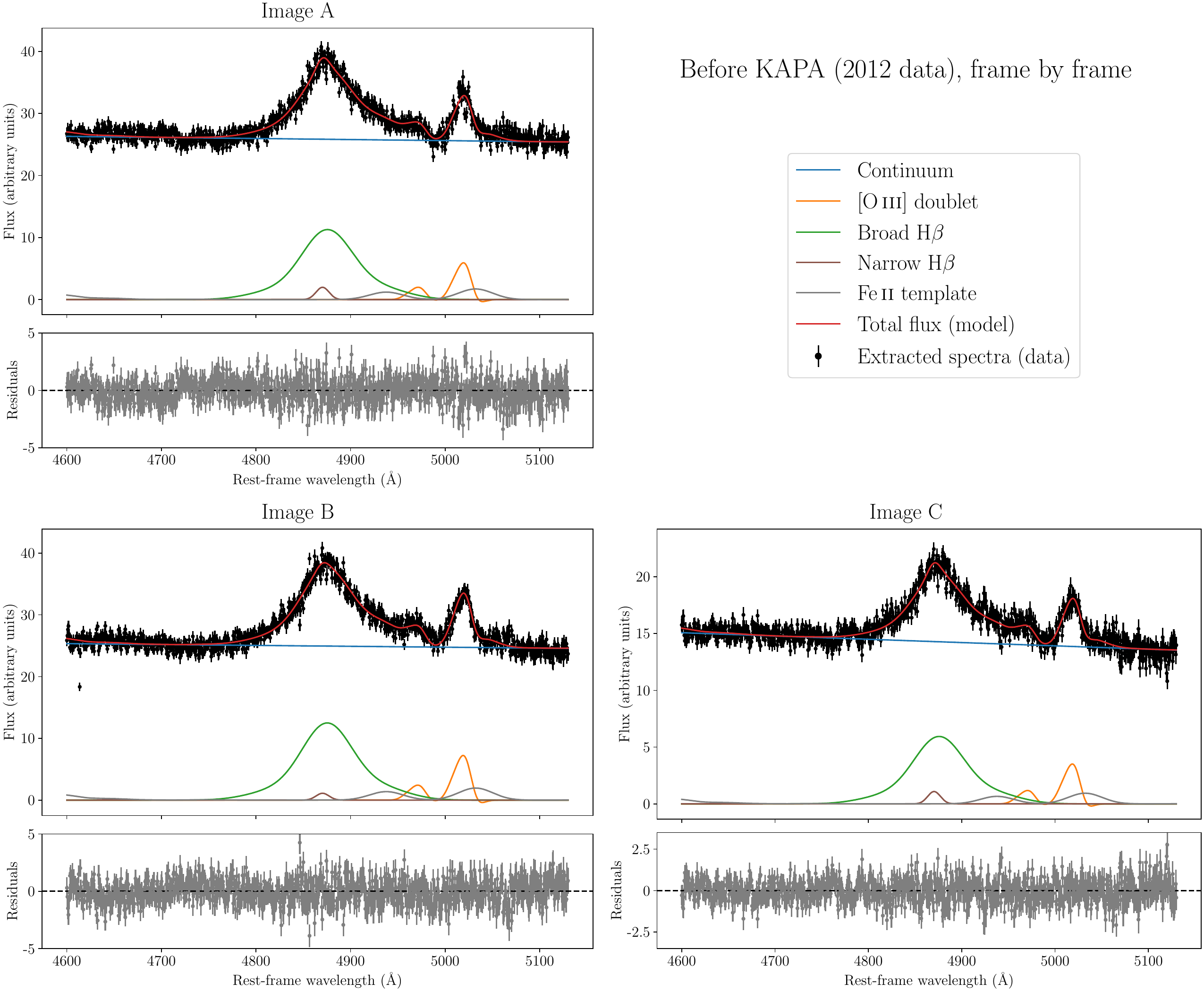}
    \caption{Same as Figure~\ref{fig:B1422_specmodel}, but for the quasar spectra extracted (with the frame by frame method) from the pre-KAPA observations (2012 June 10) presented in \citet{Nierenberg2014}.}
    \vspace{0.4cm}
\label{fig:B1422_specmodel_2012data}
\end{figure*}

In this section, we describe the analysis steps taken on the reduced IFS observations of B1422+231 to measure the quantities relevant for the dark matter science case: narrow-line flux ratios between quasar images. We detail how we extract the quasar spectra in Section~\ref{subsec:spec_extract}, and how we model them in Section~\ref{subsec:spec_model}. In order to assess the impact of the KAPA upgrade on such measurements, we directly compare our results to \citet{Nierenberg2014}, but also reanalyze their data to ensure a like-for-like comparison. For the same reason, we discard the worst exposure in our 2026 data, since \citet{Nierenberg2014} only used nine while we have ten exploitable frames.

\subsection{Extraction of quasar spectra}
\label{subsec:spec_extract}

We extracted the quasar image spectra using an updated version of the procedure described by \citet{Nierenberg2014}, reimplemented using \texttt{lenstronomy} as a framework. This will be described in more detail by \citet{martinez2026}; a brief overview is given here (see also \cite{Paugnat2026} for a similar approach on JWST/NIRSpec data). 

First, we constructed a white-light continuum image by median-combining a section of the spectrum free of prominent emission features ($\sim 2.115-2.19 \, \mu$m observed for the 2026 data, $\sim 2.17-2.215\, \mu$m for the 2012 data), and used it to estimate the properties of the PSF for each exposure. Some bad pixels \citep[likely due to spatial flux assignment artifacts,][]{OsirisDRP2} were identified and masked before fitting. As in \citet{Nierenberg2014}, we modeled the AO PSF with a double Gaussian profile, representing a narrow diffraction core and a broader, possibly elliptical seeing halo. In this work, however, we allowed the core size to vary rather than fixing it to the $0\farcs065$ diffraction limit. All exposures were fit simultaneously, with three point sources and a uniform background estimated for each, and additional free parameters for the relative offsets between exposures. The PSF, light model, and alignment parameters were optimized with \texttt{lenstronomy}'s PSO routine.

The best-fit model was then used as the starting point for a new fit on white-light images constructed near the peak of the [\ion{O}{3}] 5007~\si{\angstrom} line ($\sim 2.315-2.32\, \mu$m observed). Because the narrow-line emission around a quasar can sometimes present an extended component spanning up to $\sim$ kpc scales \citep{Bennert2002, Bennert2006, Chen2019_agn}, we kept the PSF from the continuum fit and fixed the image alignments to the values determined in the previous step.
In this second fit, the image fluxes were modeled jointly across exposures rather than independently, with the exception of the constant background flux which were allowed to vary. The residuals from this fitting step showed no evidence of extended [\ion{O}{3}] emission, so we did not include a lensed source in the model. After an initial PSO fit to the narrow-line image, we sampled the parameter space more extensively with MCMC. Finally, the best-fit model was employed to extract the quasar spectra, by reoptimizing the amplitudes of the three pointlike images at each wavelength slice, via linear inversion \citep{Birrer2015}. Uncertainties on the extracted spectra were estimated by repeating this process with many MCMC samples. From those same samples, we also estimated the relative astrometry between the quasar images, that we report in Table~\ref{tab:B1422_flux_ratios} for comparison with \citet{Nierenberg2014}.

We also extracted the quasar spectra on the datacube formed by drizzling the 2026 observations (see Section~\ref{sec:data}), using a similar procedure but with iterative PSF reconstruction, estimating the systematic uncertainties associated with this process. We detail this alternative analysis in Appendix~\ref{app:B1422_altspec}; for convenience, we will refer to the main approach described in the previous paragraphs as ``frame by frame'' extraction.

We find that the PSF (particularly the seeing halo) is systematically more compact for the exposures taken with KAPA, compared to the pre-KAPA data: we report ranges for the fitted core and halo FWHM in Table~\ref{tab:B1422_flux_ratios}. To better visualize the improvement in data quality between 2012 and 2026, we display in Figure~\ref{fig:B1422_frame_comparison} the image model for two representative examples of white-light images constructed near the peak of [\ion{O}{3}] emission, one for the 2026 and one for the 2012 data. As seeing conditions were reportedly excellent during the 2012 observations, this suggests that AO performance has improved significantly since then, resulting from the cumulative effect of several system upgrades \citep{Wizinowich2022}, including the use of LTAO rather than sLGS.

In order to gauge whether the extraction process estimates the spectral uncertainties reliably, we considered a part of the spectra without any prominent emission features ($2.07-2.18\,\mu$m observed, or $4480-4715\,\si{\angstrom}$ rest frame). We isolated the overall trend of the data in that range using a smoothing filter, then compared the normalized residuals after subtracting that trend to a standard normal distribution. We found that the uncertainties were typically underestimated by a factor $u_i\sim 2$ (the exact value for $u_i$ depends on the considered image $i\in\{{\rm A,B,C}\}$), so we boosted the noise accordingly in our final extracted spectra (e.g., in Figures~\ref{fig:B1422_specmodel} and \ref{fig:B1422_specmodel_2012data}).

Reflecting the improvement in data quality, the spectra extracted from the 2026 data (Figure~\ref{fig:B1422_specmodel}) are visibly less noisy than those from the 2012 data (Figure~\ref{fig:B1422_specmodel_2012data}). We quantify this through the average (fractional) precision $\langle \sigma_\lambda/f_\lambda \rangle$ over the spectral baseline, with $\sigma_\lambda$ the (boosted) uncertainty on the extracted flux $f_\lambda$, that we report in Table~\ref{tab:B1422_flux_ratios}: upgrades to the AO system have improved the average precision by a factor $\sim 3$.

%\vspace{-0.4cm}
\subsection{Quasar spectra model}
\label{subsec:spec_model}

\begin{deluxetable*}{C|C|C|C|C}[hbtp]
    \tablehead{ & \multicolumn{2}{c|}{With KAPA (2026 data) \quad} & \multicolumn{2}{c}{Before KAPA (2012 data)} \\[2pt]
    \cline{2-3} \cline{4-5}
      & \colhead{Frame by frame} & \multicolumn{1}{c|}{Drizzled datacube} & \colhead{Reanalysis (frame by frame)} & \colhead{ \citet{Nierenberg2014}} }
    \startdata
     \textrm{core FWHM (mas)} & 60-110  & \approx 95 & 85-120  & =65~\textrm{(fixed)}\\
     \textrm{halo FWHM (mas)} & 260-580~ & \approx270 & 440-670 &  \textrm{not reported}\\
    {\rm Average~precision ^\dagger} & 1.1~\% & 1.2~\% & 3.6~\% & \textrm{not reported}  \\
     \hline
        \Delta\alpha_{\rm AB}  \ (^{\prime\prime}) & \phantom{-}0.390 \pm 0.002 & \phantom{-}0.390 \pm 0.002 & \phantom{-}0.387 \pm 0.005 & \phantom{-}0.387 \pm 0.005 \\
         \Delta\delta_{\rm AB}  \ (^{\prime\prime}) & \phantom{-}0.310 \pm 0.002 & \phantom{-}0.308 \pm 0.002   &   \phantom{-}0.313 \pm 0.005 & \phantom{-}0.315 \pm 0.005  \\
        \Delta\alpha_{\rm CB}  \ (^{\prime\prime}) & -0.345 \pm 0.002 & -0.346 \pm 0.002  &  -0.359 \pm 0.005 &	-0.362 \pm 0.005  \\
         \Delta\delta_{\rm CB}  \ (^{\prime\prime}) & -0.742 \pm 0.002 & -0.741 \pm 0.002  &  -0.729 \pm 0.005& -0.728 \pm 0.005  \\
        \Delta\alpha_{\rm CA}  \ (^{\prime\prime}) & -0.735 \pm 0.002 & -0.736 \pm 0.002  &  -0.747 \pm 0.005 &	 -0.749 \pm 0.005  \\
         \Delta\delta_{\rm CA}  \ (^{\prime\prime}) & -1.052 \pm 0.002 & -1.049 \pm 0.002  &  -1.043\pm 0.005 &  -1.043\pm 0.005  \\[1pt]
        \hline
        \textrm{[\ion{O}{3}] :} \quad f_{\rm A}/f_{\rm B}  & 0.98 \pm 0.01 & 1.01 \pm 0.01_{\,[\rm stat]} \pm 0.02_{\,[\rm sys]} &  0.93 \pm 0.05 & \phantom{-}0.88 \pm 0.01 \\
        \textrm{[\ion{O}{3}] :} \quad f_{\rm C}/f_{\rm B} & 0.52\pm0.01 & 0.53 \pm 0.01_{\,[\rm stat]} \pm 0.01_{\,[\rm sys]} & 0.49\pm0.03 & \phantom{-}0.47 \pm 0.01 \\
        \textrm{[\ion{O}{3}] :} \quad f_{\rm C}/f_{\rm A} & 0.53\pm 0.01 & 0.53 \pm 0.01_{\,[\rm stat]} \pm 0.01_{\,[\rm sys]} & 0.53 \pm 0.03 & \phantom{-}0.54 \pm 0.01 \\[1pt]
     \enddata
    \label{tab:B1422_flux_ratios}
    \begin{tablenotes}[flushright, para]
    $^\dagger$ Defined as the mean, over the spectral baseline, of the flux uncertainty normalized by the flux value.
    \end{tablenotes}
    \caption{Data quality metrics, plus measured astrometric offsets and narrow-line flux ratios (from the [\ion{O}{3}] doublet) between the point-like quasar images of B1422+231. We compare results obtained in this work by analyzing the KAPA data from 2026 in two different ways (frame-by-frame extraction, see Section~\ref{subsec:spec_extract}, or extraction from the drizzled datacube, see Appendix~\ref{app:B1422_altspec}), to the values reported by \citet{Nierenberg2014}, and to our own re-analysis of their pre-KAPA data from 2012. 
    The statistical flux-ratio uncertainties are estimated by MCMC exploration of the posterior for the joint spectral model. The additional systematic term for the drizzled datacube accounts for PSF reconstruction uncertainties (see Appendix~\ref{app:B1422_altspec}). We assume a systematic uncertainty of $2$~mas for the KAPA astrometry \citep[based on the forecast by][]{Zelko2024}, and of $5$~mas for the 2012 data \citep[based on the precision measured by][]{Nierenberg2014}.}
    \vspace*{-2\baselineskip}
\end{deluxetable*}
\vspace*{-2\baselineskip}

The spectra extracted for the four quasar images were jointly fit using the publicly available software package \texttt{lensqso-specfit}\footnote{\url{https://github.com/Lens-Dark-Matter/lensqso-specfit}} \citep{Paugnat2026}, in the $4600-5130\ \si{\angstrom}$ rest-frame wavelength range ($2.125-2.37~\si{\micron}$ observed). This range is large enough to robustly model spectral features (continuum and $H\beta$) which can impact the measured flux in the targeted narrow [\ion{O}{3}] doublet, but avoids including other irrelevant features (e.g., H$\gamma$ observed at $\sim 2.0\ \si{\micron}$ given the source redshift $z_{\rm s}=3.62$, which is at the red end of the Kbb filter).

\setlength{\skip\footins}{0.5cm}

The spectral model was constructed as a sum of the following components: 
\begin{enumerate}
    \item a linear continuum, 
    \item the narrow [\ion{O}{3}] doublet at $4959/5007\ \si{\angstrom}$. Both lines were described using the same Gauss-Hermite series\footnote{\label{c1c2zero}The first-order and second-order coefficients in the series are fixed to zero (see Appendix~C2 of \cite{Paugnat2026} and references therein).} with order $N=4$, and the relative amplitude of the two lines were fixed at a theoretical intensity ratio $R(\lambda5007/ \lambda4959)=2.98$ \citep{StoreyZeippen2000},
    \item broad H$\beta$ emission, represented using a Gauss-Hermite series\footref{c1c2zero} with order $N=4$,
    \item narrow H$\beta$ emission, represented using a simple Gaussian profile,
    \item broad \ion{Fe}{2} emission, represented using the semi-empirical template from \cite{Kovacevic2010}, which groups transitions into one empirical (IZw1) and three theoretical ($F,G,S$) families.
\end{enumerate}
In order to account for line-of-sight velocities, the central wavelengths of these components are allowed to be redshifted with respect to the mean source redshift ($z_s=3.62$) and relative to each other. We note that the same spectral features were used for the model presented by \citet{Nierenberg2014}, with the exception of the \ion{Fe}{2} template, which we added since it was found to improve spectral models for some systems with HST grism data \citep{Nierenberg2017, Nierenberg2020}.

\begin{figure*}
    \centering
    \includegraphics[width=0.98\linewidth]{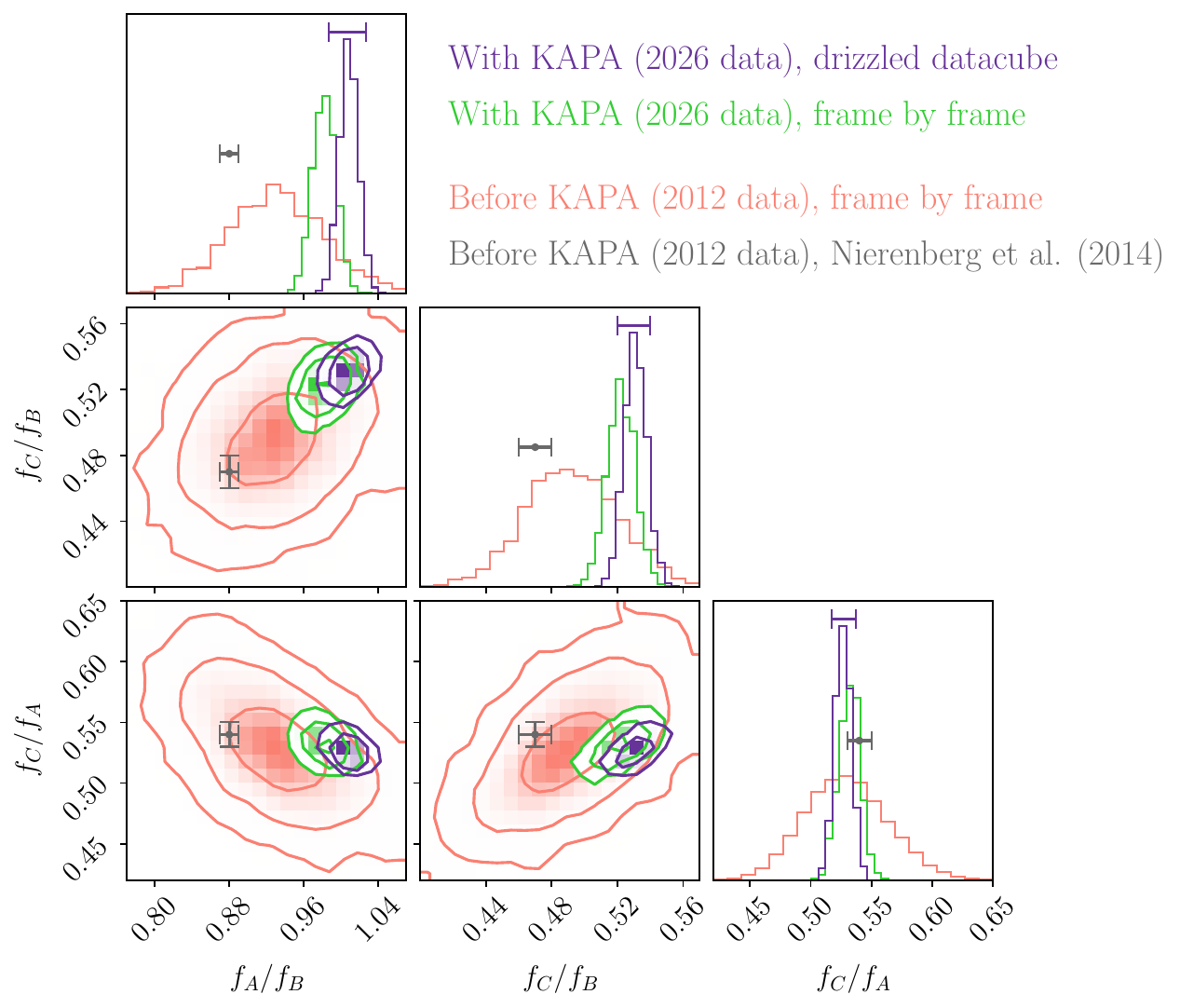}
    \caption{Joint posterior probability distribution of the [\ion{O}{3}] flux ratios reported in Table~\ref{tab:B1422_flux_ratios}. The results from \citet{Nierenberg2014} are shown in grey with $\pm 1\sigma$ error bars, since no correlations are reported. For the posteriors inferred in this work with MCMC sampling, the contours correspond to 39\%, 86\%, and 99\% confidence regions (i.e., 1,2, and 3$\sigma$ for a 2D Gaussian distribution). The purple error bars represent the systematic uncertainties from the PSF reconstruction estimated for the drizzled datacube.}
    \label{fig:B1422_FRs_post}
    \vspace{0.4cm}
\end{figure*}

For the joint modeling, we assumed that all line emission features had shape parameters (i.e., the width and relative Gauss-Hermite coefficients $\frac{c_i}{c_0}$ for [\ion{O}{3}] and H$\beta$, the width and relative amplitude of families $\frac{G}{F}, \frac{{\rm IZw1}}{F}, \frac{S}{F}$ for the \ion{Fe}{2} template) that were shared between all three images. Only the overall scaling of these components were fit independently, in order to account for the relative magnification due to gravitational lensing. The two components (amplitude and slope) of the linear continuum were inferred separately, since continuum emission is intrinsically variable on timescales smaller than the time delays between images, and is susceptible to differential magnification by stars in the plane of the lens galaxy \citep[e.g,][]{Keeton2006, Sluse2007, Anguita2008}. The best-fit joint model using these assumptions is displayed in Figure~\ref{fig:B1422_specmodel} for the 2026 KAPA data. We also show the residuals, which are, after normalization by the boosted uncertainties (see Section~\ref{subsec:spec_extract}), consistent with a standard normal distribution (sample mean $\approx 0$ and sample variance $\sim 1$). The flux ratios for the narrow [\ion{O}{3}] doublet, estimated along with their uncertainties by MCMC exploration of the posterior for the joint spectral model, are presented in Table~\ref{tab:B1422_flux_ratios}. Since flux ratios are correlated in general, especially when they share a common image \citep[e.g., see Appendix~D of ][]{Paugnat2026}, we also show the joint posterior in Figure~\ref{fig:B1422_FRs_post}.

We tried fitting the spectral with different assumptions, with little to no impact on the quality of the fit and the measured narrow-line flux ratios. In particular, differential microlensing can change the shape of broad emission features, since this effect preferentially impacts the bluer parts of the lines, which are emitted from systematically smaller regions \citep[e.g.,][]{Abajas2002, Sluse2012,Fian2018, Hutsemekers2024}. We therefore attempted to fit the shape parameters independently between images for the broad H$\beta$ component and the \ion{Fe}{2} template. We also tried a model without the \ion{Fe}{2} template to match the assumptions of \citet{Nierenberg2014}, and since the contribution from this component is faint (see Figure~\ref{fig:B1422_specmodel}).
We find that these various changes do not significantly improve the fits or shift the narrow-line flux ratios by more than expected given the estimated uncertainties, so we conclude that the values reported in Table~\ref{tab:B1422_flux_ratios} are robust to spectral modeling assumptions.

Using the same assumptions as our fiducial model from Figure~\ref{fig:B1422_specmodel}, we also fit the spectra extracted from the drizzled datacube, instead of using the frame-by-frame method described in Section~\ref{subsec:spec_extract}. The best-fit joint model for that data is presented in Appendix~\ref{app:B1422_altspec}, and the corresponding flux ratios are also reported in Table~\ref{tab:B1422_flux_ratios}, with their joint posterior displayed in Figure~\ref{fig:B1422_FRs_post} (for details about the estimated uncertainties, see Appendix~\ref{app:B1422_altspec}). We find that the two methods yield fully consistent results within the estimated uncertainties, and conclude that our flux ratios are also robust to the choice of extraction procedure for the quasar spectra.

The [\ion{O}{3}] flux ratios obtained by \citet{Nierenberg2014} are also shown in Table~\ref{tab:B1422_flux_ratios} and Figure~\ref{fig:B1422_FRs_post}; they follow the same overall pattern as our results (images A and B of comparable flux, image C about half as bright), but the exact values are discrepant given the reported uncertainties, in particular for $f_{\rm B}/f_{\rm A}$. This motivates in part our reanalysis of their 2012 observations: after re-extracting the spectra from their dataset (see Section~\ref{subsec:spec_extract}), we model them with the same assumptions as the fiducial model from Figure~\ref{fig:B1422_specmodel}. Our best-fit spectral model for the reanalyzed 2012 data is presented in Figure~\ref{fig:B1422_specmodel_2012data}, with the corresponding [\ion{O}{3}] flux ratios added to Table~\ref{tab:B1422_flux_ratios} and Figure~\ref{fig:B1422_FRs_post}. These flux ratios are consistent with both our measurements from the KAPA 2026 dataset, and the \citet{Nierenberg2014} values, partly due to the larger uncertainties ($\sim 5\%$). These larger, more robust uncertainties in the reanalysis stem from the addition of another spectral component (the \ion{Fe}{2} template), and a more flexible spectral fitting approach using linear inversion for the amplitude parameters \citep[see Appendix~C1 of][]{Paugnat2026}.

Unsurprisingly, the higher-quality 2026 LTAO data yield more precise flux-ratio measurements: the estimated uncertainties are consistent with the expected $<2\%$ precision on flux ratios with KAPA \citep{Zelko2024}. This represents a significant improvement relative to the sLGS-AO 2012 data ($\sim 5\%$ precision on individual ratios in the reanalysis): for instance, the volume of the 99\% highest posterior density  (HPD) region for any pair of flux ratios shrinks by a factor $\sim 15$ (see Figure~\ref{fig:B1422_FRs_post}). 

\section{Conclusion and perspectives}
\label{sec:conclusion}

In this paper, we have presented observations of quadruply imaged quasars with the OSIRIS instrument (imager and IFU) taken during the science verification runs for the KAPA system, which upgrades the Keck I AO system, in particular with a LTAO capability. We have constructed exploratory lens models for the three quads (J0607-2152, J0818-2613, HSC~J1501+4221) with OSIRIS imaging data, and have measured the narrow-line flux ratios (a key observable in dark matter substructure studies) for the system observed with the IFU (B1422+231). When possible, we have compared these science outputs to results obtained with other observations: HST imaging data in the case of J0607-2152 (with newly reported lens models in the F160W and F814W filters) and J0818-2613 \citep[with the multi-band model from][]{Schmidt2023}, and archival OSIRIS IFU data (from 2012, before the KAPA upgrades) in the case of B1422+231.

Our main takeaways are the following:
\begin{enumerate}
    \item With iterative PSF reconstruction \citep[e.g.,][]{Chen2016}, the KAPA imaging data can be reproduced quite accurately with standard lens models (down to the noise level in the case of J0607-2152), and the recovered parameters are broadly consistent with those inferred from HST data. In particular, for those exploratory lens models of J0607-2152, differences between AO and HST are comparable to differences between the F814W and F160W filters. This suggests that ground-based AO imaging with KAPA can provide valuable constraints on lens model parameters for time-delay cosmography (especially when used in combination with space-based imaging,  given their complementary trade-offs between angular resolution and background/PSF stability), though further work is needed to robustly evaluate the uncertainties at a cosmography-grade level, in particular the systematics from PSF reconstruction in AO images.
    \item While KAPA extends the sky coverage through NIR sensing at fainter magnitudes \citep{Surendran2026}, 
    the case of HSC~J1501+4221 shows that operating the AO system on a faint TT star yields data of sufficient quality only for a preliminary lens model. Cosmography-grade lens models built using AO imaging should focus on targets with bright TT stars (in particular, $K \lesssim 15$ with TRICK).
    \item Compared to archival data, the KAPA observations of B1422+231 deliver substantially better data quality for the IFU, resulting in quasar spectra with much higher signal-to-noise ratio, and narrow-line flux ratios that are both more precise ($<2\%$ uncertainties with KAPA, versus $\sim 5\%$ in our consistent reanalysis of the 2012 data) and less prone to systematic biases.
\end{enumerate}

%These observations showcase the data quality that OSIRIS can achieve with KAPA for strong lensing science with quadruply imaged quasars, and set a benchmark for future programs.
This paper provides a first step toward a more comprehensive assessment of the KAPA performance in the strong lensing science case. First, a more detailed analysis will be needed in order to compare imaging models at the level required for cosmography. Second, a larger sample will soon be available thanks to the incoming data from programs U047 (imaging; PI: Treu) and U294 (IFU spectroscopy; PI: Nierenberg); this will enable a more systematic comparison with existing HST imaging. It will also make comparisons with JWST data possible, through overlap with NIRCam targets \citep[e.g., from GO-7184,][]{Williams2026} in the case of imaging, and with MIRI \citep{JWST_LQ_DM_III} and/or NIRSpec \citep{Paugnat2026} samples in the case of flux-ratio measurements.

These cross-instrument comparisons are critical because the number of known quadruply imaged quasars is about to grow substantially, with hundreds of new discoveries expected from the Vera C. Rubin Observatory \citep{Shajib2025, SLSim} and from the Euclid and Roman space telescopes \citep{OguriMarshall2010, Vernardos2019}. This will greatly increase the constraining power of cosmology with strongly lensed quads \citep{Erickson2026, Nierenberg2026, Treu2026}. Modeling these new systems accurately, however, requires high-quality imaging that Rubin and Euclid themselves cannot supply due to their limited angular resolution \citep[though population-level properties can be measured,][]{Venkatraman2026}, and only a small number of these lenses will receive the highest fidelity follow-up (e.g., with JWST, which is is heavily oversubscribed). Ground-based AO observations could therefore be a valuable alternative (or complement) to space-based data, provided that its systematics are well understood, which requires a subset of quads observed with several instruments. Benchmarking against HST data, as performed in this work, is especially relevant given that Roman will deliver ``Hubble-like'' data quality for a substantial number of those newly discovered quads.

In the more distant future, the next generation of 30-m class “extremely large” telescopes (ELTs) will push the AO approach to even higher angular resolution, for a larger number of systems. The AO systems planned for these ELTs all feature tomographic reconstruction of the atmospheric perturbations with multiple laser guide stars \citep{ELT_LTAO, GMT_LTAO, TMT_LTAO}; in that sense, the KAPA observations presented in this work offer a first glimpse of the science that will be enabled with ground-based AO observations of strongly lensed quasars.
%\newpage
%\vspace{-0.2cm}
\section*{Acknowledgements}
%\vspace{-0.3cm} $ $\\
Support for this work was provided by the Gordon and Betty Moore Foundation through grant 8548. Funding support for the KAPA system was provided by the National Science Foundation (NSF) Mid-Scale Innovations Program award AST-1836016. AMN and MNM acknowledge support from the NSF through the grant “CAREER: An order of magnitude improvement in measurements of the physical properties of dark matter” (AST-2442975).  JRL acknowledges support from NSF award AST-2108185 and Heising-Simons Foundation grant No.~2022-3542. %\textcolor{red}{Add other funding acknowledgements from coauthors.}

AI tools (specifically, Claude Sonnet 5.5) were used to suggest phrasing and language improvements within the manuscript. Responsibility for the final manuscript lies entirely with the authors.

We thank Sydney Erickson, Shawn Knabel, and Anowar Shajib for helpful discussion and comments, as well as the astronomers and staff at the Keck Observatory for their help in taking the observations. 

This research is based in part on observations made with the NASA/ESA Hubble Space Telescope obtained from the Space Telescope Science Institute, which is operated by the Association of Universities for Research in Astronomy, Inc., under NASA contract NAS 5–26555. These observations are associated with programs SNAP-17308 (PI: C. Lemon) and GO-17916 (PI: T. Treu).

This research has made use of the Keck Observatory Archive (KOA), which is operated by the W. M. Keck Observatory and the NASA Exoplanet Science Institute (NExScI), under contract with the National Aeronautics and Space Administration. The W. M. Keck Observatory is operated as a scientific partnership among the California Institute of Technology, the University of California, and NASA. The Observatory was made possible by the generous financial support of the W. M. Keck Foundation. The authors wish to recognize that the summit of Maunakea has always held a very significant cultural role for the indigenous Hawaiian community. We are most fortunate to have the opportunity to observe from this mountain.

\facilities{Keck:I (OSIRIS), Hubble Space Telescope}

\software{\texttt{astropy} \citep{astropy_1,astropy_2, astropy_3}, 
\texttt{AstroDrizzle} \citep{AstroDrizzle}, \texttt{corner} \citep{corner}, \texttt{emcee} \citep{emcee}, \texttt{KAI} \citep{KAI}, \texttt{lenstronomy} \citep{Birrer2015, lenstronomy, lenstronomy2}, \texttt{lensqso-specfit} \citep{Paugnat2026},  \texttt{OSIRIS DRP} \citep{OsirisDRP1, OsirisDRP2},  \texttt{photutils} \citep{photutils}, \texttt{QuickLook 3}.}

\vspace{\baselineskip}
\appendix
%\section{Posteriors for mass model parameters and Fermat potential differences.}
%\label{app:posterior_lensmodel+Fermat_pot}

%\begin{figure*}[hbtp]
%    \centering
%\includegraphics[width=\linewidth]{Figures/HSCJ1501_lensparams_post.pdf}
%    \caption{Same as Figure~\ref{fig:J0607_lensparam_post}, but for the HSC~J1501+4221 imaging data in Hbb. The mean and 16th/84th quantiles of the marginal distributions are reported in Table~\ref{tab:1501_lensmodel}.}
%\label{fig:1501_lensparam_post}
%\end{figure*}

%\begin{figure*}[hbtp]
%    \centering
%\includegraphics[width=\linewidth]{Figures/HSCJ1501_Fermat_pot_post.pdf}
%    \caption{Same as Figure~\ref{fig:J0607_Fermat_pot_post}, but for the HSC~J1501+4221 imaging data in Hbb. The mean and 16th/84th quantiles of the marginal distributions are reported in Table~\ref{tab:1501_Fermat_pot}.}
%\label{fig:1501_Fermat_pot_post}
%\end{figure*}

\section{Comparison of relative astrometry}
\label{app:astrometry}

In this Appendix, we discuss the treatment of the relative astrometry inferred from the imaging data analyzed in this work, in particular for the multi-band comparisons of J0607-2152 and J0818-2613. First, we justify the systematic uncertainty term added to the error bars reported in Tables~\ref{tab:0607_lensmodel}, \ref{tab:0818_lensmodel}, and \ref{tab:1501_lensmodel}. We indeed expect astrometric uncertainties of the order of a fraction of a pixel due to PSF centroiding errors, in particular since the PSF is not perfectly known but iteratively reconstructed. \citet{Anderson2016} estimate that the rms measurement error on the positions is $\sim 0.075$ pixel for WFC3/IR with a rudimentary centroiding procedure; we used a conservative estimate of $0.1$~pixel, i.e., 2~mas for the OSIRIS data, 5~mas for HST F814W, and 10~mas for HST F160W. We note that, in the case of AO imaging, 2~mas also corresponds to conservative estimates of the astrometric precision obtained in tests realized on simulated OSIRIS+KAPA data \citep{Zelko2024}, and on actual NIRC2 data \citep{Chen2021}. 

\begin{figure*}
    \centering
    \includegraphics[width=0.97\linewidth]{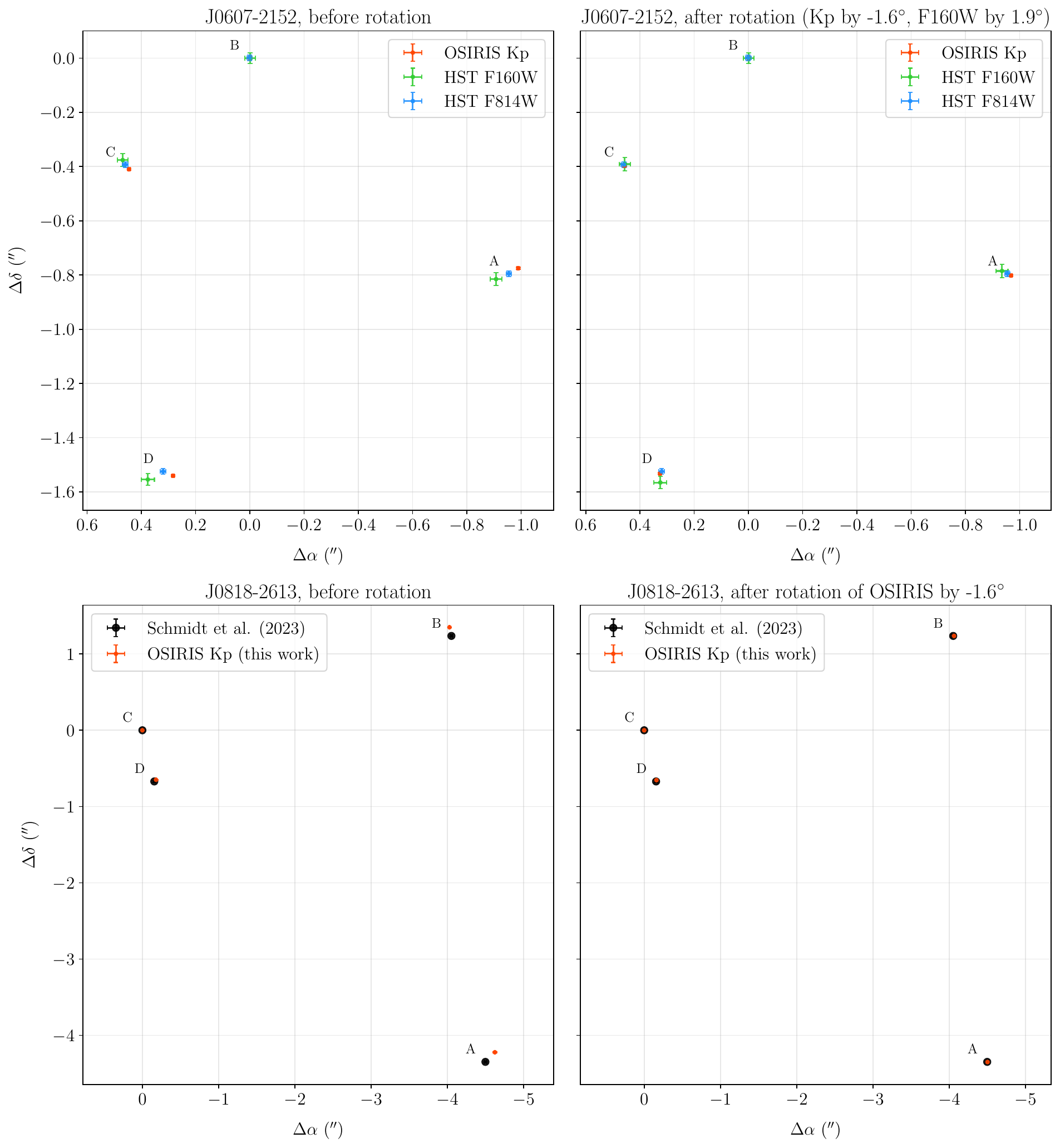}
    \caption{Illustration of the relative rotation procedure to align the relative quasar image positions between filters. The error bars correspond to 95\% confidence (2$\sigma$) for better visualization. (Left column) Positions inferred before rotation, from the MCMC samples and the approximate WCS keywords. (Right column) Positions after the relative rotation is applied, with angles determined to minimize the difference between data sets.}
    \label{fig:img_astrometry}
\end{figure*}

When we compared the relative astrometry between the quasar images across multiple filters for J0607-2152 and J0818-2613, we found some large discrepancies that could clearly be accounted for by considering small, residual rotations in the coordinate system (see the left panels in Figure~\ref{fig:img_astrometry}). A likely explanation is that the world coordinate system (WCS) keywords in the file headers are only approximate. We realigned the different filters by finding the rotation angle miminizing the rms difference between the four quasar image positions, using F814W as a reference for J0607-2152, and the values from \citet{Schmidt2023} for J0818-2613. After rotating the coordinate systems, all of the positions agree within $3\sigma$ (see the right panels in Figure~\ref{fig:img_astrometry}). All of the values for the relative astrometry and position angles reported in Tables~\ref{tab:0607_lensmodel} and \ref{tab:0818_lensmodel} (including for the lens, lens light, and source light) have been appropriately transformed to include these relative rotations.

$ $\\
\section{B1422+231 quasar spectra extraction \& modeling on the drizzled datacube} 
\label{app:B1422_altspec}

In this Appendix, we describe our alternative analysis of the 2026 IFS observations of B1422+231, where we extract the quasar spectra from the drizzled datacube (see Section~\ref{subsec:OSIRIS_spec_data}) instead of using the frame-by-frame method described in Section~\ref{subsec:spec_extract}. 

For the spectral extraction, because we did not see any prominent extended emission at wavelengths close to the [\ion{O}{3}] doublet (either in the drizzled datacube, or in the frame-by-frame residuals, Section~\ref{subsec:spec_extract}), we directly modeled a white-light image constructed in a wavelength range around the brightest line of that doublet ($2.3-2.33\, \mu$m observed, i.e., $4978-5043 \, \si{\angstrom}$ rest frame), without fitting a continuum image first. That white-light image was modeled using three point sources, plus a Sérsic profile to represent the lens light emission seen in the South-East corner of the drizzled datacube (see Figure~\ref{fig:B1422_drizz_WLimage_lensmodel}). This lens light component is very faint, especially at the location of the quasar images, so its inclusion did not impact the extracted spectra (nor should it impact the one presented in Section~\ref{subsec:spec_extract}). For the PSF model, we initially fit the core ($5$~pixel square cutout) of the brightest image (image B) with an elliptical Moffat profile ; then, we employed the usual image fitting procedure (see Sections~\ref{sec:J0607_img}-\ref{sec:HSCJ1501_img}), iteratively reconstructing the PSF and optimizing the point source (+Sérsic) parameters  with a PSO. The PSF was supersampled by a factor 2 during this process to allow for a better spatial reconstruction. We show the white-light image, best-fit model, normalized residuals, initial PSF estimate, and reconstructed PSF in Figure~\ref{fig:B1422_drizz_WLimage_lensmodel}. For comparison with the frame-by-frame analysis, we estimated a core and halo FWHM for this reconstructed PSF by fitting a radially averaged profile with a double Gaussian. The values are reported in Table~\ref{tab:B1422_flux_ratios}. We also find that the PSF is well-approximated by a 2D elliptical Moffat profile with ${\rm FWHM}_x \approx 105\,$mas along the semi-major axis and ${\rm FWHM}_y \approx 95\,$mas along the semi-minor axis.

The extraction on the drizzled datacube presents the advantage of providing higher signal-to-noise in the white-light image, allowing this PSF reconstruction step (compared to the more noisy individual frames, for which we had to use analytical PSF estimates, see Section~\ref{subsec:spec_extract}). However, in the frame-by-frame extraction, we could assume that the uncertainties due to the imperfect PSF model averaged out between exposures, while here, they have to be accounted for \citep[e.g.,][]{Paugnat2026}. The reconstruction process estimates a per-pixel variance map for the PSF \citep{Chen2016}, that we display in Figure~\ref{fig:B1422_drizz_WLimage_lensmodel}; we neglected interpolation uncertainties \citep{Paugnat2026} since the PSF was supersampled. Rather than calculating additional statistical uncertainties for each extracted flux value \citep[like in ][]{Paugnat2026}, we forwarded those PSF errors by introducing a systematic uncertainty term $\sigma_{\rm sys, PSF}$ on the final flux ratios (see Table~\ref{tab:B1422_flux_ratios}). Indeed, we expect that, for instance, under/overestimating the PSF core in one quasar image will shift the entire spectrum up/down coherently, rather than adding random noise over the spectral baseline. We estimated $\sigma_{\rm sys, PSF}$ for each pair of images by adding the PSF uncertainties to the error map for each wavelength slice, then taking the average (over the spectral baseline) of the dispersion of the corresponding ratio of point source amplitudes \citep[where the dispersion of amplitudes is estimated with linear inversion,][]{Birrer2015}. We find that this systematic uncertainty term is $\sim2$\% for all three ratios.

\begin{figure*}
    \centering
\includegraphics[width=\linewidth]{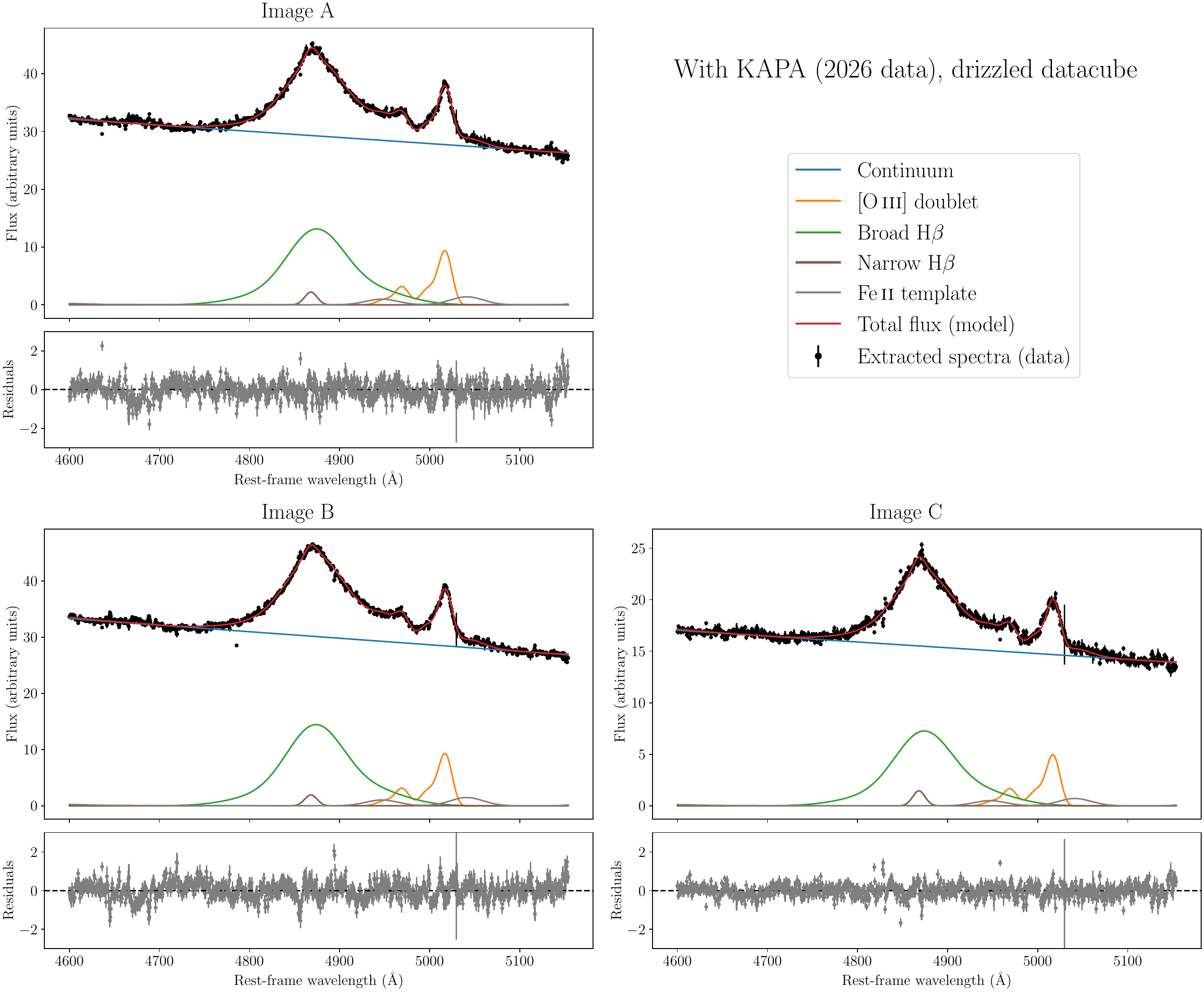}
    \caption{Same as Figures~\ref{fig:B1422_specmodel} and \ref{fig:B1422_specmodel_2012data}, but for the quasar spectra extracted from the drizzled datacube constructed with the KAPA data newly reported in this work. We note that the error bars displayed here do not include PSF uncertainties, since we estimate a systematic error term directly for the flux ratios.}
    \vspace{2\baselineskip}
\label{fig:B1422_drizz_specmodel}
\end{figure*}

After extraction of the spectra (plotted in Figure~\ref{fig:B1422_drizz_specmodel}), we followed the same steps as in Section~\ref{sec:B1422_IFS}. First, we considered the $4480-4715\,\si{\angstrom}$ rest-frame wavelength range, examining the normalized residuals after subtracting the overall trend (estimated with a smoothing filter). Since those were well distributed (consistent with a standard Gaussian distribution), we did not boost the statistical uncertainties in the spectra; the average precision is comparable to the spectra from Figure~\ref{fig:B1422_specmodel} (see Table~\ref{tab:B1422_flux_ratios}). We then fit a spectral model with the same components and assumptions as for the frame-by-frame extraction (see Section~\ref{subsec:spec_model}). We show the best-fit joint spectral model in Figure~\ref{fig:B1422_drizz_specmodel}, along with the residuals of that fit across the entire $4600-5130\ \si{\angstrom}$ rest-frame wavelength range, which are consistent with a standard Gaussian distribution. The corresponding flux ratios measured from the narrow [\ion{O}{3}] doublet are reported in Table~\ref{tab:B1422_flux_ratios}; they are consistent with the results obtained with the frame-by-frame extraction.

% body: just before the text of the page where the text ends
%\refstepcounter{figure}\label{fig:B1422_drizz_specmodel}
\sbox{\lastfig}{%
  \begin{minipage}[b]{\textwidth}
    \centering
    %\vspace{3\baselineskip}
    \includegraphics[width=\linewidth]{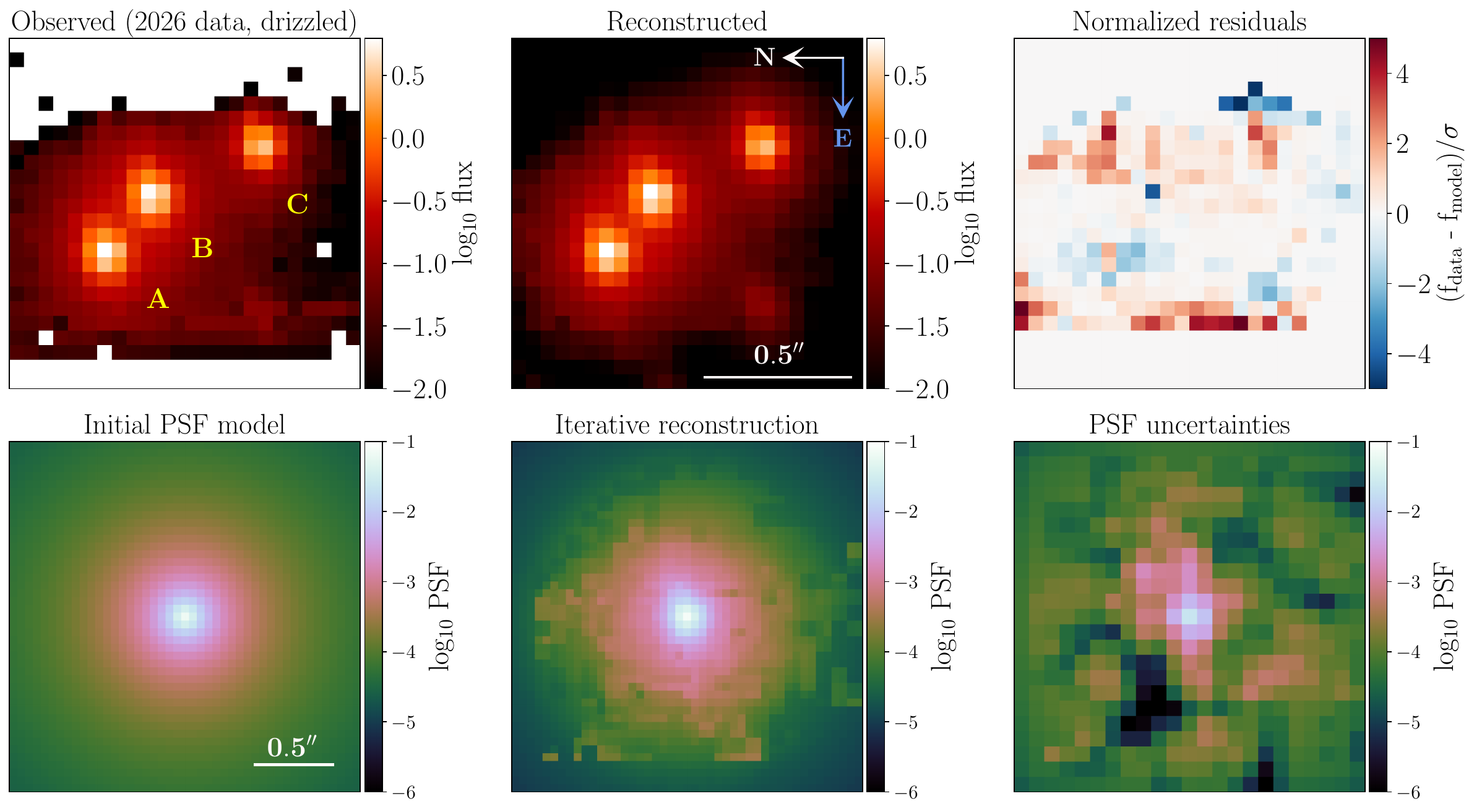}
    \captionof{figure}{Image model for the drizzled datacube constructed with KAPA observations (2026 data) of B1422+231. \textbf{Top row:} (Left) White-light image summed over the $2.3-2.33\, \mu$m observed wavelength range ($4978-5043 \, \si{\angstrom}$ rest frame, i.e., around the brightest line of the [\ion{O}{3}] doublet). (Middle) Best-fit model. (Right) Residuals, normalized by the estimated noise map. \textbf{Bottom row:} (Left) Initial PSF estimate: elliptical Moffat fit, supersampled by a factor 2. (Middle) Output of the PSF reconstruction process. (Right) Map of per-pixel uncertainties on the final PSF model.}
    \label{fig:B1422_drizz_WLimage_lensmodel}
  \end{minipage}}
\enlargethispage{-\dimexpr\ht\lastfig+\dp\lastfig+\baselineskip\relax}
\AddToShipoutPictureBG*{\AtTextLowerLeft{\usebox{\lastfig}}}

%\begin{figure*}[!b]
%    \centering
%    \includegraphics[width=\linewidth]{Figures/B1422_WLimg_drizz.pdf}
%    \caption{Image model for the drizzled datacube constructed with KAPA observations (2026 data) of B1422+231. \textbf{Top row:} (Left) White-light image summed over the $2.3-2.33\, \mu$m observed wavelength range ($4978-5043 \, \si{\angstrom}$ rest frame, i.e., around the brightest line of the [\ion{O}{3}] doublet). (Middle) Best-fit model. (Right) Residuals, normalized by the estimated noise map. \textbf{Bottom row:} (Left) Initial PSF estimate: elliptical Moffat fit, supersampled by a factor 2. (Middle) Output of the PSF reconstruction process. (Right) Map of per-pixel uncertainties on the final PSF model.}
%\label{fig:B1422_drizz_WLimage_lensmodel}
%\end{figure*}

\clearpage

\bibliographystyle{aasjournal}   %
\bibliography{biblio}{}

\begin{thebibliography}{}
\expandafter\ifx\csname natexlab\endcsname\relax\def\natexlab#1{#1}\fi
\providecommand{\url}[1]{\href{#1}{#1}}
\providecommand{\dodoi}[1]{doi:~\href{http://doi.org/#1}{\nolinkurl{#1}}}
\providecommand{\doeprint}[1]{\href{http://ascl.net/#1}{\nolinkurl{http://ascl.net/#1}}}
\providecommand{\doarXiv}[1]{\href{https://arxiv.org/abs/#1}{\nolinkurl{https://arxiv.org/abs/#1}}}

\bibitem[{{Abajas} {et~al.}(2002){Abajas}, {Mediavilla}, {Mu{\~n}oz}, {Popovi{\'c}}, \& {Oscoz}}]{Abajas2002}
{Abajas}, C., {Mediavilla}, E., {Mu{\~n}oz}, J.~A., {Popovi{\'c}}, L.~{\v{C}}., \& {Oscoz}, A. 2002, \apj, 576, 640, \dodoi{10.1086/341793}

\bibitem[{{Anderson}(2016)}]{Anderson2016}
{Anderson}, J. 2016, {Empirical Models for the WFC3/IR PSF}, Instrument Science Report WFC3 2016-12, 42 pages

\bibitem[{{Anguita} {et~al.}(2008){Anguita}, {Faure}, {Yonehara}, {Wambsganss}, {Kneib}, {Covone}, \& {Alloin}}]{Anguita2008}
{Anguita}, T., {Faure}, C., {Yonehara}, A., {et~al.} 2008, \aap, 481, 615, \dodoi{10.1051/0004-6361:20077306}

\bibitem[{{Astropy Collaboration} {et~al.}(2013){Astropy Collaboration}, {Robitaille}, {Tollerud}, {Greenfield}, {Droettboom}, {Bray}, {Aldcroft}, {Davis}, {Ginsburg}, {Price-Whelan}, {Kerzendorf}, {Conley}, {Crighton}, {Barbary}, {Muna}, {Ferguson}, {Grollier}, {Parikh}, {Nair}, {Unther}, {Deil}, {Woillez}, {Conseil}, {Kramer}, {Turner}, {Singer}, {Fox}, {Weaver}, {Zabalza}, {Edwards}, {Azalee Bostroem}, {Burke}, {Casey}, {Crawford}, {Dencheva}, {Ely}, {Jenness}, {Labrie}, {Lim}, {Pierfederici}, {Pontzen}, {Ptak}, {Refsdal}, {Servillat}, \& {Streicher}}]{astropy_1}
{Astropy Collaboration}, {Robitaille}, T.~P., {Tollerud}, E.~J., {et~al.} 2013, \aap, 558, A33, \dodoi{10.1051/0004-6361/201322068}

\bibitem[{{Astropy Collaboration} {et~al.}(2018){Astropy Collaboration}, {Price-Whelan}, {Sip{\H{o}}cz}, {G{\"u}nther}, {Lim}, {Crawford}, {Conseil}, {Shupe}, {Craig}, {Dencheva}, {Ginsburg}, {Vand erPlas}, {Bradley}, {P{\'e}rez-Su{\'a}rez}, {de Val-Borro}, {Aldcroft}, {Cruz}, {Robitaille}, {Tollerud}, {Ardelean}, {Babej}, {Bach}, {Bachetti}, {Bakanov}, {Bamford}, {Barentsen}, {Barmby}, {Baumbach}, {Berry}, {Biscani}, {Boquien}, {Bostroem}, {Bouma}, {Brammer}, {Bray}, {Breytenbach}, {Buddelmeijer}, {Burke}, {Calderone}, {Cano Rodr{\'\i}guez}, {Cara}, {Cardoso}, {Cheedella}, {Copin}, {Corrales}, {Crichton}, {D'Avella}, {Deil}, {Depagne}, {Dietrich}, {Donath}, {Droettboom}, {Earl}, {Erben}, {Fabbro}, {Ferreira}, {Finethy}, {Fox}, {Garrison}, {Gibbons}, {Goldstein}, {Gommers}, {Greco}, {Greenfield}, {Groener}, {Grollier}, {Hagen}, {Hirst}, {Homeier}, {Horton}, {Hosseinzadeh}, {Hu}, {Hunkeler}, {Ivezi{\'c}}, {Jain}, {Jenness}, {Kanarek}, {Kendrew}, {Kern}, {Kerzendorf}, {Khvalko}, {King}, {Kirkby}, {Kulkarni},
  {Kumar}, {Lee}, {Lenz}, {Littlefair}, {Ma}, {Macleod}, {Mastropietro}, {McCully}, {Montagnac}, {Morris}, {Mueller}, {Mumford}, {Muna}, {Murphy}, {Nelson}, {Nguyen}, {Ninan}, {N{\"o}the}, {Ogaz}, {Oh}, {Parejko}, {Parley}, {Pascual}, {Patil}, {Patil}, {Plunkett}, {Prochaska}, {Rastogi}, {Reddy Janga}, {Sabater}, {Sakurikar}, {Seifert}, {Sherbert}, {Sherwood-Taylor}, {Shih}, {Sick}, {Silbiger}, {Singanamalla}, {Singer}, {Sladen}, {Sooley}, {Sornarajah}, {Streicher}, {Teuben}, {Thomas}, {Tremblay}, {Turner}, {Terr{\'o}n}, {van Kerkwijk}, {de la Vega}, {Watkins}, {Weaver}, {Whitmore}, {Woillez}, {Zabalza}, \& {Astropy Contributors}}]{astropy_2}
{Astropy Collaboration}, {Price-Whelan}, A.~M., {Sip{\H{o}}cz}, B.~M., {et~al.} 2018, \aj, 156, 123, \dodoi{10.3847/1538-3881/aabc4f}

\bibitem[{{Astropy Collaboration} {et~al.}(2022){Astropy Collaboration}, {Price-Whelan}, {Lim}, {Earl}, {Starkman}, {Bradley}, {Shupe}, {Patil}, {Corrales}, {Brasseur}, {N{"o}the}, {Donath}, {Tollerud}, {Morris}, {Ginsburg}, {Vaher}, {Weaver}, {Tocknell}, {Jamieson}, {van Kerkwijk}, {Robitaille}, {Merry}, {Bachetti}, {G{"u}nther}, {Aldcroft}, {Alvarado-Montes}, {Archibald}, {B{'o}di}, {Bapat}, {Barentsen}, {Baz{'a}n}, {Biswas}, {Boquien}, {Burke}, {Cara}, {Cara}, {Conroy}, {Conseil}, {Craig}, {Cross}, {Cruz}, {D'Eugenio}, {Dencheva}, {Devillepoix}, {Dietrich}, {Eigenbrot}, {Erben}, {Ferreira}, {Foreman-Mackey}, {Fox}, {Freij}, {Garg}, {Geda}, {Glattly}, {Gondhalekar}, {Gordon}, {Grant}, {Greenfield}, {Groener}, {Guest}, {Gurovich}, {Handberg}, {Hart}, {Hatfield-Dodds}, {Homeier}, {Hosseinzadeh}, {Jenness}, {Jones}, {Joseph}, {Kalmbach}, {Karamehmetoglu}, {Ka{l}uszy{'n}ski}, {Kelley}, {Kern}, {Kerzendorf}, {Koch}, {Kulumani}, {Lee}, {Ly}, {Ma}, {MacBride}, {Maljaars}, {Muna}, {Murphy}, {Norman}, {O'Steen},
  {Oman}, {Pacifici}, {Pascual}, {Pascual-Granado}, {Patil}, {Perren}, {Pickering}, {Rastogi}, {Roulston}, {Ryan}, {Rykoff}, {Sabater}, {Sakurikar}, {Salgado}, {Sanghi}, {Saunders}, {Savchenko}, {Schwardt}, {Seifert-Eckert}, {Shih}, {Jain}, {Shukla}, {Sick}, {Simpson}, {Singanamalla}, {Singer}, {Singhal}, {Sinha}, {Sip{H{o}}cz}, {Spitler}, {Stansby}, {Streicher}, {{{S}}umak}, {Swinbank}, {Taranu}, {Tewary}, {Tremblay}, {Val-Borro}, {Van Kooten}, {Vasovi{'c}}, {Verma}, {de Miranda Cardoso}, {Williams}, {Wilson}, {Winkel}, {Wood-Vasey}, {Xue}, {Yoachim}, {Zhang}, {Zonca}, \& {Astropy Project Contributors}}]{astropy_3}
{Astropy Collaboration}, {Price-Whelan}, A.~M., {Lim}, P.~L., {et~al.} 2022, \apj, 935, 167, \dodoi{10.3847/1538-4357/ac7c74}

\bibitem[{{Auger} {et~al.}(2010){Auger}, {Treu}, {Bolton}, {Gavazzi}, {Koopmans}, {Marshall}, {Moustakas}, \& {Burles}}]{Auger2010}
{Auger}, M.~W., {Treu}, T., {Bolton}, A.~S., {et~al.} 2010, \apj, 724, 511, \dodoi{10.1088/0004-637X/724/1/511}

\bibitem[{{Avila} {et~al.}(2015){Avila}, {Koekemoer}, {Mack}, \& {Fruchter}}]{Avila2015}
{Avila}, R., {Koekemoer}, A., {Mack}, J., \& {Fruchter}, A. 2015, {Optimizing pixfrac in Astrodrizzle: An example from the Hubble Frontier Fields}, Instrument Science Report WFC3 2015-04, 17 pages

\bibitem[{{Bennert} {et~al.}(2002){Bennert}, {Falcke}, {Schulz}, {Wilson}, \& {Wills}}]{Bennert2002}
{Bennert}, N., {Falcke}, H., {Schulz}, H., {Wilson}, A.~S., \& {Wills}, B.~J. 2002, \apjl, 574, L105, \dodoi{10.1086/342420}

\bibitem[{{Bennert} {et~al.}(2006){Bennert}, {Jungwiert}, {Komossa}, {Haas}, \& {Chini}}]{Bennert2006}
{Bennert}, N., {Jungwiert}, B., {Komossa}, S., {Haas}, M., \& {Chini}, R. 2006, \aap, 456, 953, \dodoi{10.1051/0004-6361:20065319}

\bibitem[{{Birrer} \& {Amara}(2018)}]{lenstronomy}
{Birrer}, S., \& {Amara}, A. 2018, Physics of the Dark Universe, 22, 189, \dodoi{10.1016/j.dark.2018.11.002}

\bibitem[{{Birrer} {et~al.}(2015){Birrer}, {Amara}, \& {Refregier}}]{Birrer2015}
{Birrer}, S., {Amara}, A., \& {Refregier}, A. 2015, \apj, 813, 102, \dodoi{10.1088/0004-637X/813/2/102}

\bibitem[{{Birrer} {et~al.}(2020){Birrer}, {Shajib}, {Galan}, {Millon}, {Treu}, {Agnello}, {Auger}, {Chen}, {Christensen}, {Collett}, {Courbin}, {Fassnacht}, {Koopmans}, {Marshall}, {Park}, {Rusu}, {Sluse}, {Spiniello}, {Suyu}, {Wagner-Carena}, {Wong}, {Barnab{\`e}}, {Bolton}, {Czoske}, {Ding}, {Frieman}, \& {Van de Vyvere}}]{Birrer2020}
{Birrer}, S., {Shajib}, A.~J., {Galan}, A., {et~al.} 2020, \aap, 643, A165, \dodoi{10.1051/0004-6361/202038861}

\bibitem[{{Birrer} {et~al.}(2021){Birrer}, {Shajib}, {Gilman}, {Galan}, {Aalbers}, {Millon}, {Morgan}, {Pagano}, {Park}, {Teodori}, {Tessore}, {Ueland}, {Van de Vyvere}, {Wagner-Carena}, {Wempe}, {Yang}, {Ding}, {Schmidt}, {Sluse}, {Zhang}, \& {Amara}}]{lenstronomy2}
{Birrer}, S., {Shajib}, A., {Gilman}, D., {et~al.} 2021, The Journal of Open Source Software, 6, 3283, \dodoi{10.21105/joss.03283}

\bibitem[{{Birrer} {et~al.}(2024){Birrer}, {Millon}, {Sluse}, {Shajib}, {Courbin}, {Erickson}, {Koopmans}, {Suyu}, \& {Treu}}]{Birrer2024}
{Birrer}, S., {Millon}, M., {Sluse}, D., {et~al.} 2024, \ssr, 220, 48, \dodoi{10.1007/s11214-024-01079-w}

\bibitem[{{B{\"o}hringer} {et~al.}(2000){B{\"o}hringer}, {Voges}, {Huchra}, {McLean}, {Giacconi}, {Rosati}, {Burg}, {Mader}, {Schuecker}, {Simi{\c{c}}}, {Komossa}, {Reiprich}, {Retzlaff}, \& {Tr{\"u}mper}}]{Bohringer2000}
{B{\"o}hringer}, H., {Voges}, W., {Huchra}, J.~P., {et~al.} 2000, \apjs, 129, 435, \dodoi{10.1086/313427}

\bibitem[{{Bouchez} {et~al.}(2004){Bouchez}, {Le Mignant}, {van Dam}, {Chin}, {Hartman}, {Johansson}, {Lafon}, {Stomski}, {Summers}, \& {Wizinowich}}]{Bouchez2004}
{Bouchez}, A.~H., {Le Mignant}, D., {van Dam}, M.~A., {et~al.} 2004, in Society of Photo-Optical Instrumentation Engineers (SPIE) Conference Series, Vol. 5490, Advancements in Adaptive Optics, ed. D.~{Bonaccini Calia}, B.~L. {Ellerbroek}, \& R.~{Ragazzoni}, 321--330, \dodoi{10.1117/12.552503}

\bibitem[{{Boyer} {et~al.}(2014){Boyer}, {Adkins}, {Andersen}, {Atwood}, {Bo}, {Byrnes}, {Caputa}, {Cavaco}, {Ellerbroek}, {Gilles}, {Gregory}, {Herriot}, {Hickson}, {Ljusic}, {Manter}, {Marois}, {Ot{\'a}rola}, {Pag{\`e}s}, {Schoeck}, {Sinquin}, {Smith}, {Spano}, {Szeto}, {Tang}, {Travouillon}, {V{\'e}ran}, {Wang}, \& {Wei}}]{TMT_LTAO}
{Boyer}, C., {Adkins}, S., {Andersen}, D.~R., {et~al.} 2014, in Society of Photo-Optical Instrumentation Engineers (SPIE) Conference Series, Vol. 9148, Adaptive Optics Systems IV, ed. E.~{Marchetti}, L.~M. {Close}, \& J.-P. {Vran}, 91480X, \dodoi{10.1117/12.2056863}

\bibitem[{Bradley {et~al.}(2025)Bradley, Sipőcz, Robitaille, Tollerud, Vinícius, Deil, Barbary, Wilson, Busko, Donath, Günther, Cara, Lim, Meßlinger, Conseil, Droettboom, Bostroem, Bray, Bratholm, Burnett, Jamieson, Ginsburg, Taranu, Barentsen, Craig, Morris, Perrin, \& Rathi}]{photutils}
Bradley, L., Sipőcz, B., Robitaille, T., {et~al.} 2025, astropy/photutils: 2.3.0, 2.3.0,  Zenodo, \dodoi{10.5281/zenodo.17129028}

\bibitem[{{Chen} {et~al.}(2021){Chen}, {Treu}, {Fassnacht}, {Ragland}, {Schmidt}, \& {Suyu}}]{Chen2021}
{Chen}, G. C.-F., {Treu}, T., {Fassnacht}, C.~D., {et~al.} 2021, \mnras, 508, 755, \dodoi{10.1093/mnras/stab2587}

\bibitem[{{Chen} {et~al.}(2016){Chen}, {Suyu}, {Wong}, {Fassnacht}, {Chiueh}, {Halkola}, {Hu}, {Auger}, {Koopmans}, {Lagattuta}, {McKean}, \& {Vegetti}}]{Chen2016}
{Chen}, G. C.-F., {Suyu}, S.~H., {Wong}, K.~C., {et~al.} 2016, \mnras, 462, 3457, \dodoi{10.1093/mnras/stw991}

\bibitem[{{Chen} {et~al.}(2019){Chen}, {Fassnacht}, {Suyu}, {Rusu}, {Chan}, {Wong}, {Auger}, {Hilbert}, {Bonvin}, {Birrer}, {Millon}, {Koopmans}, {Lagattuta}, {McKean}, {Vegetti}, {Courbin}, {Ding}, {Halkola}, {Jee}, {Shajib}, {Sluse}, {Sonnenfeld}, \& {Treu}}]{Chen2019}
{Chen}, G. C.-F., {Fassnacht}, C.~D., {Suyu}, S.~H., {et~al.} 2019, \mnras, 490, 1743, \dodoi{10.1093/mnras/stz2547}

\bibitem[{{Chen} {et~al.}(2022){Chen}, {Fassnacht}, {Suyu}, {Koopmans}, {Lagattuta}, {McKean}, {Auger}, {Vegetti}, \& {Treu}}]{Chen2022}
---. 2022, \mnras, 513, 2349, \dodoi{10.1093/mnras/stac1081}

\bibitem[{Chen {et~al.}(2019)Chen, Shi, Dempsey, Law, Chen, Yan, Bing, Rembold, Li, Yu, Riffel, Brownstein, \& Riffel}]{Chen2019_agn}
Chen, J., Shi, Y., Dempsey, R., {et~al.} 2019, Monthly Notices of the Royal Astronomical Society, 489, 855, \dodoi{10.1093/mnras/stz2183}

\bibitem[{{Chin} {et~al.}(2012){Chin}, {Wizinowich}, {Campbell}, {Chock}, {Cooper}, {James}, {Lyke}, {Mastromarino}, {Martin}, {Medeiros}, {Morrison}, {Neyman}, {Panteleev}, {Stalcup}, {Tucker}, {Wetherell}, \& {van Dam}}]{Chin2012}
{Chin}, J. C.~Y., {Wizinowich}, P., {Campbell}, R., {et~al.} 2012, in Society of Photo-Optical Instrumentation Engineers (SPIE) Conference Series, Vol. 8447, Adaptive Optics Systems III, ed. B.~L. {Ellerbroek}, E.~{Marchetti}, \& J.-P. {V{\'e}ran}, 84474F, \dodoi{10.1117/12.925807}

\bibitem[{{Conan} {et~al.}(2013){Conan}, {Bennet}, {Bouchez}, {Van Dam}, {Espeland}, {Gardouse}, {D'Orgeville}, {Paulin}, {Piatrou}, {Price}, {Rigaut}, {Trancho}, \& {Uhlendorf}}]{GMT_LTAO}
{Conan}, R., {Bennet}, F., {Bouchez}, A., {et~al.} 2013, in Proceedings of the Third AO4ELT Conference, ed. S.~{Esposito} \& L.~{Fini}, 4, \dodoi{10.12839/AO4ELT3.12521}

\bibitem[{{Dux} {et~al.}(2025){Dux}, {Millon}, {Galan}, {Paic}, {Lemon}, {Courbin}, {Bonvin}, {Anguita}, {Auger}, {Birrer}, {Buckley-Geer}, {Fassnacht}, {Frieman}, {McMahon}, {Marshall}, {Melo}, {Motta}, {Neira}, {Sluse}, {Suyu}, {Treu}, {Agnello}, {{\'A}vila}, {Chan}, {Chijani}, {Rojas}, {Hempel}, {Hempel}, {Kim}, {Eigenthaler}, {Lachaume}, \& {Rabus}}]{Dux2025}
{Dux}, F., {Millon}, M., {Galan}, A., {et~al.} 2025, \aap, 697, A139, \dodoi{10.1051/0004-6361/202553807}

\bibitem[{{Erickson} {et~al.}(2026){Erickson}, {Millon}, {Venkatraman}, {Li}, {Holloway}, {Marshall}, {Shajib}, {Birrer}, {Huang}, {Anguita}, {Dillmann}, {Khadka}, {Napier}, {Roodman}, \& {LSST Dark Energy Science Collaboration}}]{Erickson2026}
{Erickson}, S., {Millon}, M., {Venkatraman}, P., {et~al.} 2026, The Open Journal of Astrophysics, 9, 64440, \dodoi{10.33232/001c.164440}

\bibitem[{{Falco} {et~al.}(1985){Falco}, {Gorenstein}, \& {Shapiro}}]{Falco1985}
{Falco}, E.~E., {Gorenstein}, M.~V., \& {Shapiro}, I.~I. 1985, \apjl, 289, L1, \dodoi{10.1086/184422}

\bibitem[{{Fian} {et~al.}(2018){Fian}, {Guerras}, {Mediavilla}, {Jim{\'e}nez-Vicente}, {Mu{\~n}oz}, {Falco}, {Motta}, \& {Hanslmeier}}]{Fian2018}
{Fian}, C., {Guerras}, E., {Mediavilla}, E., {et~al.} 2018, \apj, 859, 50, \dodoi{10.3847/1538-4357/aabc0d}

\bibitem[{{Fleury} {et~al.}(2021){Fleury}, {Larena}, \& {Uzan}}]{Fleury2021}
{Fleury}, P., {Larena}, J., \& {Uzan}, J.-P. 2021, \jcap, 2021, 024, \dodoi{10.1088/1475-7516/2021/08/024}

\bibitem[{Foreman-Mackey(2016)}]{corner}
Foreman-Mackey, D. 2016, The Journal of Open Source Software, 1, 24, \dodoi{10.21105/joss.00024}

\bibitem[{{Foreman-Mackey} {et~al.}(2013){Foreman-Mackey}, {Hogg}, {Lang}, \& {Goodman}}]{emcee}
{Foreman-Mackey}, D., {Hogg}, D.~W., {Lang}, D., \& {Goodman}, J. 2013, \pasp, 125, 306, \dodoi{10.1086/670067}

\bibitem[{{Freeman} {et~al.}(2023){Freeman}, {Lu}, {Lyke}, {Gautam}, {Kupke}, {Ghez}, {Sakai}, {Anderson}, \& {Bellini}}]{Freeman2023}
{Freeman}, M. S.~R., {Lu}, J.~R., {Lyke}, J., {et~al.} 2023, \aj, 166, 125, \dodoi{10.3847/1538-3881/aceaf7}

\bibitem[{{Fruchter} {et~al.}(2010)}]{AstroDrizzle}
{Fruchter}, A.~S., {et~al.} 2010, in 2010 Space Telescope Science Institute Calibration Workshop, 382--387

\bibitem[{{Gilman} {et~al.}(2024){Gilman}, {Birrer}, {Nierenberg}, \& {Oh}}]{Gilman2024}
{Gilman}, D., {Birrer}, S., {Nierenberg}, A., \& {Oh}, M. S.~H. 2024, \mnras, 533, 1687, \dodoi{10.1093/mnras/stae1810}

\bibitem[{{Gilman} {et~al.}(2020){Gilman}, {Birrer}, {Nierenberg}, {Treu}, {Du}, \& {Benson}}]{Gilman2020}
{Gilman}, D., {Birrer}, S., {Nierenberg}, A., {et~al.} 2020, \mnras, 491, 6077, \dodoi{10.1093/mnras/stz3480}

\bibitem[{{Gilman} {et~al.}(2019){Gilman}, {Birrer}, {Treu}, {Nierenberg}, \& {Benson}}]{Gilman2019}
{Gilman}, D., {Birrer}, S., {Treu}, T., {Nierenberg}, A., \& {Benson}, A. 2019, \mnras, 487, 5721, \dodoi{10.1093/mnras/stz1593}

\bibitem[{{Gilman} {et~al.}(2026{\natexlab{a}}){Gilman}, {Nierenberg}, {Treu}, {Gannon}, {Du}, {Paugnat}, {Birrer}, {Benson}, {Mozumdar}, {Wong}, {Williams}, {Keeley}, {Abazajian}, {Anguita}, {Bennert}, {Djorgovski}, {Hoenig}, {Kusenko}, {Malkan}, {Morishita}, {Motta}, {Moustakas}, {Sheu}, {Sluse}, {Stern}, \& {Stiavelli}}]{JWST_LQ_DM_IV}
{Gilman}, D., {Nierenberg}, A.~M., {Treu}, T., {et~al.} 2026{\natexlab{a}}, \prd, 114, 043044, \dodoi{10.1103/k2m5-kf6p}

\bibitem[{{Gilman} {et~al.}(2026{\natexlab{b}}){Gilman}, {Nierenberg}, {Gurian}, {Paugnat}, {Gannon}, {Martinez}, {Treu}, {Abazajian}, {Anguita}, {Bennert}, {Benson}, {Birrer}, {Djorgovski}, {Hoenig}, {Keeley}, {Kusenko}, {Millon}, {Morishita}, {Moustakas}, {Mozumdar}, {Paris}, {Sheu}, {Sluse}, \& {Wong}}]{JWST_LQ_DM_V}
{Gilman}, D., {Nierenberg}, A.~M., {Gurian}, J., {et~al.} 2026{\natexlab{b}}, arXiv e-prints.
\newblock \doarXiv{2609.35974}

\bibitem[{Gr{\"u}nwald \& van Ommen(2017)}]{power_lik_1}
Gr{\"u}nwald, P., \& van Ommen, T. 2017, Bayesian Analysis, 12, 1069 , \dodoi{10.1214/17-BA1085}

\bibitem[{Holmes \& Walker(2017)}]{power_lik_2}
Holmes, C.~C., \& Walker, S.~G. 2017, Biometrika, 104, 497, \dodoi{10.1093/biomet/asx010}

\bibitem[{{Hsueh} {et~al.}(2016){Hsueh}, {Fassnacht}, {Vegetti}, {McKean}, {Spingola}, {Auger}, {Koopmans}, \& {Lagattuta}}]{Hsueh2016}
{Hsueh}, J.-W., {Fassnacht}, C.~D., {Vegetti}, S., {et~al.} 2016, \mnras, 463, L51, \dodoi{10.1093/mnrasl/slw146}

\bibitem[{{Hutsem{\'e}kers} {et~al.}(2024){Hutsem{\'e}kers}, {Sluse}, \& {Savi{\'c}}}]{Hutsemekers2024}
{Hutsem{\'e}kers}, D., {Sluse}, D., \& {Savi{\'c}}, {\DJ}. 2024, \aap, 691, A292, \dodoi{10.1051/0004-6361/202452240}

\bibitem[{{Jaelani} {et~al.}(2020){Jaelani}, {More}, {Oguri}, {Sonnenfeld}, {Suyu}, {Rusu}, {Wong}, {Chan}, {Kayo}, {Lee}, {Chao}, {Coupon}, {Inoue}, \& {Futamase}}]{Jaelani2020}
{Jaelani}, A.~T., {More}, A., {Oguri}, M., {et~al.} 2020, \mnras, 495, 1291, \dodoi{10.1093/mnras/staa1062}

\bibitem[{{Keeley} {et~al.}(2026){Keeley}, {Nierenberg}, {Gilman}, {Treu}, {Du}, {Gannon}, {Mozumdar}, {Wong}, {Paugnat}, {Birrer}, {Malkan}, {Benson}, {Abazajian}, {Anguita}, {Bennert}, {Djorgovski}, {Hoenig}, {Kusenko}, {Larsson}, {Morishita}, {Motta}, {Moustakas}, {Sheu}, {Sluse}, {Stern}, {Stiavelli}, \& {Williams}}]{JWST_LQ_DM_III}
{Keeley}, R.~E., {Nierenberg}, A.~M., {Gilman}, D., {et~al.} 2026, \prd, 114, 043043, \dodoi{10.1103/53tj-sjlg}

\bibitem[{Keeton {et~al.}(2006)Keeton, Burles, Schechter, \& Wambsganss}]{Keeton2006}
Keeton, C.~R., Burles, S., Schechter, P.~L., \& Wambsganss, J. 2006, The Astrophysical Journal, 639, 1, \dodoi{10.1086/499264}

\bibitem[{{Keeton} {et~al.}(1997){Keeton}, {Kochanek}, \& {Seljak}}]{Keeton1997}
{Keeton}, C.~R., {Kochanek}, C.~S., \& {Seljak}, U. 1997, \apj, 482, 604, \dodoi{10.1086/304172}

\bibitem[{{Khadka} {et~al.}(2026){Khadka}, {Birrer}, {Best}, {Sharma}, {Abe}, {Tang}, {Mistick}, {Urcelay}, {Sonmez}, {Arendse}, {Erickson}, {Hjortlund}, {Holloway}, {Huang}, {Karthik}, {Lamontagne}, {Negi}, {Pierel}, {Sanchez}, {Ece Saricaoglu}, {Shajib}, {Shao}, {Venkatraman}, {Wedig}, {Agrawal}, {Anguita}, {Bessa}, {Bom}, {Castillo}, {Collett}, {Daylan}, {Dillmann}, {Grespan}, {Hayes}, {Joseph}, {Kessler}, {Li}, {Marshall}, {More}, {Motta}, {Narayan}, {O'Dowd}, {Oguri}, {Smith}, {Verma}, {Vernardos}, {the Strong Lensing Science Collaboration}, \& {the LSST Dark Energy Science Collaboration}}]{SLSim}
{Khadka}, N., {Birrer}, S., {Best}, H., {et~al.} 2026, arXiv e-prints, arXiv:2603.17138, \dodoi{10.48550/arXiv.2603.17138}

\bibitem[{{Koekemoer} {et~al.}(2011){Koekemoer}, {Faber}, {Ferguson}, {Grogin}, {Kocevski}, {Koo}, {Lai}, {Lotz}, {Lucas}, {McGrath}, {Ogaz}, {Rajan}, {Riess}, {Rodney}, {Strolger}, {Casertano}, {Castellano}, {Dahlen}, {Dickinson}, {Dolch}, {Fontana}, {Giavalisco}, {Grazian}, {Guo}, {Hathi}, {Huang}, {van der Wel}, {Yan}, {Acquaviva}, {Alexander}, {Almaini}, {Ashby}, {Barden}, {Bell}, {Bournaud}, {Brown}, {Caputi}, {Cassata}, {Challis}, {Chary}, {Cheung}, {Cirasuolo}, {Conselice}, {Roshan Cooray}, {Croton}, {Daddi}, {Dav{\'e}}, {de Mello}, {de Ravel}, {Dekel}, {Donley}, {Dunlop}, {Dutton}, {Elbaz}, {Fazio}, {Filippenko}, {Finkelstein}, {Frazer}, {Gardner}, {Garnavich}, {Gawiser}, {Gruetzbauch}, {Hartley}, {H{\"a}ussler}, {Herrington}, {Hopkins}, {Huang}, {Jha}, {Johnson}, {Kartaltepe}, {Khostovan}, {Kirshner}, {Lani}, {Lee}, {Li}, {Madau}, {McCarthy}, {McIntosh}, {McLure}, {McPartland}, {Mobasher}, {Moreira}, {Mortlock}, {Moustakas}, {Mozena}, {Nandra}, {Newman}, {Nielsen}, {Niemi}, {Noeske}, {Papovich},
  {Pentericci}, {Pope}, {Primack}, {Ravindranath}, {Reddy}, {Renzini}, {Rix}, {Robaina}, {Rosario}, {Rosati}, {Salimbeni}, {Scarlata}, {Siana}, {Simard}, {Smidt}, {Snyder}, {Somerville}, {Spinrad}, {Straughn}, {Telford}, {Teplitz}, {Trump}, {Vargas}, {Villforth}, {Wagner}, {Wandro}, {Wechsler}, {Weiner}, {Wiklind}, {Wild}, {Wilson}, {Wuyts}, \& {Yun}}]{Koekemoer2011}
{Koekemoer}, A.~M., {Faber}, S.~M., {Ferguson}, H.~C., {et~al.} 2011, \apjs, 197, 36, \dodoi{10.1088/0067-0049/197/2/36}

\bibitem[{{Kormann} {et~al.}(1994){Kormann}, {Schneider}, \& {Bartelmann}}]{Kormann1994}
{Kormann}, R., {Schneider}, P., \& {Bartelmann}, M. 1994, \aap, 286, 357, \dodoi{10.48550/arXiv.astro-ph/9311011}

\bibitem[{{Kova{\v{c}}evi{\'c}} {et~al.}(2010){Kova{\v{c}}evi{\'c}}, {Popovi{\'c}}, \& {Dimitrijevi{\'c}}}]{Kovacevic2010}
{Kova{\v{c}}evi{\'c}}, J., {Popovi{\'c}}, L.~{\v{C}}., \& {Dimitrijevi{\'c}}, M.~S. 2010, \apjs, 189, 15, \dodoi{10.1088/0067-0049/189/1/15}

\bibitem[{{Kundic} {et~al.}(1997){Kundic}, {Hogg}, {Blandford}, {Cohen}, {Lubin}, \& {Larkin}}]{Kundic1997}
{Kundic}, T., {Hogg}, D.~W., {Blandford}, R.~D., {et~al.} 1997, \aj, 114, 2276, \dodoi{10.1086/118647}

\bibitem[{{Lagattuta} {et~al.}(2012){Lagattuta}, {Vegetti}, {Fassnacht}, {Auger}, {Koopmans}, \& {McKean}}]{Lagattuta2012}
{Lagattuta}, D.~J., {Vegetti}, S., {Fassnacht}, C.~D., {et~al.} 2012, \mnras, 424, 2800, \dodoi{10.1111/j.1365-2966.2012.21406.x}

\bibitem[{{Lawrence} {et~al.}(1992){Lawrence}, {Neugebauer}, {Weir}, {Matthews}, \& {Patnaik}}]{Lawrence1992}
{Lawrence}, C.~R., {Neugebauer}, G., {Weir}, N., {Matthews}, K., \& {Patnaik}, A.~R. 1992, \mnras, 259, 5P, \dodoi{10.1093/mnras/259.1.5P}

\bibitem[{{Lemon} {et~al.}(2023){Lemon}, {Anguita}, {Auger-Williams}, {Courbin}, {Galan}, {McMahon}, {Neira}, {Oguri}, {Schechter}, {Shajib}, {Treu}, {Agnello}, \& {Spiniello}}]{Lemon2023}
{Lemon}, C., {Anguita}, T., {Auger-Williams}, M.~W., {et~al.} 2023, \mnras, 520, 3305, \dodoi{10.1093/mnras/stac3721}

\bibitem[{{Lockhart} {et~al.}(2019){Lockhart}, {Do}, {Larkin}, {Boehle}, {Campbell}, {Chappell}, {Chu}, {Ciurlo}, {Cosens}, {Fitzgerald}, {Ghez}, {Lu}, {Lyke}, {Mieda}, {Rudy}, {Vayner}, {Walth}, \& {Wright}}]{OsirisDRP2}
{Lockhart}, K.~E., {Do}, T., {Larkin}, J.~E., {et~al.} 2019, \aj, 157, 75, \dodoi{10.3847/1538-3881/aaf64e}

\bibitem[{{Lu}(2022)}]{KAI}
{Lu}, J. 2022, {Keck-DataReductionPipelines/KAI: v1.0.0 Release of KAI}, v1.0.0,  Zenodo, \dodoi{10.5281/zenodo.6522913}

\bibitem[{{Lyke} {et~al.}(2017){Lyke}, {Do}, {Boehle}, {Campbell}, {Chappell}, {Fitzgerald}, {Gasawy}, {Iserlohe}, {Krabbe}, {Larkin}, {Lockhart}, {Lu}, {Mieda}, {McElwain}, {Perrin}, {Rudy}, {Sitarski}, {Vayner}, {Walth}, {Weiss}, {Wizanski}, \& {Wright}}]{OsirisDRP1}
{Lyke}, J., {Do}, T., {Boehle}, A., {et~al.} 2017, {OSIRIS Toolbox: OH-Suppressing InfraRed Imaging Spectrograph pipeline}, Astrophysics Source Code Library, record ascl:1710.021.
\newblock \doeprint{1710.021}

\bibitem[{{Martinez} {et~al.}(in prep){Martinez}, {Nierenberg}, {Gilman}, {Paugnat}, \& {Treu}}]{martinez2026}
{Martinez}, M.~N., {Nierenberg}, A.~M., {Gilman}, D., {Paugnat}, H., \& {Treu}, T. in prep

\bibitem[{{Moffat}(1969)}]{Moffat1969}
{Moffat}, A.~F.~J. 1969, \aap, 3, 455

\bibitem[{{Moustakas} \& {Metcalf}(2003)}]{MoustakasMetcalf2003}
{Moustakas}, L.~A., \& {Metcalf}, R.~B. 2003, \mnras, 339, 607, \dodoi{10.1046/j.1365-8711.2003.06055.x}

\bibitem[{{Mozumdar} {et~al.}(2023){Mozumdar}, {Fassnacht}, {Treu}, {Spiniello}, \& {Shajib}}]{Mozumdar2023}
{Mozumdar}, P., {Fassnacht}, C.~D., {Treu}, T., {Spiniello}, C., \& {Shajib}, A.~J. 2023, \aap, 672, A20, \dodoi{10.1051/0004-6361/202245082}

\bibitem[{{Nadler} {et~al.}(2026){Nadler}, {Rogers}, \& {Drlica-Wagner}}]{Nadler2026}
{Nadler}, E.~O., {Rogers}, K.~K., \& {Drlica-Wagner}, A. 2026, arXiv e-prints.
\newblock \doarXiv{2607.28564}

\bibitem[{{Nierenberg} {et~al.}(2014){Nierenberg}, {Treu}, {Wright}, {Fassnacht}, \& {Auger}}]{Nierenberg2014}
{Nierenberg}, A.~M., {Treu}, T., {Wright}, S.~A., {Fassnacht}, C.~D., \& {Auger}, M.~W. 2014, \mnras, 442, 2434, \dodoi{10.1093/mnras/stu862}

\bibitem[{{Nierenberg} {et~al.}(2017){Nierenberg}, {Treu}, {Brammer}, {Peter}, {Fassnacht}, {Keeton}, {Kochanek}, {Schmidt}, {Sluse}, \& {Wright}}]{Nierenberg2017}
{Nierenberg}, A.~M., {Treu}, T., {Brammer}, G., {et~al.} 2017, \mnras, 471, 2224, \dodoi{10.1093/mnras/stx1400}

\bibitem[{{Nierenberg} {et~al.}(2020){Nierenberg}, {Gilman}, {Treu}, {Brammer}, {Birrer}, {Moustakas}, {Agnello}, {Anguita}, {Fassnacht}, {Motta}, {Peter}, \& {Sluse}}]{Nierenberg2020}
{Nierenberg}, A.~M., {Gilman}, D., {Treu}, T., {et~al.} 2020, \mnras, 492, 5314, \dodoi{10.1093/mnras/stz3588}

\bibitem[{{Nierenberg} {et~al.}(2024){Nierenberg}, {Keeley}, {Sluse}, {Gilman}, {Birrer}, {Treu}, {Abazajian}, {Anguita}, {Benson}, {Bennert}, {Djorgovski}, {Du}, {Fassnacht}, {Hoenig}, {Kusenko}, {Lemon}, {Malkan}, {Motta}, {Moustakas}, {Stern}, \& {Wechsler}}]{JWST_LQ_DM_I}
{Nierenberg}, A.~M., {Keeley}, R.~E., {Sluse}, D., {et~al.} 2024, \mnras, 530, 2960, \dodoi{10.1093/mnras/stae499}

\bibitem[{{Nierenberg} {et~al.}(2026){Nierenberg}, {Gilman}, {Treu}, {Du}, {Gannon}, {Paugnat}, {Birrer}, {Benson}, {Abazajian}, {Anguita}, {Djorgovski}, {Hoenig}, {Keeley}, {Kusenko}, {Larsson}, {Moustakas}, {Mozumdar}, {Sheu}, {Sluse}, {Stern}, {Williams}, \& {Wong}}]{Nierenberg2026}
{Nierenberg}, A.~M., {Gilman}, D., {Treu}, T., {et~al.} 2026, \prl, 137, 071001, \dodoi{10.1103/jnjt-1ghp}

\bibitem[{{Oguri} \& {Marshall}(2010)}]{OguriMarshall2010}
{Oguri}, M., \& {Marshall}, P.~J. 2010, \mnras, 405, 2579, \dodoi{10.1111/j.1365-2966.2010.16639.x}

\bibitem[{{Padovani} \& {Cirasuolo}(2023)}]{ELT_LTAO}
{Padovani}, P., \& {Cirasuolo}, M. 2023, Contemporary Physics, 64, 47, \dodoi{10.1080/00107514.2023.2266921}

\bibitem[{{Patnaik} {et~al.}(1992){Patnaik}, {Browne}, {Walsh}, {Chaffee}, \& {Foltz}}]{Patnaik1992}
{Patnaik}, A.~R., {Browne}, I.~W.~A., {Walsh}, D., {Chaffee}, F.~H., \& {Foltz}, C.~B. 1992, \mnras, 259, 1P, \dodoi{10.1093/mnras/259.1.1P}

\bibitem[{Paugnat {et~al.}(2026)Paugnat, Treu, Nierenberg, Shajib, Knabel, \& Gilman}]{Paugnat2026}
Paugnat, H., Treu, T., Nierenberg, A.~M., {et~al.} 2026, \prd, \dodoi{10.1103/r71r-47sl}

\bibitem[{{Rampy} {et~al.}(2015){Rampy}, {Femenia}, {Lyke}, {Wizinowich}, {Cetre}, {Ragland}, \& {Stomski}}]{Rampy2015}
{Rampy}, R., {Femenia}, B., {Lyke}, J., {et~al.} 2015, in Adaptive Optics for Extremely Large Telescopes 4 - Conference Proceedings, \dodoi{10.20353/K3T4CP1131565}

\bibitem[{{Refregier}(2003)}]{Refregier2003}
{Refregier}, A. 2003, \mnras, 338, 35, \dodoi{10.1046/j.1365-8711.2003.05901.x}

\bibitem[{{Refsdal}(1964)}]{Refsdal1964}
{Refsdal}, S. 1964, \mnras, 128, 307, \dodoi{10.1093/mnras/128.4.307}

\bibitem[{{Remy} {et~al.}(1993){Remy}, {Surdej}, {Smette}, \& {Claeskens}}]{Remy1993}
{Remy}, M., {Surdej}, J., {Smette}, A., \& {Claeskens}, J.-F. 1993, \aap, 278, L19

\bibitem[{{Schmidt} {et~al.}(2023){Schmidt}, {Treu}, {Birrer}, {Shajib}, {Lemon}, {Millon}, {Sluse}, {Agnello}, {Anguita}, {Auger-Williams}, {McMahon}, {Motta}, {Schechter}, {Spiniello}, {Kayo}, {Courbin}, {Ertl}, {Fassnacht}, {Frieman}, {More}, {Schuldt}, {Suyu}, {Aguena}, {Andrade-Oliveira}, {Annis}, {Bacon}, {Bertin}, {Brooks}, {Burke}, {Carnero Rosell}, {Carrasco Kind}, {Carretero}, {Conselice}, {Costanzi}, {da Costa}, {Pereira}, {De Vicente}, {Desai}, {Doel}, {Everett}, {Ferrero}, {Friedel}, {Garc{\'\i}a-Bellido}, {Gaztanaga}, {Gruen}, {Gruendl}, {Gschwend}, {Gutierrez}, {Hinton}, {Hollowood}, {Honscheid}, {James}, {Kuehn}, {Lahav}, {Menanteau}, {Miquel}, {Palmese}, {Paz-Chinch{\'o}n}, {Pieres}, {Plazas Malag{\'o}n}, {Prat}, {Rodriguez-Monroy}, {Romer}, {Sanchez}, {Scarpine}, {Sevilla-Noarbe}, {Smith}, {Suchyta}, {Tarle}, {To}, {Varga}, \& {DES Collaboration}}]{Schmidt2023}
{Schmidt}, T., {Treu}, T., {Birrer}, S., {et~al.} 2023, \mnras, 518, 1260, \dodoi{10.1093/mnras/stac2235}

\bibitem[{{Schneider} {et~al.}(1992){Schneider}, {Ehlers}, \& {Falco}}]{Schneider1992}
{Schneider}, P., {Ehlers}, J., \& {Falco}, E.~E. 1992, {Gravitational Lenses}, \dodoi{10.1007/978-3-662-03758-4}

\bibitem[{{Schneider} \& {Sluse}(2013)}]{SchneiderSluse2013}
{Schneider}, P., \& {Sluse}, D. 2013, \aap, 559, A37, \dodoi{10.1051/0004-6361/201321882}

\bibitem[{{S{\'e}rsic}(1963)}]{Sersic1963}
{S{\'e}rsic}, J.~L. 1963, Boletin de la Asociacion Argentina de Astronomia, 6, 41

\bibitem[{{S{\'e}rsic}(1968)}]{Sersic1968}
---. 1968, {Atlas de Galaxias Australes} (Observatorio Astronómico, Cordoba)

\bibitem[{Shajib {et~al.}(2024)Shajib, Vernardos, Collett, Motta, Sluse, Williams, Saha, Birrer, Spiniello, \& Treu}]{Shajib2024}
Shajib, A., Vernardos, G., Collett, T., {et~al.} 2024, Space Science Reviews, 220, 87

\bibitem[{{Shajib} {et~al.}(2019){Shajib}, {Birrer}, {Treu}, {Auger}, {Agnello}, {Anguita}, {Buckley-Geer}, {Chan}, {Collett}, {Courbin}, {Fassnacht}, {Frieman}, {Kayo}, {Lemon}, {Lin}, {Marshall}, {McMahon}, {More}, {Morgan}, {Motta}, {Oguri}, {Ostrovski}, {Rusu}, {Schechter}, {Shanks}, {Suyu}, {Meylan}, {Abbott}, {Allam}, {Annis}, {Avila}, {Bertin}, {Brooks}, {Carnero Rosell}, {Carrasco Kind}, {Carretero}, {Cunha}, {da Costa}, {De Vicente}, {Desai}, {Doel}, {Flaugher}, {Fosalba}, {Garc{\'\i}a-Bellido}, {Gerdes}, {Gruen}, {Gruendl}, {Gutierrez}, {Hartley}, {Hollowood}, {Hoyle}, {James}, {Kuehn}, {Kuropatkin}, {Lahav}, {Lima}, {Maia}, {March}, {Marshall}, {Melchior}, {Menanteau}, {Miquel}, {Plazas}, {Sanchez}, {Scarpine}, {Sevilla-Noarbe}, {Smith}, {Soares-Santos}, {Sobreira}, {Suchyta}, {Swanson}, {Tarle}, \& {Walker}}]{Shajib2019}
{Shajib}, A.~J., {Birrer}, S., {Treu}, T., {et~al.} 2019, \mnras, 483, 5649, \dodoi{10.1093/mnras/sty3397}

\bibitem[{{Shajib} {et~al.}(2022){Shajib}, {Wong}, {Birrer}, {Suyu}, {Treu}, {Buckley-Geer}, {Lin}, {Rusu}, {Poh}, {Palmese}, {Agnello}, {Auger-Williams}, {Galan}, {Schuldt}, {Sluse}, {Courbin}, {Frieman}, \& {Millon}}]{Shajib2022}
{Shajib}, A.~J., {Wong}, K.~C., {Birrer}, S., {et~al.} 2022, \aap, 667, A123, \dodoi{10.1051/0004-6361/202243401}

\bibitem[{{Shajib} {et~al.}(2023){Shajib}, {Mozumdar}, {Chen}, {Treu}, {Cappellari}, {Knabel}, {Suyu}, {Bennert}, {Frieman}, {Sluse}, {Birrer}, {Courbin}, {Fassnacht}, {Villafa{\~n}a}, \& {Williams}}]{Shajib2023}
{Shajib}, A.~J., {Mozumdar}, P., {Chen}, G. C.-F., {et~al.} 2023, \aap, 673, A9, \dodoi{10.1051/0004-6361/202345878}

\bibitem[{{Shajib} {et~al.}(2025){Shajib}, {Smith}, {Birrer}, {Verma}, {Arendse}, {Collett}, {Daylan}, {Serjeant}, \& {LSST Strong Lensing Science Collaboration}}]{Shajib2025}
{Shajib}, A.~J., {Smith}, G.~P., {Birrer}, S., {et~al.} 2025, Philosophical Transactions of the Royal Society of London Series A, 383, 20240117, \dodoi{10.1098/rsta.2024.0117}

\bibitem[{{Sheu} {et~al.}(2026){Sheu}, {Treu}, {Agnello}, {Anguita}, {Birrer}, {Gilman}, {Huang}, {McMahon}, {Morgan}, {Motta}, {Nierenberg}, \& {Zelko}}]{Sheu2026}
{Sheu}, W., {Treu}, T., {Agnello}, A., {et~al.} 2026, arXiv e-prints.
\newblock \doarXiv{2608.07470}

\bibitem[{{Shu} \& {Li}(2025)}]{ShuLi2025}
{Shu}, Y., \& {Li}, S. 2025, Science China Physics, Mechanics, and Astronomy, 68, 129511, \dodoi{10.1007/s11433-025-2747-4}

\bibitem[{{Sluse} {et~al.}(2007){Sluse}, {Claeskens}, {Hutsem{\'e}kers}, \& {Surdej}}]{Sluse2007}
{Sluse}, D., {Claeskens}, J.-F., {Hutsem{\'e}kers}, D., \& {Surdej}, J. 2007, \aap, 468, 885, \dodoi{10.1051/0004-6361:20066821}

\bibitem[{{Sluse} {et~al.}(2012){Sluse}, {Hutsem{\'e}kers}, {Courbin}, {Meylan}, \& {Wambsganss}}]{Sluse2012}
{Sluse}, D., {Hutsem{\'e}kers}, D., {Courbin}, F., {Meylan}, G., \& {Wambsganss}, J. 2012, \aap, 544, A62, \dodoi{10.1051/0004-6361/201219125}

\bibitem[{{Sluse} {et~al.}(2017){Sluse}, {Sonnenfeld}, {Rumbaugh}, {Rusu}, {Fassnacht}, {Treu}, {Suyu}, {Wong}, {Auger}, {Bonvin}, {Collett}, {Courbin}, {Hilbert}, {Koopmans}, {Marshall}, {Meylan}, {Spiniello}, \& {Tewes}}]{Sluse2017}
{Sluse}, D., {Sonnenfeld}, A., {Rumbaugh}, N., {et~al.} 2017, \mnras, 470, 4838, \dodoi{10.1093/mnras/stx1484}

\bibitem[{Stern {et~al.}(2021)Stern, Djorgovski, Krone-Martins, Sluse, Delchambre, Ducourant, Teixeira, Surdej, Boehm, den Brok, Dobie, Drake, Galluccio, Graham, Jalan, Klüter, Le~Campion, Mahabal, Mignard, Murphy, Nierenberg, Scarano~Jr., Simon, Slezak, Spindola-Duarte, \& Wambsganss}]{Stern_2021}
Stern, D., Djorgovski, S.~G., Krone-Martins, A., {et~al.} 2021, \apj, 921, 42, \dodoi{10.3847/1538-4357/ac0f04}

\bibitem[{{Storey} \& {Zeippen}(2000)}]{StoreyZeippen2000}
{Storey}, P.~J., \& {Zeippen}, C.~J. 2000, \mnras, 312, 813, \dodoi{10.1046/j.1365-8711.2000.03184.x}

\bibitem[{{Surendran} {et~al.}(2026){Surendran}, {Service}, {Delorme}, {Correia}, {Van Dam}, {Marin}, {Bouchez}, {Wizinowich}, {Chin}, {Cetre}, {Ragland}, {Conod}, {Taylor}, {Lilley}, {Gers}, {Wetherell}, {Lu}, {Stiegler}, {Pusack}, {Haggard}, {Gauvin}, {Bernard}, {Pescoller}, \& {Biasi}}]{Surendran2026}
{Surendran}, A., {Service}, M., {Delorme}, J.~R., {et~al.} 2026, arXiv e-prints.
\newblock \doarXiv{2608.07769}

\bibitem[{{Suyu} {et~al.}(2010){Suyu}, {Marshall}, {Auger}, {Hilbert}, {Blandford}, {Koopmans}, {Fassnacht}, \& {Treu}}]{Suyu2010}
{Suyu}, S.~H., {Marshall}, P.~J., {Auger}, M.~W., {et~al.} 2010, \apj, 711, 201, \dodoi{10.1088/0004-637X/711/1/201}

\bibitem[{{Tallon} \& {Foy}(1990)}]{TallonFoy1990}
{Tallon}, M., \& {Foy}, R. 1990, \aap, 235, 549

\bibitem[{{TDCOSMO~Collaboration} {et~al.}(2025){TDCOSMO~Collaboration}, Birrer, Buckley-Geer, Cappellari, Courbin, Dux, Fassnacht, Frieman, Galan, Gilman, Huang, Knabel, Langeroodi, Lin, Millon, Morishita, Motta, Mozumdar, Paic, Shajib, Sheu, Sluse, Sonnenfeld, Spiniello, Stiavelli, Suyu, Tan, Treu, Van~de Vyvere, Wang, Wells, Williams, \& Wong}]{TDCOSMO2025}
{TDCOSMO~Collaboration}, Birrer, S., Buckley-Geer, E.~J., {et~al.} 2025, Astronomy \& Astrophysics, 704, A63, \dodoi{10.1051/0004-6361/202555801}

\bibitem[{{TDCOSMO~Collaboration} {et~al.}(2026){TDCOSMO~Collaboration}, {Birrer}, {Cappellari}, {Courbin}, {Fassnacht}, {Fleury}, {Frieman}, {Galan}, {Huang}, {Johnson}, {Khanolkar}, {Knabel}, {Krizic}, {Millon}, {Morishita}, {Motta}, {Mozumdar}, {Paic}, {Paugnat}, {Schweinfurth}, {Shajib}, {Sheu}, {Sluse}, {Stiavelli}, {Suyu}, {Treu}, {Urcelay}, {Williams}, \& {Wong}}]{TDCOSMO2026}
{TDCOSMO~Collaboration}, {Birrer}, S., {Cappellari}, M., {et~al.} 2026, arXiv e-prints.
\newblock \doarXiv{2610.14881}

\bibitem[{{Tessore} \& {Metcalf}(2015)}]{TessoreMetcalf2015}
{Tessore}, N., \& {Metcalf}, R.~B. 2015, \aap, 580, A79, \dodoi{10.1051/0004-6361/201526773}

\bibitem[{{Tokovinin} \& {Kornilov}(2007)}]{TokovininKornilov2007}
{Tokovinin}, A., \& {Kornilov}, V. 2007, \mnras, 381, 1179, \dodoi{10.1111/j.1365-2966.2007.12307.x}

\bibitem[{{Tokunaga} \& {Vacca}(2005)}]{TokunagaVacca2005}
{Tokunaga}, A.~T., \& {Vacca}, W.~D. 2005, \pasp, 117, 421, \dodoi{10.1086/429382}

\bibitem[{{Tonry}(1998)}]{Tonry1998}
{Tonry}, J.~L. 1998, \aj, 115, 1, \dodoi{10.1086/300170}

\bibitem[{{Treu}(2026)}]{Treu2026}
{Treu}, T. 2026, arXiv e-prints.
\newblock \doarXiv{2610.19598}

\bibitem[{{Treu} \& {Marshall}(2016)}]{TreuMarshall2016}
{Treu}, T., \& {Marshall}, P.~J. 2016, \aapr, 24, 11, \dodoi{10.1007/s00159-016-0096-8}

\bibitem[{van Dam {et~al.}(2004)van Dam, Mignant, \& Macintosh}]{vanDam04}
van Dam, M.~A., Mignant, D.~L., \& Macintosh, B.~A. 2004, Appl. Opt., 43, 5458, \dodoi{10.1364/AO.43.005458}

\bibitem[{{Vegetti} {et~al.}(2024){Vegetti}, {Birrer}, {Despali}, {Fassnacht}, {Gilman}, {Hezaveh}, {Perreault Levasseur}, {McKean}, {Powell}, {O'Riordan}, \& {Vernardos}}]{Vegetti2024}
{Vegetti}, S., {Birrer}, S., {Despali}, G., {et~al.} 2024, \ssr, 220, 58, \dodoi{10.1007/s11214-024-01087-w}

\bibitem[{{Venkatraman} {et~al.}(2026){Venkatraman}, {Erickson}, {Marshall}, {Millon}, {Holloway}, {Birrer}, {Dillmann}, {Huang}, {Jaragula}, {Kaehler}, {Khadka}, {Madejski}, {Mitra}, {Reil}, {Roodman}, \& {LSST Dark Energy Science Collaboration}}]{Venkatraman2026}
{Venkatraman}, P., {Erickson}, S., {Marshall}, P., {et~al.} 2026, \aj, 172, 223, \dodoi{10.3847/1538-3881/ae9e2b}

\bibitem[{{Vernardos}(2019)}]{Vernardos2019}
{Vernardos}, G. 2019, \mnras, 483, 5583, \dodoi{10.1093/mnras/sty3486}

\bibitem[{{Wilber} {et~al.}(2019){Wilber}, {Br{\"u}ggen}, {Bonafede}, {Rafferty}, {Shimwell}, {van Weeren}, {Akamatsu}, {Botteon}, {Savini}, {Intema}, {Heino}, {Cuciti}, {Cassano}, {Brunetti}, {R{\"o}ttgering}, \& {de Gasperin}}]{Wilber2019}
{Wilber}, A., {Br{\"u}ggen}, M., {Bonafede}, A., {et~al.} 2019, \aap, 622, A25, \dodoi{10.1051/0004-6361/201833884}

\bibitem[{{Williams} {et~al.}(2025){Williams}, {Treu}, {Birrer}, {Shajib}, {Wong}, {Morishita}, {Schmidt}, \& {Stiavelli}}]{Williams2025}
{Williams}, D.~M., {Treu}, T., {Birrer}, S., {et~al.} 2025, \aap, 703, A118, \dodoi{10.1051/0004-6361/202554359}

\bibitem[{{Williams} {et~al.}(2026){Williams}, {Treu}, {Johnson}, {Mozumdar}, {Knabel}, {Birrer}, {Fassnacht}, {Galan}, {Shajib}, {Wong}, {Cappellari}, {Courbin}, {Morishita}, {Motta}, {Sluse}, \& {Stiavelli}}]{Williams2026}
{Williams}, D.~M., {Treu}, T., {Johnson}, D.~P., {et~al.} 2026, arXiv e-prints.
\newblock \doarXiv{2608.27566}

\bibitem[{{Wizinowich} {et~al.}(2014){Wizinowich}, {Smith}, {Biasi}, {Cetre}, {Dekany}, {Femenia-Castella}, {Fucik}, {Hale}, {Neyman}, {Pescoller}, {Ragland}, {Stomski}, {Andrighettoni}, {Bartos}, {Bui}, {Cooper}, {Cromer}, {van Dam}, {Hess}, {James}, {Lyke}, {Rodriguez}, \& {Stalcup}}]{Wizinowich2014}
{Wizinowich}, P., {Smith}, R., {Biasi}, R., {et~al.} 2014, in Society of Photo-Optical Instrumentation Engineers (SPIE) Conference Series, Vol. 9148, Adaptive Optics Systems IV, \dodoi{10.1117/12.2055279}

\bibitem[{{Wizinowich} {et~al.}(2020){Wizinowich}, {Chin}, {Correia}, {Lu}, {Brown}, {Casey}, {Cetre}, {Delorme}, {Gers}, {Hunter}, {Lilley}, {Ragland}, {Surendran}, {Wetherell}, {Ghez}, {Do}, {Jones}, {Liu}, {Mawet}, {Max}, {Morris}, {Treu}, \& {Wright}}]{Wizinowich2020}
{Wizinowich}, P., {Chin}, J., {Correia}, C., {et~al.} 2020, in Society of Photo-Optical Instrumentation Engineers (SPIE) Conference Series, Vol. 11448, Adaptive Optics Systems VII, ed. L.~{Schreiber}, D.~{Schmidt}, \& E.~{Vernet}, 114480E, \dodoi{10.1117/12.2560017}

\bibitem[{{Wizinowich} {et~al.}(2022){Wizinowich}, {Lu}, {Cetre}, {Chin}, {Correia}, {Delorme}, {Gers}, {Lilley}, {Lyke}, {Marin}, {Ragland}, {Richards}, {Surendran}, {Wetherell}, {Chen}, {Chu}, {Do}, {Fassnacht}, {Freeman}, {Gautam}, {Ghez}, {Hunter}, {Jones}, {Liu}, {Mawet}, {Max}, {Morris}, {Phillips}, {Ruffio}, {Rundquist}, {Sabhlok}, {Terry}, {Treu}, \& {Wright}}]{Wizinowich2022}
{Wizinowich}, P., {Lu}, J.~R., {Cetre}, S., {et~al.} 2022, in Society of Photo-Optical Instrumentation Engineers (SPIE) Conference Series, Vol. 12185, Adaptive Optics Systems VIII, ed. L.~{Schreiber}, D.~{Schmidt}, \& E.~{Vernet}, 121850Q, \dodoi{10.1117/12.2628275}

\bibitem[{{Wizinowich} {et~al.}(2006){Wizinowich}, {Le Mignant}, {Bouchez}, {Campbell}, {Chin}, {Contos}, {van Dam}, {Hartman}, {Johansson}, {Lafon}, {Lewis}, {Stomski}, {Summers}, {Brown}, {Danforth}, {Max}, \& {Pennington}}]{Wizinowich2006}
{Wizinowich}, P.~L., {Le Mignant}, D., {Bouchez}, A.~H., {et~al.} 2006, \pasp, 118, 297, \dodoi{10.1086/499290}

\bibitem[{{Zelko} {et~al.}(2024){Zelko}, {Nierenberg}, \& {Treu}}]{Zelko2024}
{Zelko}, I.~A., {Nierenberg}, A.~M., \& {Treu}, T. 2024, \mnras, 531, 885, \dodoi{10.1093/mnras/stae970}

\end{thebibliography}

\end{document}